\documentclass[aps,prl,reprint,superscriptaddress,floatfix]{revtex4-2}
\usepackage{graphicx}
\usepackage{amssymb}
\usepackage{amsmath}
\usepackage{amsthm}
\usepackage{bm}
\usepackage{float}
\usepackage{xcolor}
\usepackage[colorlinks=true,allcolors=blue!45!black]{hyperref}
\newtheorem{thm}{Theorem}
\hypersetup{
  pdftitle={Learning to Prepare Many-Body States from Randomized Measurements},
  pdfauthor={Tailong Xiao, Hang Xu, Ya-Dong Wu, Qi Zhao, Jianping Fan, Guihua Zeng}
}

\begin{document}
\title{Learning to Prepare Many-Body States from Randomized Measurements}
	
\author{Tailong Xiao}%
\email{tailong\_shaw@sjtu.edu.cn}
\affiliation{State Key Laboratory of Photonics and Communications, Institute for Quantum Sensing and Information Processing, Shanghai Jiao Tong University, Shanghai 200240, P.R.  China}%
 \affiliation{Hefei National Laboratory, Hefei, 230088, P.R. China}
\affiliation{Shanghai Research Center for Quantum Sciences, Shanghai, 201315, P.R. China}

\author{Hang Xu}%
\affiliation{State Key Laboratory of Photonics and Communications, Institute for Quantum Sensing and Information Processing, Shanghai Jiao Tong University, Shanghai 200240, P.R.  China}%

\author{Ya-Dong Wu}
\affiliation{
John Hopcroft Center for Computer Science, Shanghai Jiao Tong University, Shanghai 200240, P.R.  China
}

\author{Qi Zhao}
\affiliation{
QICI Quantum Information and Computation Initiative, School of Computing and Data Science,
The University of Hong Kong, Pokfulam Road, Hong Kong}

\author{Jianping Fan}
\affiliation{Institute of Trustworthy Embodied Artificial Intelligence, Fudan University, Shanghai 200433, P.R. China}

\author{Guihua Zeng}\email{ghzeng@sjtu.edu.cn}
\affiliation{State Key Laboratory of Photonics and Communications, Institute for Quantum Sensing and Information Processing, Shanghai Jiao Tong University, Shanghai 200240, P.R.  China}%
 \affiliation{Hefei National Laboratory, Hefei, 230088, P.R. China}
\affiliation{Shanghai Research Center for Quantum Sciences, Shanghai, 201315, P.R. China}

\begin{abstract}
We show how a single equilibrium measurement record can supply the
initial state for a family of quantum quenches. Our hybrid
quantum--classical learning algorithm maps randomized measurements
to reusable preparation circuits. Once trained on related ground
states, it sets all gate angles from a new record in one pass without
knowing the source couplings. We derive sharp bounds on the optimal
mean infidelity in terms of which states the encoder distinguishes
and which the circuit can prepare. With 8192 simulated shots per state,
models selected by validation loss reach mean test fidelities of 0.963
and 0.992 on 16-spin cluster-Ising and XXZ chains, respectively.
The encoders group cluster-Ising states by phase and XXZ states by
half-chain entanglement without labels for either property.
After a quench, local measurements on the evolved state probe
many-spin correlations in the initial state. In both ten-spin chains,
this reduces the root-mean-square error in the response by over 70\%
relative to classical shadows for the same number of copies per
time point. Circuits inferred
from three spatial averages per run of a 16-qubit Fermi-Hubbard
experiment predict the pattern of antiferromagnetic correlations in
held-out data. We reuse each circuit to simulate spin and charge
transport at different interaction strengths. These results open the
way to exploring nonequilibrium dynamics on one quantum platform
using equilibrium data from another.
\end{abstract}
\maketitle

{\textit{Introduction.}---}
A local measurement after a quench can reveal correlations
spanning many sites in the initial state. Can we still probe
them if we choose the quench after the experiment ends,
when only a finite record of equilibrium measurements
remains?

\begin{figure}[!t]
\centering
\includegraphics[width=86mm]{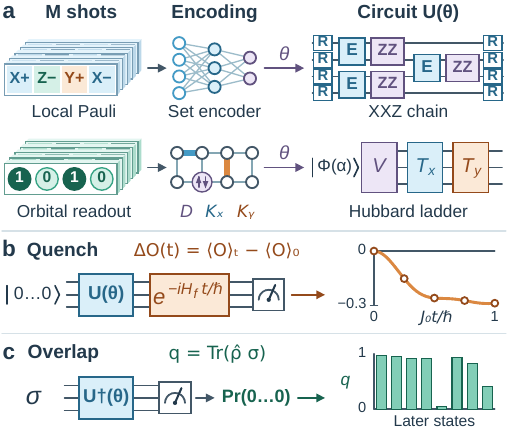}
\caption{\textbf{Hybrid learning of state-preparation circuits.}
(a) Both chains use local Pauli data and single-spin rotations $R$.
Bond generators are $ZZ$ and either $XX$ (cluster-Ising)
or $E=XX+YY$ (XXZ, shown).
Double occupancy $D$ and hopping moments $K_x,K_y$ set
the angles of number-conserving Hubbard gates.
(b) $U(\boldsymbol\theta)$ prepares the initial state and
$V_t$ evolves it. The XXZ curve compares Bell-state
fidelities on odd and even bonds.
(c) Overlap by inversion.
Insets average five fits for the first ten-spin XXZ input.}
\label{fig:protocol}
\end{figure}

Quantum simulators~\cite{Feynman1982Simulating,Lloyd1996Universal,Daley2022Practical}
use quenches to probe how correlations spread or
magnetization flows~\cite{Cheneau2012Spreading,Jepsen2020Transport}.
A sudden switch to the final Hamiltonian $H_f$ leaves
the state unchanged. For a local observable $O$, subsequent
evolution $V_t=e^{-iH_ft/\hbar}$ gives
$\langle O\rangle_t=\langle V_t^\dagger O V_t\rangle_0$.
In shadow tomography~\cite{Aaronson2018Shadow}, randomized measurements
yield classical shadows for estimating many such
expectations~\cite{Huang2020Shadows,Elben2023Toolbox},
subsystem purities~\cite{Elben2019Correlations,Brydges2019Renyi},
and overlaps across devices~\cite{Elben2020Cross,Zhu2022CrossPlatform}.
As $V_t^\dagger O V_t$ spreads~\cite{Nahum2018Spreading,vonKeyserlingk2018Hydrodynamics},
random Pauli bases rarely match its long strings.

We ask when evolving an approximate initial state can
improve on the shadow estimate. A circuit $U(\boldsymbol\theta)$
learned from the record prepares this state on each run
[Fig.~\ref{fig:protocol}(b)]. The simulator applies $V_t$ and measures
$O$ locally. Even as the operator spreads, $V_t$ preserves
the fidelity between the learned and exact states.

On early fault-tolerant processors, preparation and
evolution share a logical gate budget~\cite{Katabarwa2024Early,Bluvstein2026FaultTolerant}.
In quantum chemistry, higher ground-state overlap can
reduce repetitions~\cite{Fomichev2024Chemistry,Lin2020NearOptimal,Lin2022Heisenberg}
or shorten phase estimation circuits~\cite{Ding2023EvenShorter}.
On noisy processors, errors limit the depth of both
preparation~\cite{Kandala2017Hardware,Lin2026UtilityScale}
and evolution~\cite{Preskill2018NISQ,Smith2019Simulating}.

Variational tomography and shallow-circuit learning target
individual states~\cite{Xin2020Variational,Jabeen2026Circuits,Huang2026Shallow}.
Neural networks learn wave functions and measurement
distributions~\cite{Torlai2018Neural,Carrasquilla2019Generative,Torlai2019Simulator,Wei2024NeuralShadow}.
Models trained across related states can predict
unmeasured observables~\cite{Zhu2022Flexible,Schreiber2025Parametrized,Huang2022ManyBody}
and dynamics~\cite{Lu2026Dynamics}.

We propose a hybrid quantum--classical learning algorithm
that uses state preparability as a physical prior
[Fig.~\ref{fig:protocol}]. The interactions common to a family
guide our choice of reference state and gates. We train
on randomized measurements across the family. One
pass sets all angles from a new record without the source
couplings. We then vary $H_f$ at fixed $U(\boldsymbol\theta)$.

Our circuits reach high fidelity on unseen ground states
of two spin chains and a Fermi-Hubbard ladder.
At equal copy count per query, local readout after
evolution gives more accurate quench responses than
classical shadows in both ten-spin chains. For XXZ shadow
tomography, targeted readout also improves estimates
of spin correlations and half-chain entropy.
For cross-certification, applying $U^\dagger$ to a second
simulator's output measures its overlap with the learned
state. In ideal ten-spin XXZ simulations with 1024 output
copies, inversion reduces the rms fidelity error by a
factor of $7.8$ relative to estimating the same overlap
from a classical shadow.

{\textit{Hybrid learning algorithm.}---}
We measure $M$ copies of the source state $\rho$.
In the record $\mathcal D=\{(b_m,s_m)\}_{m=1}^M$, $b_m$ specifies
the basis for shot $m$ and $s_m$ is the resulting bit string.
A classical encoder with parameters $\phi$ extracts a feature
vector $Z=E_\phi(\mathcal D)$. A readout with weights $\eta$
predicts the gate angles $\boldsymbol\theta=g_\eta(Z)$. 
For each model and size we fix the gate generators $G_j$
and a circuit $U_{\rm ref}$ that prepares a reference state
from $|0\cdots0\rangle$. The full circuit
$U(\boldsymbol\theta)=(\prod_j e^{-i\theta_jG_j})U_{\rm ref}$
prepares an approximation $\widehat\rho$ to $\rho$.
For spins, two convolutions process Pauli axes and signs.
Self-attention and symmetric pooling make $Z$ independent
of shot order~\cite{Lee2019SetTransformer}. We train both maps
and normalize each layer's angles to norm $\pi$.
On the ladder, $Z$ encodes double occupancy and hopping
along legs and rungs [Fig.~\ref{fig:protocol}(a)].
We fit only the affine readout.
We differentiate through the simulated circuit to minimize
\begin{equation}
 \mathcal L=\big\langle\mathcal L_m+
 \lambda_{\rm NLL}\mathcal L_{\rm NLL}\big\rangle_{\rm train}.
 \label{eq:main_loss}
\end{equation}
The loss $\mathcal L_m=\|m(\widehat\rho)-\widehat m\|^2$ matches weighted
circuit expectations to measured moments $\widehat m$. For both
spin chains the same shots give $\mathcal L_{\rm NLL}$, the negative log Born likelihood
of full strings in bits per spin per shot. We use
$\lambda_{\rm NLL}=0.1$ for spins and zero for the ladder, where an
independent record supplies $\widehat m$. We evaluate
$F=\operatorname{Tr}(\rho\widehat\rho)$ against the numerical source.

{\textit{Bounds on preparation infidelity.}---}
A decoder must prepare the same state for any two
sources that yield the same code. Fix the encoder,
draw a source label $x$ and measure the
pure state $\rho_x$ to obtain $\mathcal D$. Given $Z=z$, the mean
state $\mu_z=\mathbb E_{x\mid Z=z}[\rho_x]$ weights each source by its
conditional probability. Two independent draws from
this distribution have mean fidelity $\operatorname{Tr}(\mu_z^2)$.
Averaging their infidelity over codes gives $V_Z$.

Let $\mathcal C$ be the set of pure states reachable by varying
the angles. Knowing $x$ gives a minimum mean infidelity
$\varepsilon_{\mathcal C}$. Given only $Z$, we minimize over measurable
decoders $P(z)\in\mathcal C$ to obtain $\mathcal R^\star_{\mathcal C}$,
\begin{equation}
 \begin{aligned}
 V_Z&=1-\mathbb E_Z\operatorname{Tr}(\mu_Z^2),\\
 \varepsilon_{\mathcal C}
 &=\mathbb E_x\min_{Q\in\mathcal C}[1-\operatorname{Tr}(Q\rho_x)],\\
 \mathcal R^\star_{\mathcal C}
 &=\inf_{P(\cdot)}\mathbb E_{x,\mathcal D}
 [1-\operatorname{Tr}(P(Z)\rho_x)] .
 \end{aligned}
 \label{eq:limits}
\end{equation}

\begin{thm}[Preparation from an encoded record]
\label{thm:preparation}
For any pure-state ensemble and nonempty compact $\mathcal C$,
\begin{equation}
 \frac{V_Z+\varepsilon_{\mathcal C}}{3}
 \le \mathcal R^\star_{\mathcal C}
 \le \left(1+\frac{1}{\sqrt{2}}\right)(V_Z+\varepsilon_{\mathcal C}) .
 \label{eq:risk}
\end{equation}
Both constants are sharp. For overlap estimation by
circuit inversion, $\mathcal R^\star_{\mathcal C}$ is the minimum mean
squared bias when the worst comparison state $\sigma$ is
chosen for each $(x,\mathcal D)$ [Eq.~(\ref{eq:delayed})].
\end{thm}

Thus $\mathcal R^\star_{\mathcal C}\to0$ exactly when both terms vanish.
The XXZ ends reveal what bond averages miss.
The Hubbard ladder tests which orbital configurations
the gates can reach. See the End Matter for the proof
and Ref.~\cite{Supplemental} for finite data, shared weights and
optimization.

\begin{figure*}[t]
\centering
\includegraphics[width=\textwidth]{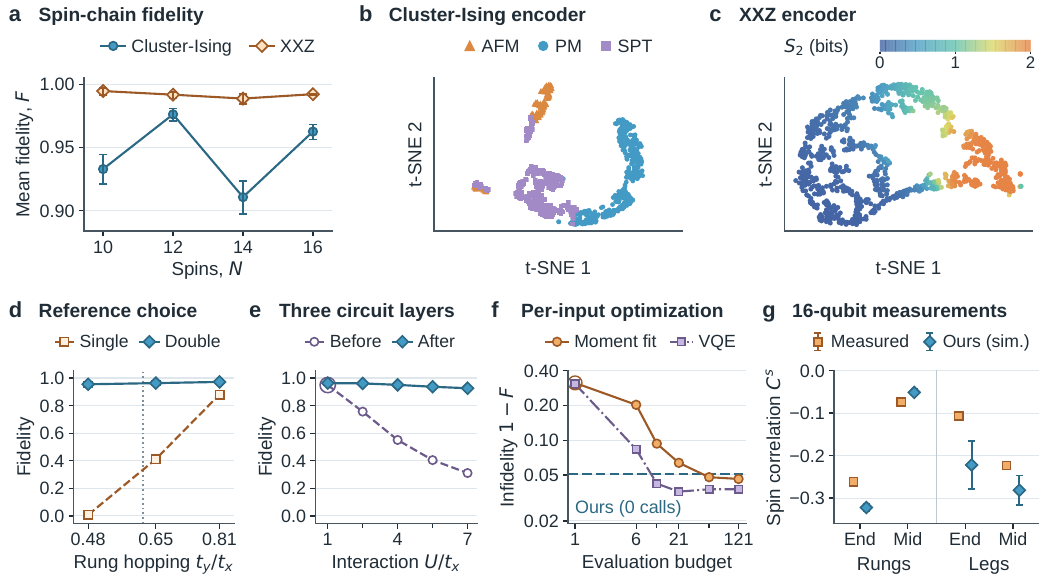}
\caption{\textbf{Spin chains and a half-filled $2\times4$ Hubbard ladder.}
(a) Mean fidelity at 8192 shots with 95\% bootstrap intervals over 819 test
states. Validation loss selects one of five fits per chain and size.
(b,c) Separate 16-spin t-SNE maps colored by phase or half-chain second
R\'enyi entropy, both withheld during training.
(d) Three-layer fidelity at $U/t_x=1$ from $\Phi_{0.68}$ or a learned
superposition of two determinants. The dotted line marks the $U=0$ crossing.
(e) Mean fidelity over the three hoppings in (d) before and after
the layers act on the superposition.
Bars in (d,e) give the SD of five training-set means (five starts,
two 4096-shot orbital records per point), often smaller than the symbols.
(f) Mean infidelity on 15 test states versus joint loss and gradient
evaluations per input. Our trained model (dashed) requires none.
(g) Connected $n_\uparrow-n_\downarrow$ correlations at $t_x=t_y=U/4$.
Squares show held-out measurements~\cite{Stanisic2022Hubbard,Phasecraft2022HubbardData} (SD over three runs).
Diamonds show noiseless predictions (SD over five training-set means).}
\label{fig:ground_states}
\end{figure*}

{\textit{From spin correlations to ground states.}---}
In both chains, mean test fidelity exceeds $0.90$ from
ten to sixteen spins [Fig.~\ref{fig:ground_states}(a)]. We use
Eq.~(\ref{eq:main_loss}) alone at fixed depth and shot count per chain.
For given couplings the moments determine the energy.
Excess energy divided by the gap bounds the weight
outside the ground space [Eq.~(\ref{eq:main_gap})]. For a unique
ground state this weight equals $1-F$.

In the open cluster-Ising chain,
\begin{equation}
 H_{\rm CI}=-\sum_i K_i-h_1\sum_i X_i-h_2\sum_i X_iX_{i+1},
 \label{eq:cluster_ising_hamiltonian}
\end{equation}
the cluster reference has eigenvalue $+1$ for each
stabilizer $K_i=Z_iX_{i+1}Z_{i+2}$. Local rotations and
nearest-neighbor $XX,ZZ$ gates dress it as the field and
exchange vary. Without phase labels, the encoder groups
states by antiferromagnetic (AFM), paramagnetic (PM)
and symmetry-protected topological (SPT) phase
[Fig.~\ref{fig:ground_states}(b)].

Reflection exchanges the two sublattice $X$ parities,
pairing the $(+,-)$ and $(-,+)$ sectors into doublets.
Each Hamiltonian term preserves both parities. The
relative phase drops out of the energy but can appear
through interference in full outcome probabilities.
Mean AFM fidelity is lower on doublets at every size.
At $N=10,14$ most missing weight lies in the orthogonal
partner. In a 4096-shot control, maximizing each record's
Born likelihood over five circuits recovers much of it~\cite{Supplemental}.

In the alternating XXZ chain,
\begin{equation}
 H_{\rm XXZ}=\sum_i J_i(X_iX_{i+1}+Y_iY_{i+1}+\Delta Z_iZ_{i+1}),
 \label{eq:xxz_hamiltonian}
\end{equation}
we set $J_i=J$ on odd bonds and $J_i=1$ on even bonds.
Dimerization competes with antiferromagnetic
order~\cite{Marquez2024XXZ}. The circuit fits one-site and nearest-neighbor
moments using $XX+YY$ and $ZZ$ rotations on alternating
bonds. On bond $(i,i+1)$, \mbox{$f_i=(1-\langle XX+YY+ZZ\rangle_i)/4$}
is the fidelity with the Bell state \mbox{$|\Psi^-\rangle=(|01\rangle-|10\rangle)/\sqrt2$}.
The four odd- and even-bond averages of $XX+YY$ and
$ZZ$ fix the difference $D_s=\bar f_{\rm odd}-\bar f_{\rm even}$
[Fig.~\ref{fig:protocol}(b)].

At $J=0$ and $\Delta=1$, even bonds form $|\Psi^-\rangle$ pairs,
leaving both ends free. The equiprobable edge states
$(|01\rangle\pm|10\rangle)/\sqrt2$ share all four exact averages.
Encoding these alone gives $V_Z=1/2$ and limits mean
fidelity to $1/2$ even with unrestricted gates. In the full
record, one $XX$ or $YY$ measurement across the ends
reveals the sign~\cite{Supplemental}.

Moving the strong bonds by one site changes the
half-chain entropy $S_2=-\log_2\operatorname{Tr}(\rho_{1:N/2}^2)$.
For 16 spins at $J\gg1$ the dimers lie within each half.
At $J=0$ one pair spans the cut and the ends can
contribute a second bit. The t-SNE map~\cite{vanDerMaaten2008TSNE}
tracks this change [Fig.~\ref{fig:ground_states}(c)]. Without entropy
labels, training reduces the mean absolute $S_2$ difference
between neighbors in the original code by a factor of 15
(End Matter). In separate runs at $M\ge2048$, an auxiliary
loss for predicting these bond averages from $Z$ more than
halved the frequency of nearly constant circuit
outputs~\cite[Fig.~S8]{Supplemental}.

\begin{figure*}[t]
\centering
\includegraphics[width=\textwidth]{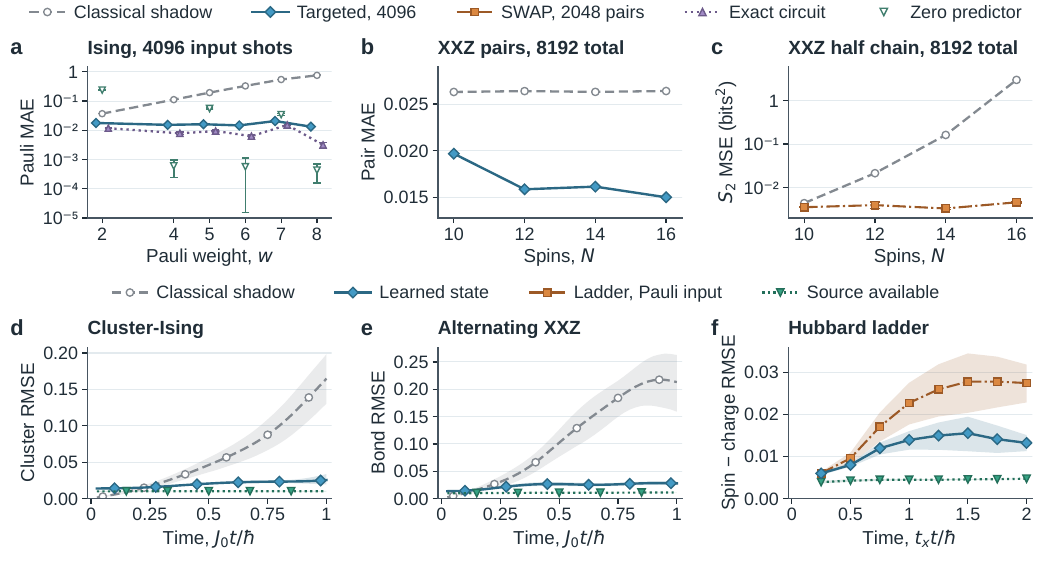}
\caption{\textbf{Targeted readout and quenches.}
Classical shadows use local Pauli bases.
(a) Cluster-Ising mean absolute error (MAE) at 4096 shots plus 4096 per targeted string.
(b,c) Validation-selected XXZ circuits use 4096 input and 4096 output copies per query.
Bars give SD over four sizes (a), three trials (b) or five (c).
(d--f) Root-mean-square error (RMSE) against exact dynamics at 8192 copies per time.
Changes from $t=0$ in the mean $ZXZ$ correlator (d) and
odd--even difference $D_s$ in Bell-state fidelity (e).
(f) Spin minus charge imbalance $R_s-R_c$.
Pointwise 95\% bootstrap bands resample 32 inputs per chain and 15 for the ladder.}
\label{fig:common_quench}
\end{figure*}

{\textit{Competing orbital occupations.}---}
On the half-filled $2\times4$ Fermi-Hubbard ladder,
$H=UV-t_xT_x-t_yT_y$, where $V$ counts doubly occupied
sites and $T_x,T_y$ sum hopping terms along legs and
rungs. At $U=0$ two orbitals of opposite rung parity
cross at $r=t_y/t_x=2\cos(2\pi/5)$. The Slater
determinants $\Phi_r$ at $r=0.50$ and $0.68$ differ in which
orbital holds one electron pair.

We measure occupations on 1024 copies and mix random
orbital pairs on 3072 more to measure hopping without
long parity strings~\cite{Zhao2021Fermionic,Wan2023Matchgate,Hearth2024Number}.
The moments set $\alpha$ in
$\cos\alpha\,|\Phi_{0.50}\rangle+\sin\alpha\,|\Phi_{0.68}\rangle$
and the angles of three layers generated by $V,T_x,T_y$~\cite{Wecker2015Variational}.
At weak repulsion, pair rotation keeps mean fidelity
above $0.95$ on both sides of the crossing [Fig.~\ref{fig:ground_states}(d)].
Stronger repulsion populates other configurations.
At $U/t_x=7$ the learned reference nearly saturates
the mean fidelity bound of $0.3114$ within this span~\cite{Supplemental}.
Three layers raise it to $0.9261$ [Fig.~\ref{fig:ground_states}(e)].

One pass sets all ten angles. On 15 test states our
mean fidelity exceeds the bounds for varying only $\alpha$
before fixed gates or using only $U$ as input (End Matter).
Fitting moments or running a variational quantum
eigensolver (VQE) with known couplings can yield higher
fidelity with separate optimization for each state
[Fig.~\ref{fig:ground_states}(f)].

Even at uniform hopping, open ends distinguish bonds.
We use three spatial averages $D,K_x,K_y$
from the 16-qubit Rainbow experiment~\cite{Stanisic2022Hubbard,Phasecraft2022HubbardData}
at $r=1$, beyond the training range $0.45$--$0.90$.
In all three runs, noiseless simulations of all 25 frozen
models reproduce the stronger antiferromagnetic
correlations on outer rungs and central leg bonds in the
held-out half of the on-site data [Fig.~\ref{fig:ground_states}(g)].
A uniform prediction gives slightly lower mean absolute
error over all 28 site pairs but more than twice our
error on the four rungs~\cite[Fig.~S14(f)]{Supplemental}.

{\textit{Shadow tomography.}---}
We can tailor measurements on $\widehat\rho$ to observables
chosen after data collection.
Random Pauli axes match a weight-$w$ string with
probability $3^{-w}$~\cite{Huang2020Shadows}. With aligned axes,
every fresh copy contributes. For cluster-Ising
strings $ZX^{w-2}Z$ at $w=5,7$, targeted readout lowers MAE
by factors of 12 and 26 relative to the input shadow and
improves on predicting zero [Fig.~\ref{fig:common_quench}(a)].

At 8192 copies per query for both methods, targeted
readout lowers XXZ pair MAE by $25$--$43\%$ [Fig.~\ref{fig:common_quench}(b)]. Measuring half-chain
purity with 2048 two-copy SWAP tests keeps the mean
squared error (MSE) in $S_2$ below $0.005\,\mathrm{bits}^2$ at all four sizes, a 649-fold
reduction at 16 spins relative to classical shadows
[Fig.~\ref{fig:common_quench}(c), End Matter].

{\textit{Quenches.}---}
In ten-spin chains we track the mean $ZXZ$ correlator
after quenching to $(h_1,h_2)=(1,0)$ in cluster-Ising
and $D_s$ after switching to uniform XXZ exchange
($J=\Delta=1$)~\cite{Jepsen2020Transport}. The change in either observable
$O$ probes $G(t)=V_t^\dagger O V_t-O$ in the initial state.
At short times the two terms nearly cancel on each
shadow snapshot. By $t=\hbar/J_0$, strings acting on more
than two spins carry $96.5\%$ of the squared
Hilbert--Schmidt norm of the evolved XXZ operator~\cite{Supplemental}.

Evolving $\widehat\rho$ keeps readout local as $O$ spreads.
Two settings suffice for cluster-Ising and three for XXZ.
Unitary evolution preserves fidelity, bounding the bias
in $\langle G(t)\rangle$ by $2\|G(t)\|_\infty\sqrt{1-F}$ (End Matter).
At 8192 copies per time, the circuit reduces RMSE
pooled over positive times by $73\%$ for cluster-Ising and $82\%$ for XXZ
relative to classical shadows [Fig.~\ref{fig:common_quench}(d,e)]~\cite[Table~S16]{Supplemental}.

On the ladder, a $\pi/4$ phase shift of both spin species
on the left half probes charge imbalance $R_c$.
Reversing the down-spin phase probes spin imbalance $R_s$.
At \mbox{$U_f=0$}, reflection symmetry and independent transport
give $R_s=R_c$. Interactions first separate the responses
at cubic order,
\begin{equation}
 R_s-R_c=\frac{U_f}{6t_x}\tau^3
 \sum_{b\in{\rm cut}}\langle K_{b\uparrow}K_{b\downarrow}\rangle
 +O(\tau^4),
 \label{eq:cut_pulse}
\end{equation}
where $\tau=t_xt/\hbar$ and $K_{b\sigma}$ denotes hopping across
bond $b$. The cubic coefficient is linear in $U_f/t_x$.
Its slope probes correlated hopping across the cut,
a four-fermion observable absent from training.
Nine simulated quenches ($U_f/t_x=0,\ldots,8$) per fixed
preparation give a mean slope of $0.1524$ across Rainbow
records and fits~\cite[Fig.~S22(a,b)]{Supplemental}.

On 15 separate test states ($t_{y,f}/t_x=0.68$, 2048 copies
per pulse), orbital measurements reduce RMSE by $23$--$44\%$
relative to Pauli measurements for $U_f/t_x=1,\ldots,8$~\cite[Fig.~S22(c)]{Supplemental}.
At $U_f/t_x=4$ it falls from $0.0221$ to $0.0126$
[Fig.~\ref{fig:common_quench}(f)].

{\textit{Cross-certification of quantum simulators.}---}
We infer $U$ from one simulator's record of a pure state
$\rho$ and apply $U^\dagger$ to another's output
$\sigma$~\cite{Elben2020Cross,Zhu2022CrossPlatform} [Fig.~\ref{fig:protocol}(c)].
Inversion directly measures the learned projector $\widehat\rho$.
The all-zero outcome has probability $q=\operatorname{Tr}(\widehat\rho\sigma)$.
Its frequency in $R$ ideal trials estimates the fidelity
$s=\operatorname{Tr}(\rho\sigma)$ with
\begin{equation}
 \operatorname{MSE}=(q-s)^2+\frac{q(1-q)}{R},\qquad
 \sup_\sigma(q-s)^2=1-F .
 \label{eq:delayed}
\end{equation}
Thus $1-F$ is the worst squared bias (Theorem~\ref{thm:preparation}).
For 992 ordered pairs of ten-spin XXZ states ($M=4096$,
$R=1024$), ideal inversion reduces the fidelity RMSE by
a factor of $7.8$, from $0.1559$ for a clipped classical
shadow estimate of $q$ to $0.0199$.
Pauli error rates $10^{-4}$ and $10^{-3}$ per one- and two-spin
gate raise the inversion RMSE to $0.1684$~\cite[Fig.~S26 and Table~S17]{Supplemental}.

{\textit{Conclusion.}---}
Our hybrid algorithm turns one equilibrium record into
a reusable preparation circuit for quenches chosen after
the experiment. Once trained, it sets all angles in one
pass without knowing the source couplings.
In both ten-spin chains, evolving the learned state keeps
readout local as operators spread. At equal copy count
per query, the rms quench error over positive times falls
by more than $70\%$ relative to classical shadows.
From three spatial averages measured on a 16-qubit
Hubbard ladder, we recover the pattern of antiferromagnetic
correlations in held-out data and simulate spin and
charge transport.

Training across molecular geometries could supply trial
states for phase estimation on early fault-tolerant processors.
In sensing, the return probability could probe a weak
field applied between preparation and inversion.
The ladder offers a cross-platform test. One simulator
could measure correlated hopping directly and share only
the three averages. A second could infer it from the cubic
term in $R_s-R_c$ by evolving the learned state.

\textit{Acknowledgments.}---X.T. acknowledges support from the National Key R\&D Program of China (No.~2025YFF0515504), the National Natural Science Foundation of China (No.~62401359), the State Key Laboratory of Photonics and Communications. Y.D.W. acknowledges funding from the National Natural Science Foundation of China (No.~12405022).

\bibliography{references}
\clearpage
\section*{End Matter}
\subsection*{What sets the preparation fidelity?}

{\textit{Proof of Theorem~\ref{thm:preparation}.}---}
For each code $Z$, the optimal decoder prepares a state
in $\mathcal C$ closest to the conditional mean $\mu_Z$ in
Hilbert--Schmidt distance. Between pure states this
squared distance is twice the infidelity. The residual
$\rho-\mu_Z$ is orthogonal in mean square to every function
of $Z$~\cite{Wolf1970Noisy}. With $V=V_Z=\mathbb E\|\rho-\mu_Z\|_2^2$ we obtain
\begin{equation}
 2\mathcal R^\star_{\mathcal C}
 =V+\mathbb E\operatorname{dist}^2(\mu_Z,\mathcal C).
 \label{eq:em_identity}
\end{equation}
For a measurable choice, enumerate a countable dense
subset of $\mathcal C$ and take the first state within a given
positive tolerance of the minimum distance. Write
$\varepsilon=\varepsilon_{\mathcal C}=\tfrac12\mathbb E\operatorname{dist}^2(\rho,\mathcal C)$.
The triangle inequality through $\rho$ bounds the rms
distance in Eq.~(\ref{eq:em_identity}) by \mbox{$\sqrt V+\sqrt{2\varepsilon}$}.

Revealing $\rho$ gives minimum risk $\varepsilon$. With $Z$ alone,
the best conditional fidelity over all pure outputs is
$\lambda_{\max}(\mu_Z)$~\cite{Fuchs2003Quantumness,Kueng2015Estimators}, whose mean is at most
$\sqrt{\mathbb E\operatorname{Tr}\mu_Z^2}=\sqrt{1-V}$. Together these bounds give
\begin{equation}
 \max\{\varepsilon,1-\sqrt{1-V}\}\le\mathcal R^\star_{\mathcal C}
 \le V+\varepsilon+\sqrt{2V\varepsilon}.
 \label{eq:em_bounds}
\end{equation}
Using $1-\sqrt{1-V}\ge V/2$ and $2\sqrt{V\varepsilon}\le V+\varepsilon$
gives Eq.~(\ref{eq:risk}). For distinct pure states the nonzero
eigenvalues of $\widehat\rho-\rho$ are $\pm\sqrt{1-F}$. Maximizing the
squared bias in Eq.~(\ref{eq:delayed}) for each source and record
therefore gives $1-F$. Averaging recovers the preparation
risk.

A single qubit establishes sharpness. The equiprobable
states $\cos a|0\rangle\pm\sin a|1\rangle$ share one code.
Allow any phase in $\cos b|0\rangle+e^{i\varphi}\sin b|1\rangle$ at fixed $b$,
with $0\le a,b\le\pi/2$. A known sign fixes the optimal
phase. Averaging over signs cancels the coherence, giving
\begin{align}
 V&=\tfrac12\sin^2(2a),\qquad \varepsilon=\sin^2(b-a),\nonumber\\
 \mathcal R^\star_{\mathcal C}
 &=\tfrac12[\sin^2(b-a)+\sin^2(b+a)] .
 \label{eq:em_sharp}
\end{align}
As $a\to0$, the ratio of risk to $V+\varepsilon$ tends to $1/3$
for $b=0$ and to $1+1/\sqrt2$ for $b=(1+\sqrt2)a$.

{\textit{Orbital mixing on the Hubbard ladder.}---}
The mean fidelity of $0.9490$ on 15 equally weighted
holdout states reveals how the record controls the
circuit. At fixed $U$, varying $t_y/t_x$ redistributes a
pair between orbitals of opposite rung parity. Given
$U$ alone, the optimal decoder prepares a leading
eigenstate of $\mathbb E[\rho\mid U]$, giving mean fidelity $0.9213$.
Varying only $\alpha$ before fixed gates confines all outputs
to one two-dimensional subspace. The two largest
eigenvalues of $\mathbb E\rho$ sum to $0.9355$, the greatest mean
weight in any such subspace. Exceeding both bounds
requires the record to distinguish states at fixed $U$
and to set gates beyond the pair rotation~\cite[Sec.~IV.B]{Supplemental}.

{\textit{Energy and coherence.}---}
Write the source Hamiltonian as $H=c^{\mathsf T}A$, with
couplings $c$ and observables $A$. Their moments
$m(\rho)=\operatorname{Tr}(\rho A)$ fix the ground energy. Let $p_0$
be the ground-space weight of $\widehat\rho$. Each excitation
costs at least the gap $\gamma$, taken on the ladder in the
common particle-number sector~\cite{Swingle2014Local,Hangleiter2017Direct}. Hence
\begin{equation}
 1-p_0\le c^{\mathsf T}[m(\widehat\rho)-m(\rho)]/\gamma .
 \label{eq:main_gap}
\end{equation}
For a unique ground state $p_0=F$. If every source
has this property, replace $\widehat\rho$ in Eq.~(\ref{eq:main_gap}) by an
independent draw at fixed $Z$. The mean left side
is then $V_Z$. For any moment predictor $h(Z)$,
write $r=m(\rho)-h(Z)$, $a=c/\gamma$ and $\bar a_Z=\mathbb E[a\mid Z]$.
Averaging gives, for finite second moments~\cite{Supplemental},
\[
 V_Z\le-\mathbb E[(a-\bar a_Z)^{\mathsf T}r]
 \le\sqrt{\mathbb E\|a-\bar a_Z\|^2\,\mathbb E\|r\|^2}.
\]
Predicting the four XXZ bond averages accurately thus
certifies small $V_Z$ when $c/\gamma$ varies little at fixed $Z$.
With finite shots, the prediction error \mbox{$\|\widehat m-h(Z)\|$}
and sampling error $\|\widehat m-m(\rho)\|$ together bound $\|r\|$.

At degeneracy $1-F=(1-p_0)+(p_0-F)$. The second
term measures weight in orthogonal ground states at
no energy cost. In cluster-Ising doublets both sublattice
parities are conserved, so the Hamiltonian terms are
insensitive to the relative phase. The orthogonal partner
accounts for $87.7\%$ of the mean AFM infidelity at
$N=14$ in the 4096-shot control~\cite[Table~S3]{Supplemental}.

{\textit{Phase and entanglement in the code.}---}
We train without phase or entropy labels.
For each of 819 test records per chain at $N=16$, we
find the 15 nearest neighbors in the 64-dimensional
code before t-SNE projection [Fig.~\ref{fig:ground_states}(b,c)]. Training
raises the fraction of neighbors in the same cluster-Ising
phase from $88.3\%$ to $95.6\%$.
In XXZ the mean absolute difference in half-chain $S_2$
falls from $0.645$ to $0.042$ bits. Both trends persist for
5, 10, 30 and 50 neighbors~\cite[Secs.~III.C and III.D]{Supplemental}.

At $J=0$, $\Delta=1$, the two equiprobable XXZ edge
Bell states have the same $S_2=2$ bits, one from the
central singlet and one from the ends. Their end
correlations $\langle X_1X_N\rangle$ have opposite signs.
Of nine equally likely endpoint Pauli settings, $XX$
and $YY$ reveal the sign. All $M$ independent shots
miss both with probability $(7/9)^M$. The signs then
remain equally likely, so the optimal estimate of a
quantity with values $g_\pm$ is their mean. Thus~\cite[Sec.~III.E]{Supplemental}
\begin{equation}
 \inf_{\widehat g(\mathcal D)}\mathbb E(\widehat g-g)^2
 =\tfrac14(g_+-g_-)^2(7/9)^M .
 \label{eq:em_edge_risk}
\end{equation}
The minimum MSE is zero for $S_2$ and $(7/9)^M$ for
the end correlation. If both states are reachable, the
minimum mean infidelity is $(7/9)^M/2$.

Across the XXZ family we measure half-chain purity
by SWAP on 2048 prepared pairs [Fig.~\ref{fig:common_quench}(c)].
Outcomes $\pm1$ bound its sampling variance by $1/2048$.
The overlap of two local Pauli snapshots can grow
exponentially with subsystem size. At 16 spins, 245 of
819 raw classical shadow estimates from 8192 shots lie
outside $[2^{-8},1]$. We clip both purity estimates to this
interval before taking $-\log_2$~\cite[Table~S14]{Supplemental}.

\clearpage
\subsection*{Many-spin correlations from local readout}

\begin{figure}[H]
\centering
\includegraphics[width=86mm]{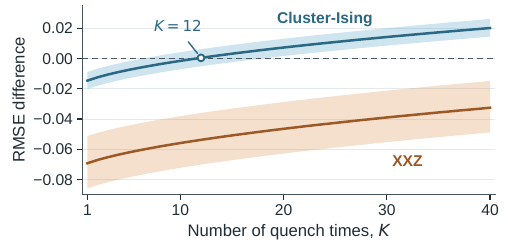}
\caption{\textbf{Sharing 8192 copies across $K$ quench times.}
Circuit RMSE minus the RMSE of a classical shadow
truncated at Pauli weight six. Negative values favor the
circuit. We track changes in the mean $ZXZ$ correlator
(cluster-Ising) and the odd--even difference $D_s$ in
Bell-state fidelity (XXZ). The circle marks the first sign
change for cluster-Ising. Shading gives pointwise 95\%
intervals from 10\,000 paired bootstrap resamples of 32
initial states per chain.}
\label{fig:reuse}
\end{figure}

After an XXZ quench, measurements on neighboring
spins probe initial correlations involving seven or more
spins. Their rms contribution to the response exceeds
the circuit's total rms error even when 40 times share
a budget of 8192 copies [Fig.~\ref{fig:reuse}].

In the ten-spin chains of Fig.~\ref{fig:common_quench}(d,e) we measure
the change in the mean $ZXZ$ correlator for cluster-Ising
or in the odd--even difference $D_s$ in Bell-state fidelity
for XXZ. For either observable $O$ the response is
$\operatorname{Tr}[\rho G(t)]$, with
\begin{equation*}
 G(t)=V_t^\dagger O V_t-O
     =it[H_f,O]/\hbar+O(t^2).
\end{equation*}
The two terms in $G(t)$ cancel at $t=0$ on every
classical shadow snapshot. The variance is therefore
of order $t^2$ at short times. As the operator spreads,
longer Pauli strings enter the response. For a string
of weight $w$, all $w$ local axes must match, an event of
probability $3^{-w}$ per shot.

Evolving the prepared state keeps the measurement
local at every time. Two alternating $X,Z$ settings give
the mean $ZXZ$ correlator. Measuring all spins along
$X$, $Y$ or $Z$ gives $D_s$ in three settings. Independent
readouts at zero and $t$ contribute sampling noise at
both times. The same circuit prepares the initial state
for both, so the preparation bias cancels at $t=0$.
For pure states $\|\widehat\rho-\rho\|_1/2=\sqrt{1-F}$ gives
\begin{equation}
 |b(t)|=|\operatorname{Tr}[(\widehat\rho-\rho)G(t)]|
 \le 2\sqrt{1-F}\,\|G(t)\|_\infty .
 \label{eq:em_response}
\end{equation}

{\textit{Cost of a time trace.}---}
We share the 8192 copies used for one time in
Fig.~\ref{fig:common_quench}(d,e) across the entire trace. A classical
shadow uses all 8192 source measurements at every time.
The circuit reuses the angles inferred from the first
4096 shots. Each readout needs a fresh preparation.
Of the $R=4096$ remaining copies, $n_0$ give a common
estimate at zero and $n_t$ serve each of $K$ positive
times. For ideal gates the mean squared error per time is
\begin{equation}
 {\cal E}_K=\overline{b(t)^2}+A_0/n_0+A_+/n_t ,
 \qquad n_0+Kn_t=R .
 \label{eq:em_times}
\end{equation}
For $g$ equally sampled settings, $A=g\sum_s\operatorname{Var}(Y_s)$.
Each score $Y_s$ uses the full bit string in setting $s$,
retaining covariances among terms measured together.
We average over inputs and fits at zero ($A_0$) and over
inputs, fits and positive times ($A_+$)~\cite[Sec.~VI.C]{Supplemental}.

Each of the 40 positive times enters a uniform sample
of $K$ distinct times with probability $K/40$. Thus the
mean squared bias is independent of $K$. The estimate
at zero correlates errors across times. These covariances
drop out because Eq.~(\ref{eq:em_times}) averages squared errors.

Treating the shot counts as continuous variables,
we obtain the optimal ratio \mbox{$n_0/n_t=\sqrt{KA_0/A_+}$} and
\begin{equation}
 \min{\cal E}_K=\overline{b(t)^2}
       +(\sqrt{A_0}+\sqrt{KA_+})^2/R .
 \label{eq:em_optimal}
\end{equation}
The leading sampling term $KA_+/R$ grows linearly
with $K$. For a classical shadow the expected MSE per
time stays constant.

For Fig.~\ref{fig:reuse} we assume equal variances when allocating
copies, giving $n_t=\operatorname{round}[R/(K+\sqrt K)]$ and
$n_0=R-Kn_t$. We evaluate the actual variances from
Born probabilities and use the integer counts in each
setting. In both chains the circuit gives lower RMSE
than the full classical shadow for all $K$ through 40.
Truncating the Pauli expansion
at weight six gives the lowest shadow RMSE among
the four cutoffs $2,4,6,8$ on both test sets~\cite[Table~S16]{Supplemental}.

{\textit{Which correlations carry the response?}---}
Truncation discards the strings least likely to match
the measured axes. For $G(t)=\sum_P d_P(t)P$, the bias
at cutoff six is
\begin{equation}
 -\langle G_{>6}(t)\rangle_\rho
   =-\sum_{P:\,w(P)>6}d_P(t)\langle P\rangle_\rho .
 \label{eq:em_truncation}
\end{equation}
The initial state determines which terms reinforce
one another and which cancel. This bias persists at
fixed cutoff as the number of shots grows.

For cluster-Ising the omitted signal has rms magnitude
$0.0183$ across 32 initial states and 40 positive times.
Reusing the truncated shadow gives lower error beyond
the crossing near $K=12$ (95\% bootstrap range 7--18).

In XXZ the omitted signal has rms magnitude $0.0827$.
At $K=40$, measuring the evolved state with 88 copies
per positive time gives a total RMSE of $0.0607$.
On the Hubbard ladder, spin and charge imbalances
likewise probe a four-fermion correlation. The cubic
term in $R_s-R_c$ measures correlated hopping across
the cut in the initial state [Eq.~(\ref{eq:cut_pulse})].

\end{document}


\raggedbottom
\setlength{\intextsep}{10pt plus 2pt minus 2pt}
\setlength{\textfloatsep}{12pt plus 2pt minus 2pt}
\setlength{\floatsep}{10pt plus 2pt minus 2pt}
\clubpenalty=5000
\widowpenalty=5000

\title{Supplemental Material for\texorpdfstring{\\}{ }``Learning to Prepare Many-Body States from Randomized Measurements''}
\author{Tailong Xiao}%
\email{tailong\_shaw@sjtu.edu.cn}
\affiliation{State Key Laboratory of Photonics and Communications, Institute for Quantum Sensing and Information Processing, Shanghai Jiao Tong University, Shanghai 200240, P.R.  China}%
 \affiliation{Hefei National Laboratory, Hefei, 230088, P.R. China}
\affiliation{Shanghai Research Center for Quantum Sciences, Shanghai, 201315, P.R. China}

\author{Hang Xu}%
\affiliation{State Key Laboratory of Photonics and Communications, Institute for Quantum Sensing and Information Processing, Shanghai Jiao Tong University, Shanghai 200240, P.R.  China}%

\author{Ya-Dong Wu}
\affiliation{
John Hopcroft Center for Computer Science, Shanghai Jiao Tong University, Shanghai 200240, P.R.  China
}

\author{Qi Zhao}
\affiliation{
QICI Quantum Information and Computation Initiative, School of Computing and Data Science,
The University of Hong Kong, Pokfulam Road, Hong Kong}

\author{Jianping Fan}
\affiliation{Institute of Trustworthy Embodied Artificial Intelligence, Fudan University, Shanghai 200433, P.R. China}

\author{Guihua Zeng}\email{ghzeng@sjtu.edu.cn}
\affiliation{State Key Laboratory of Photonics and Communications, Institute for Quantum Sensing and Information Processing, Shanghai Jiao Tong University, Shanghai 200240, P.R.  China}%
 \affiliation{Hefei National Laboratory, Hefei, 230088, P.R. China}
\affiliation{Shanghai Research Center for Quantum Sciences, Shanghai, 201315, P.R. China}

\maketitle

\setcounter{equation}{0}
\setcounter{figure}{0}
\setcounter{table}{0}
\setcounter{secnumdepth}{2}
\renewcommand{\theequation}{S\arabic{equation}}
\renewcommand{\thefigure}{S\arabic{figure}}
\renewcommand{\thetable}{S\arabic{table}}

\makeatletter
\newcommand{\SMindex}[2]{%
  \addtocontents{toc}{\protect\SMsetindex{#1}{#2}}}
\newcommand{\SMsetindex}[2]{%
  \def\SMfigures{#1}\def\SMtables{#2}}
\newcommand{\SMlinks}[2]{%
  \let\SMsep\@empty
  \@for\SMkey:=#2\do{%
    \SMsep\ref{#1:\SMkey}\def\SMsep{,\hspace{.25em}}}}

\begingroup
  \hypersetup{linkcolor=black!75!cyan}%
  \def\SMcolumns#1#2#3{%
    \hfill\makebox[.175\linewidth][c]{#1}%
    \makebox[.14\linewidth][c]{#2}\makebox[.06\linewidth][r]{#3}\par}
  \let\l@title\@gobbletwo
  \let\toc@post\@empty
  \def\toc@pre{%
    \SMsetindex{}{}%
    \parindent=0pt\parskip=0pt
    \fontsize{9.5}{12.7}\selectfont
    \noindent\textbf{Section}%
    \SMcolumns{\textbf{Figures}}{\textbf{Tables}}{\textbf{Page}}%
    \vskip 2pt\hrule height .45pt}
  \def\l@section#1#2{%
    \par\addvspace{4pt}%
    \begingroup
      \bfseries\def\numberline##1{\makebox[3em][l]{\if\relax\detokenize{##1}\relax\else##1.\fi}}%
      \noindent#1\SMcolumns{}{}{#2}%
    \endgroup}
  \def\l@subsection#1#2{%
    \begingroup
      \def\numberline##1{\makebox[1.8em][l]{##1.}}%
      \noindent\hspace*{3em}#1%
      \SMcolumns{\SMlinks{fig}{\SMfigures}}{\SMlinks{tab}{\SMtables}}{#2}%
    \endgroup
    \SMsetindex{}{}}
  \vspace*{-21pt}
  \tableofcontents
\endgroup
\makeatother

\section{Learning a circuit from randomized measurements}
\label{sec:model}

From one equilibrium record $\mathcal D_M$ of $M$ shots, the trained
model sets all angles of the preparation circuit $U(\bm\theta)$.
Each run prepares a fresh copy of the inferred state $\widehat\rho$.
We can vary the Hamiltonian of a quench or choose a new observable.
Running $U^\dagger$ on a second state measures its overlap with
$\widehat\rho$. Within a family at fixed size, all sources share
the gate sequence and the map from records to angles.

\subsection{Encoding a measurement record}
\label{sec:spin_encoder}

The two spin chains and the Hubbard ladder use different information
from a shot. In the chains, adjacent sites share interaction terms,
whereas the order of repeated shots has no physical significance.
We keep the sites in order and pool the shots symmetrically.
On the ladder, site occupations and orbital rotations give three
moments per record. Those moments enter an affine map directly
(Sec.~\ref{sec:orbital_readout}).

For the spin encoder, $b_{mi}\in\{X,Y,Z\}$ is the axis measured
on spin $i$ in shot $m$ and $s_{mi}\in\{0,1\}$ is the outcome bit.
A signed unit vector in the measured direction records both,
\begin{equation}
\bm{x}_{m,i}
=
\bigl(1 - 2 s_{mi}\bigr)\,
\mathrm{onehot}(b_{mi})
\in \mathbb{R}^{3}.
\label{eq:signed_pauli_token}
\end{equation}
A learned projection embeds this vector at position $i$,
\begin{equation}
\bm{e}_{m,i} = W_{\mathrm{in}} \bm{x}_{m,i} + \bm b_{\rm in}+\bm{p}_{i},
\label{eq:token_embedding}
\end{equation}
where $W_{\mathrm{in}} \in \mathbb{R}^{d_t \times 3}$ and
$\bm p_i\in\mathbb R^{d_t}$ encodes position. The position vectors are sinusoidal in
cluster-Ising and learned in XXZ. Stacking the $N$ embeddings in site
order gives $E_m$. Two convolutions of width three with one site of
padding on each side let a feature depend on up to five consecutive
spins, enough to include a cluster stabilizer $Z_iX_{i+1}Z_{i+2}$,
\begin{align}
H^{(1)}_m &= \mathrm{GELU}\!\left(\mathrm{Conv1D}_1(E_m)\right), \\
H^{(2)}_m &= \mathrm{GELU}\!\left(\mathrm{Conv1D}_2(H^{(1)}_m)\right),
\end{align}
where GELU is the Gaussian error linear unit. Averaging over sites
gives one vector per shot,
\begin{equation}
\bm{v}_m = \frac{1}{N}\sum_{i=1}^{N} H^{(2)}_m(:,i) \in \mathbb{R}^{d_h}.
\label{eq:shot_embedding}
\end{equation}

Each row of $V=[\bm v_1,\dots,\bm v_M]^\top\in\mathbb R^{M\times d_h}$
now describes one shot. The attention block uses queries $Q$ and
takes both keys and values from $K$. With multihead attention (MHA),
layer normalization (LN) and a feedforward network (FFN), it reads
\begin{align}
\mathrm{SAB}(Q,K)
&=
\mathrm{LN}_2\!\Bigl(
\tilde{H} + \mathrm{FFN}(\tilde{H})
\Bigr), \\
\tilde{H}
&=
\mathrm{LN}_1\!\Bigl(
Q + \mathrm{MHA}(Q,K,K)
\Bigr),
\end{align}
with the self-attention output $V'=\mathrm{SAB}(V,V)$. To pool the rows
$\bm v'_m$, we use one learned query for attention pooling (PMA)
alongside the mean and componentwise maximum,
\begin{align}
\bm{a} &= \mathrm{PMA}(V'), \\
\bar{\bm{v}} &= \frac{1}{M}\sum_{m=1}^{M}\bm{v}'_m, \\
\bm{v}_{\max} &= \max_{m=1,\dots,M}\bm{v}'_m ,
\end{align}
and concatenate the three summaries,
\begin{equation}
\bm{g} = [\bm{a};\bar{\bm{v}};\bm{v}_{\max}] \in \mathbb{R}^{3d_h}.
\label{eq:hybrid_pool}
\end{equation}

After layer normalization, two affine layers with a GELU between
them produce the code
\begin{equation}
\bm{z} = E_\phi(\mathcal{D}_M)
= f_{\mathrm{readout}}(\bm{g}) \in \mathbb{R}^{d_z}.
\label{eq:latent_vector}
\end{equation}
The spin models in Fig.~2 of the Letter use four attention heads
and $(d_t,d_h,d_z)=(16,128,64)$. Permuting the shots permutes the rows
of $V'$ and leaves all three summaries unchanged. The encoder weights $\phi$
therefore define a map from an unordered collection of shots to a single
code. A shared affine map gives the raw angles,
\begin{equation}
\bm{\theta}_{\mathrm{raw}} = W_\theta \bm{z} + \bm{b}_\theta.
\label{eq:param_head}
\end{equation}
We group these angles into $L$ circuit layers and normalize each layer,
\begin{equation}
\bm{\theta}_{\ell}
=
\pi\,
\frac{\bm{\theta}_{\ell,\mathrm{raw}}}
{\max\!\bigl(\|\bm{\theta}_{\ell,\mathrm{raw}}\|_2,\varepsilon\bigr)},
\qquad \ell=1,\dots,L,
\label{eq:layer_norm_params}
\end{equation}
where $\varepsilon=10^{-8}$. The affine map and normalization together
give $\bm\theta=g_\eta(\bm z)$ with $\eta=(W_\theta,\bm b_\theta)$.

\subsection{Local moments and the likelihood of a full outcome}
\label{sec:unified_objective}

The moments in Eq.~(1) of the Letter determine the energy at any
given couplings. Within a degenerate ground space, states of the same
energy can differ in correlations that extend across the chain.
The likelihood assigns a probability to each complete outcome string
and can distinguish such states (Sec.~\ref{sec:ci_likelihood}).

We average the loss over records. In the spin chains of Fig.~2 of the
Letter the same shots supply the input and the training targets.
The XXZ edge tests (Sec.~\ref{sec:edge_tests}) and Hubbard ladder
(Sec.~\ref{sec:ladder_training}) use an independent target record
for each input from the same source.
For a Pauli string $O=\prod_{i\in A}\sigma_i^{\alpha_i}$, let
$I_O(m)=\prod_{i\in A}\mathbf{1}[b_{mi}=\alpha_i]$ and
$n_O=\sum_{m=1}^{M}I_O(m)$. Its measurement estimate is the conditional
average over matching bases,
\begin{equation}
\widehat o_O(\mathcal{D}_M)=
\frac{\sum_{m=1}^{M}I_O(m)\prod_{i\in A}(-1)^{s_{mi}}}
{\max(n_O,1)}.
\label{eq:sm_measurement_estimate}
\end{equation}
A string with no matching shot receives the estimate zero.
Section~\ref{sec:shadow_controls} compares this normalization with
the classical shadow estimator. Grouping strings by their physical
role in the Hamiltonian gives the moment loss
$\mathcal L_m=\mathcal L_{\mathcal O}$ for a single spin record,
\begin{equation}
\mathcal{L}_{\mathcal{O}}=
\sum_g\frac{w_g}{|\mathcal{O}_g|}
\sum_{O\in\mathcal{O}_g}
\bigl[\operatorname{Tr}(\widehat\rho O)-\widehat o_O\bigr]^2,
\qquad
\widehat\rho=|\psi_{g_\eta(E_\phi(\mathcal{D}_M))}\rangle
\langle\psi_{g_\eta(E_\phi(\mathcal{D}_M))}|.
\label{eq:sm_observable_loss}
\end{equation}
In cluster-Ising the families $\mathcal O_g$ measure the field,
exchange and cluster terms, $\{X_i\}$, $\{X_iX_{i+1}\}$ and
$\{Z_iX_{i+1}Z_{i+2}\}$. Each has weight $w_g=1/3$.
In XXZ we include $\{\sigma_i^\alpha\}$ and
$\{\sigma_i^\alpha\sigma_{i+1}^\alpha\}$ for each $\alpha=x,y,z$.
Each of these six families also has weight $1/3$, giving total
weight one each to the single-site and bond contributions.

For shot $m$, let $|\boldsymbol{s}_{m,\boldsymbol b_m}\rangle$ be the
product eigenstate fixed by the measured axes and outcome bits.
Its Born probability under the prepared state enters the negative
log likelihood in bits per spin per shot,
\begin{equation}
\mathcal{L}_{\mathrm{NLL}}=-\frac{1}{MN}\sum_{m=1}^{M}
\log_2\max\!\left[
\langle\boldsymbol{s}_{m,\boldsymbol b_m}|\widehat\rho|
\boldsymbol{s}_{m,\boldsymbol b_m}\rangle,10^{-8}\right].
\label{eq:sm_likelihood_loss}
\end{equation}
For both chains in the Letter, $\lambda_{\mathrm{NLL}}=0.1$.
We evaluate the $M$ amplitudes in batches of $512$ and differentiate
through the simulated state to train the encoder and angle map.

In a separate XXZ comparison, the same data also train an affine
map $h_\chi(\bm z)=W_{\mathrm p}\bm z+\bm b_{\mathrm p}$ to read the
bond alternation directly from the code. Its $K=4$ targets are the
odd- and even-bond averages of $\widehat{XX}+\widehat{YY}$ and
$\widehat{ZZ}$. We add $\lambda_{\rm phys}(t)\mathcal L_{\rm phys}$
to the loss for each record, with
\begin{equation}
\mathcal{L}_{\mathrm{phys}}=\frac{1}{K}
\|h_\chi(\bm z)-\widetilde{\bm f}(\mathcal{D}_M)\|_2^2,
\qquad
\widetilde f_k=\frac{\widehat f_k-\mu_k}{\max(\sigma_k,10^{-3})}.
\label{eq:sm_physical_loss}
\end{equation}
We fix the targets during differentiation and compute their means
$\mu_k$ and population standard deviations $\sigma_k$ on the training
set. The weight at epoch $t$ is
\begin{equation}
\lambda_{\mathrm{phys}}(t)=
\begin{cases}
0.05\,t/5,&1\leq t\leq5,\\
0.0125,&t>5.
\end{cases}
\label{eq:sm_physical_schedule}
\end{equation}
For a constant code, predicting the training mean of each
target minimizes the loss at
$K^{-1}\sum_k\operatorname{Var}_{\mathrm{train}}(\widetilde f_k)$.
Variation in bond correlations therefore penalizes a constant code
even before the circuit responds to the input. At the decoupled XXZ
point the two edge Bell states share these four averages.
Section~\ref{sec:circle} identifies the shots that resolve their
relative sign. The spin results in the Letter use Eq.~(1) alone.
We use no phase labels or additional losses for views, variances or
covariances in either comparison.

\section{Limits on preparation fidelity}
\label{sec:learning_theory}

\subsection{Which states can a circuit recover from a record?}
\label{sec:posterior}\label{sec:latent_certificate}

A decoder must prepare the same state for every source that yields
the same code. In the XXZ chain the two signs of the edge coherence
can give identical bond averages (Sec.~\ref{sec:circle}). On the
Hubbard ladder even exact knowledge of the state leaves a preparation
error if the circuit can only mix two fixed determinants
(Sec.~\ref{sec:fixed_span_example}). Theorem~1 of the Letter relates
these two constraints to the best achievable mean fidelity.

Fix the training data and the encoder. Write $D$ for the record
$\mathcal D_M$ and $x$ for the source label, including the chosen
branch of a degenerate ground space. We allow any joint distribution
of $x$ and $D$ with pure source states $\rho_x$. For a given value
$z$ of $Z=E_\phi(D)$, the conditional mean state
$\mu_z=\mathbb E_{x\mid Z=z}[\rho_x]$ weights the sources by their
probabilities after observing $z$. The conditional fidelity of a pure
output $P(z)$ is $\operatorname{Tr}(P(z)\mu_z)$.

Let $\mathcal C$ be a nonempty compact set of reachable pure projectors
in finite dimension. Averaging the best conditional fidelity over
codes gives $B_{\mathcal C}(Z)$. With unrestricted pure outputs a leading
eigenvector of $\mu_z$ is optimal, giving the upper bound $B(Z)$,
\begin{equation}
 1-\mathcal R^\star_{\mathcal C}
 = B_{\mathcal C}(Z)=\mathbb E\max_{P\in\mathcal C}\operatorname{Tr}(P\mu_Z)
 \le B(Z)=\mathbb E\lambda_{\max}(\mu_Z).
 \label{eq:conditional_optimum}
\end{equation}
Choosing the first maximizer on successively finer finite nets of
$\mathcal C$ gives measurable decoders approaching the optimum.
For $Z=D$, $B(D)$ is the optimal fidelity for a fixed
measurement~\cite{Fuchs2003Quantumness,Kueng2015Estimators}.
The mean infidelity of a trained decoder can now be written as
\begin{equation}
 1-\mathbb E F=
 \underbrace{1-B(D)}_{\rm measurement}
 +\underbrace{B(D)-B(Z)}_{\rm encoding}
 +\underbrace{B(Z)-B_{\mathcal C}(Z)}_{\rm circuit}
 +\underbrace{B_{\mathcal C}(Z)-\mathbb E F}_{\rm fitted\ map}
 \label{eq:four_risks}
\end{equation}
The first three terms sum to $\mathcal R^\star_{\mathcal C}$.
The last is the error above the best decoder for this encoder and
circuit family. All four terms are nonnegative. In particular
$\mu_Z=\mathbb E[\mu_D\mid Z]$, so convexity of $\lambda_{\max}$
gives $B(D)\ge B(Z)$.

\paragraph{Ambiguity and the distance to reachable states.}
Draw $x$ and $y$ independently from the source distribution conditioned
on the same code $Z$. Their mean infidelity $V=V_Z$ measures how much
the source can vary at fixed code. With $\|\cdot\|_2$ the
Hilbert--Schmidt norm, conditional averaging gives
\begin{equation}
 V=\mathbb E[1-\operatorname{Tr}(\rho_x\rho_y)]
 =\mathbb E\|\rho_x-\mu_Z\|_2^2
 =V_D+\mathbb E\|\mathbb E[\rho_x\mid D]-\mu_Z\|_2^2 .
 \label{eq:posterior_variance}
\end{equation}
Here $V_D$ is the ambiguity of the full record. The second term in the
last expression is the additional uncertainty from encoding.
For pure projectors $2[1-\operatorname{Tr}(\rho_xP)]=\|\rho_x-P\|_2^2$.
The residual $\rho_x-\mu_Z$ is orthogonal in mean square to any function
of $Z$. Minimizing the resulting squared loss~\cite{Wolf1970Noisy}
leaves the distance to the nearest reachable state,
\begin{equation}
 2\mathcal R^\star_{\mathcal C}
 = V+\mathbb E\operatorname{dist}(\mu_Z,\mathcal C)^2 .
 \label{eq:distance_identity}
\end{equation}
If the decoder knew $x$ exactly, its least mean infidelity would be
$\varepsilon=\varepsilon_{\mathcal C}
=\tfrac12\mathbb E\operatorname{dist}(\rho_x,\mathcal C)^2$.
The triangle inequality through $\rho_x$ bounds the rms distance
in Eq.~(\ref{eq:distance_identity}) by $\sqrt V+\sqrt{2\varepsilon}$.
Conversely, knowing $x$ can only reduce the risk, and even an unrestricted
output satisfies $B(Z)^2\le\mathbb E\operatorname{Tr}(\mu_Z^2)=1-V$.
Together these inequalities give
\begin{equation}
 \max\{\varepsilon,1-\sqrt{1-V}\}\le\mathcal R^\star_{\mathcal C}
 \le V+\varepsilon+\sqrt{2V\varepsilon}.
 \label{eq:refined_limits}
\end{equation}
Since $1-\sqrt{1-V}\ge V/2$ and $2\sqrt{V\varepsilon}\le V+\varepsilon$,
we recover Eq.~(3) of the Letter. The same risk governs a later
overlap measurement. For each realized source and record,
the largest absolute expectation of $P-\rho_x$ over comparison
states is $\sqrt{1-\operatorname{Tr}(P\rho_x)}$
(Sec.~\ref{sec:delayed}). Squaring this worst-case bias before
averaging gives exactly the preparation risk.

\paragraph{Saturating both constants with a qubit.}
Let $Z$ be constant and take equiprobable sources
$\cos a|0\rangle\pm\sin a|1\rangle$ for $0\le a\le\pi/4$. They are ground
states of $-\cos(2a)\sigma_z\mp\sin(2a)\sigma_x$.
Let the circuit prepare $\cos b|0\rangle+e^{i\phi}\sin b|1\rangle$
for any phase $\phi$, with $b\in[0,\pi/2]$ fixed. The best phase for a known
source matches its sign. Without that information the two signs cancel
the off-diagonal entries of $\mu_Z$, giving
\begin{equation}
 V=\tfrac12\sin^2(2a),\qquad \varepsilon=\sin^2(b-a),\qquad
 \mathcal R^\star_{\mathcal C}=\tfrac12[\sin^2(b-a)+\sin^2(b+a)] .
 \label{eq:sharpness}
\end{equation}
As $a\to0$ the ratio $\mathcal R^\star_{\mathcal C}/(V+\varepsilon)$
tends to $1/3$ for $b=0$ and to $1+1/\sqrt2$ for $b=(1+\sqrt2)a$.
The distance argument applies to restricted prediction in a Hilbert
space. A single qubit with continuous phase control already realizes
both limiting constants.

\paragraph{A fixed preparation subspace.}
For a circuit that can prepare every pure state in a subspace with
projector $\Pi$, the source weight outside that subspace sets
$\varepsilon_{\mathcal C}$. This case gives the stronger upper bound
\begin{equation}
 \max\{1-B(Z),\varepsilon_{\mathcal C}\}\le\mathcal R^\star_{\mathcal C}
 \le 1-B(Z)+\varepsilon_{\mathcal C}.
 \label{eq:span_risk}
\end{equation}
If $u$ is a leading unit eigenvector of $\mu_Z$ with eigenvalue
$\lambda$, then $\Pi\mu_Z\Pi\ge\lambda\Pi|u\rangle\langle u|\Pi$.
The loss relative to $\lambda$ is at most
$\lambda\|(I-\Pi)u\|^2\le\operatorname{Tr}[(I-\Pi)\mu_Z]$.
Averaging proves the upper bound. The two lower bounds follow by
lifting the subspace restriction or revealing the source.

\paragraph{Bounds at finite dimension.}
Suppose all sources and allowed outputs lie in a $d$-dimensional
space, $d\ge2$. Put $\alpha=1-1/d$. Then
\begin{equation}
 \max\{\varepsilon,\alpha-\sqrt{\alpha(\alpha-V)}\}
 \le\mathcal R^\star_{\mathcal C}\le
 V+(1-V/\alpha)\varepsilon
 +\sqrt{V(1-V/\alpha)\varepsilon(2-\varepsilon/\alpha)} .
 \label{eq:dimension_bounds}
\end{equation}
Let $Q_x$ be a nearest allowed projector to $\rho_x$. In the real
inner product $\langle A,B\rangle=\mathbb E\operatorname{Tr}(AB)$,
write $X=\rho_x-I/d$, $Y=Q_x-I/d$, $U=\mu_Z-I/d$.
Then $\|X\|^2=\|Y\|^2=\alpha$, $\langle X,Y\rangle=\alpha-\varepsilon$
and $\langle X,U\rangle=\|U\|^2=\alpha-V$.
The conditional optimum is at least the average fidelity of $Q_x$
with $\mu_Z$, so $\mathcal R^\star_{\mathcal C}\le\alpha-\langle U,Y\rangle$.
Projecting $U,Y$ parallel and perpendicular to $X$ gives
\[
 \langle U,Y\rangle\ge
 (\alpha-V)(\alpha-\varepsilon)/\alpha
 -\sqrt{V(1-V/\alpha)\varepsilon(2-\varepsilon/\alpha)} .
\]
Conversely, any allowed $P(Z)$ satisfies
$|\langle U,P(Z)-I/d\rangle|\le\sqrt{\alpha(\alpha-V)}$.
This gives the lower bound and, since $\varepsilon\le\mathcal R^\star_{\mathcal C}$,
$\varepsilon\le\alpha+\sqrt{\alpha(\alpha-V)}$.

For $d=2$, both endpoints of Eq.~(\ref{eq:dimension_bounds}) are
attainable at every feasible $(V,\varepsilon)$. This includes a logical
qubit when both sources and outputs stay in its two-dimensional space.
In Eq.~(\ref{eq:sharpness}) choose $a=\tfrac12\arcsin\sqrt{2V}$
and $\delta=\arcsin\sqrt{\varepsilon}$. Then
$\varepsilon\le\cos^2 a$, so $b=a+\delta\le\pi/2$ attains the upper
bound by substitution. For the lower bound, if $\varepsilon\le\sin^2 a$,
allow $0\le b\le a-\delta$ with arbitrary phase. With full information
the best state lies on the rim. With constant $Z$, $|0\rangle$ gives
risk $\sin^2 a$. Otherwise a single fixed output suffices. Varying its
angle from $0$ to $\pi/2$ sweeps the risk from $\sin^2 a$ to $\cos^2 a$,
and its full-information error always equals its risk.

\paragraph{What an energy measurement resolves.}
The training loss compares moments. To connect them to fidelity,
write the source Hamiltonian as $H_x=c_x^{\mathsf T}A+b_x I$,
where $A$ is a common vector of Hermitian operators. Let $P_x$
project onto the entire ground space containing $\rho_x$, with
energy $E_0(x)$ and gap $\gamma_x>0$ to the first excitation.
A sector gap applies when all states in the comparison lie in that
sector. Each unit of weight outside the ground space costs at least
$\gamma_x$ in energy. With $a_x=c_x/\gamma_x$,
$m(\sigma)=\operatorname{Tr}(\sigma A)$ and $m_x=m(\rho_x)$,
the operator inequality $H_x-E_0(x)I\ge\gamma_x(I-P_x)$ gives,
for any moment prediction $h(Z)$,
\begin{equation}
 1-\operatorname{Tr}(P_x\sigma)
 \le a_x^{\mathsf T}[m(\sigma)-m_x]
 \le \|a_x\|_2\bigl(\|m_x-h(Z)\|_2+\|h(Z)-m(\sigma)\|_2\bigr).
 \label{eq:head_to_state}
\end{equation}
The two norms separate the error of a prediction from the code
and the error in reproducing that prediction on the circuit.
For the four XXZ moments, take the odd and even averages of $XX+YY$
followed by those of $ZZ$. With $n_o,n_e$ the corresponding numbers
of bonds, $c_x=(n_oJ,n_eJ',n_oJ\Delta,n_eJ'\Delta)^{\mathsf T}$.
Section~\ref{sec:ladder_training} gives the ladder coefficients.
Standardizing the moments requires the inverse transformation of the
energy coefficients.

At degeneracy, a second source $\rho_y$ compatible with the same
code can lie entirely in the ground space of $H_x$ and still be
orthogonal to $\rho_x$. To count this contribution, apply the
spectral bound~\cite{Swingle2014Local,Hangleiter2017Direct} to the
conditional draw in Eq.~(\ref{eq:posterior_variance}). Let $w_x$ denote
the spectral width in the common sector, $w_x\ge\gamma_x>0$, and define
\begin{equation}
 W_Z=\mathbb E\operatorname{Tr}[(P_x-\rho_x)\rho_y],
 \qquad G_s=\mathbb E\frac{\operatorname{Tr}[(H_x-E_0(x)I)\rho_y]}{s_x},
 \qquad s_x\in\{w_x,\gamma_x\}.
 \label{eq:branch_confusion}
\end{equation}
Here $W_Z$ counts the mean weight in ground states orthogonal to the
specified branch. The energy excess bounds the remaining weight from
both sides because $H_x-E_0(x)I\le w_x(I-P_x)$. Hence
\begin{equation}
 W_Z+G_w\ \le\ V_Z\ \le\ W_Z+G_\gamma .
 \label{eq:spectral_variance}
\end{equation}
Substitute the two endpoints for the uncertainty in the lower and upper
bounds of Eq.~(\ref{eq:refined_limits}), respectively. For the qubits in
Eq.~(\ref{eq:sharpness}) the gap equals the width and $W_Z=0$,
so both substitutions preserve sharpness.

\paragraph{Predicting moments from the code.}
For $a_x=c_x/\gamma_x$, $\bar a_Z=\mathbb E[a_x\mid Z]$ and
$\bar m_Z=\mathbb E[m_x\mid Z]$, conditional independence gives
\begin{align}
 G_\gamma
 &= \mathbb E[a_x^{\mathsf T}(m_y-m_x)]
 =-\mathbb E[(a_x-\bar a_Z)^{\mathsf T}(m_x-\bar m_Z)] \nonumber\\
 &\le \sqrt{\mathbb E\|a_x-\bar a_Z\|_2^2}\,
      \sqrt{\mathbb E\|m_x-h(Z)\|_2^2}.
 \label{eq:latent_information}
\end{align}
Cauchy--Schwarz and optimality of the conditional mean give the
inequality for any predictor $h(Z)$ with finite second moments,
including the moments of the prepared state.
For the auxiliary XXZ map in standardized coordinates the triangle
inequality bounds the second factor by
$\sqrt{K\mathbb E\mathcal L_{\rm phys}}+
\sqrt{\mathbb E\|\widehat m-m_x\|_2^2}$.
Both terms matter when the same record supplies the code and
$\widehat m$, since the prediction error and measurement noise can
then be correlated.

For a unique ground state, $W_Z=0$ and accurate moment predictions
certify small ambiguity when the gap factor stays moderate. At a fixed
degenerate Hamiltonian both $G_s$ vanish, so $V_Z=W_Z$.
The two XXZ edge signs illustrate this limit. Their bond energies agree
exactly, while an endpoint measurement can distinguish them.
We evaluate $V_Z$ from the known conditional laws for these states
(Sec.~\ref{sec:circle}) and for the discrete ladder ensemble
(Sec.~\ref{sec:fixed_span_example}). For a continuous learned code,
a single occurrence of each value gives zero empirical variance
within codes regardless of the population uncertainty.

\subsection{Fitting a shared circuit map with finite data}
\label{sec:moment_learning}\label{sec:network_learning}\label{sec:network_spins}

The number of independent source examples $n$ and the number of target
shots $M'$ per example control different errors. To separate them,
consider the ladder protocol, where the target comes from a fresh
measurement of the same source. Absorb the square roots of the moment
weights into $A$ and rescale $c_x$ inversely. A rule $h$ prepares
$\sigma_h(D)$ with moments $f_h(D)=m(\sigma_h(D))$. Its population
error relative to the true moments and its score against measured
targets $\bar Y_i$ are
\begin{equation}
 \mathcal R_m(h)=\mathbb E\|f_h(D)-m_x\|_2^2,\qquad
 \widehat{\mathcal R}_m(h)=\frac1n\sum_i\|f_h(D_i)-\bar Y_i\|_2^2.
 \label{eq:moment_R}
\end{equation}
Take $n$ independent examples, with the population risk averaged
over their sampling design. Given the sources and inputs, the target
shots $Y_{ij}$ are independent, $\|Y_{ij}\|\le\kappa$ and
$\bar Y_i=M'^{-1}\sum_jY_{ij}$ has mean $m_{x_i}$. Individual settings
can have fixed shot allocations. Assume $\|f_h\|\le C$ and
$\|f_h-m_x\|\le D_0$ uniformly.

\begin{proposition}[Moment loss and ground-space weight]
For $L$ candidate rules fixed independently of these examples, let
$\widehat h$ minimize $\widehat{\mathcal R}_m$ to within $\zeta\ge0$.
With probability at least $1-\delta$, for $a=\ln(4L/\delta)$,
\begin{equation}
 \sqrt{\mathcal R_m(\widehat h)}
 \le \min_h\sqrt{\mathcal R_m(h)}
 +2D_0\sqrt{a/n}+4\kappa\sqrt{a/(2nM')}+\sqrt{\zeta}.
 \label{eq:moment_select}
\end{equation}
When the moment vector spans the source Hamiltonians up to an identity
term, the expected leakage on new examples obeys
\begin{equation}
 \mathbb E[1-\operatorname{Tr}(P_x\sigma_{\widehat h}(D))]
 \le \sqrt{\mathbb E\|c_x/\gamma_x\|^2}\sqrt{\mathcal R_m(\widehat h)}
 \label{eq:moment_state}
\end{equation}
under the sector and gap assumptions of Eq.~(\ref{eq:head_to_state}).
\end{proposition}

\begin{proof}
Put $d_i=f_h(D_i)-m_{x_i}$ and $\ell_n=n^{-1}\sum_i\|d_i\|^2$.
Subtract the common $n^{-1}\sum_i\|\bar Y_i-m_{x_i}\|^2$ from every
empirical score. The remainder is $\ell_n$ plus the average of
$-2d_i^{\mathsf T}(Y_{ij}-\mathbb E[Y_{ij}\mid x_{1:n},D_{1:n}])$.
Each term has conditional range length at most $4\kappa\|d_i\|$.
Repeating the two concentration steps of Proposition~\ref{prop:selection}
gives an absolute deviation at most $t\sqrt{\ell_n}$ with
$t=4\kappa\sqrt{a/(2nM')}$ and
$|\sqrt{\ell_n}-\sqrt{\mathcal R_m(h)}|\le D_0\sqrt{a/n}$,
simultaneously. Comparing empirical scores yields
$(u-v-t)(u+v)\le\zeta$ for $u=\sqrt{\ell_n(\widehat h)}$,
$v=\sqrt{\ell_n(h)}$, hence $u\le v+t+\sqrt{\zeta}$.
Equation~(\ref{eq:moment_state}) follows from the gap and Cauchy--Schwarz.
\end{proof}

Additional target shots reduce the term proportional to $(nM')^{-1/2}$.
Resolving variation across sources still requires independent examples,
as the $n^{-1/2}$ term shows.

\paragraph{Continuous circuit parameters.}
Fix in advance an internal $\eta$-net of size $L$ for the predictions in the
uniform Euclidean norm over records. Equation~(\ref{eq:moment_select})
then holds for the full class with the infimum in place of the minimum
and the last term replaced by $2\eta+\sqrt{\zeta+2(C+\kappa)\eta}$.
Indeed, approximating the selected rule changes its empirical objective
by at most $2(C+\kappa)\eta$. Approximating either the selected rule
or a comparator changes its population root risk by at most $\eta$.

For the ladder of Sec.~\ref{sec:ladder_training}, take moments
$W\bm m/\sqrt{3}$ and $c_x=\sqrt{3}N_s W^{-\mathsf T}(U,-t_x,-t_y)^{\mathsf T}$.
In the orbital record, scale the occupation shots by 4 and hopping
shots by $4/3$ before applying $W/\sqrt{3}$. The mean then equals the
weighted target of Eq.~(\ref{eq:ladder_fit}). Absorb standardization
into the effective affine map on raw inputs. Assume a preassigned
bound $A_0$ on the joint norm of its $p$ coefficients and bound the
input norm including the bias by $B_0$. Let $g$ and $o$
list the operator norms of the generators (including the pair rotation)
and weighted observables. Telescoping the unitaries bounds the change
in the output vector by $\|g\|_2$ times the angle displacement.
Expectations thus have Lipschitz constant $K_0=2B_0\|g\|_2\|o\|_2$
in the coefficients. Packing disjoint parameter balls of radius
$\eta/(2K_0)$ gives $\ln L\le p\ln(1+2A_0 K_0/\eta)$.

The 24 ladder training points each contribute two independent
input--target pairs. Conditional on this grid, $n=48$ samples the
same 24 sources. Equations~(\ref{eq:moment_select}) and~(\ref{eq:moment_state})
refer to this design, with $\zeta$ set by the attained objective gap.
The iteration count alone does not determine it. For new couplings we
must also account for the change of source distribution. For the spin
chains, input and target can share the same shots.

\paragraph{What sharing the angle map costs.}
In Theorem~1 the decoder can choose the best circuit independently
at each code. A trained network uses the same weights for all inputs.
To separate the error due to this constraint from sampling and
optimization errors~\cite{Bottou2007Tradeoffs}, fix a network class
$\mathcal H$ before observing the data. A rule $h\in\mathcal H$
specifies the encoder $E_\phi$, the angle map, any auxiliary heads
and all preprocessing, including fitted normalizations. The prepared
projector $P_h(D)\in\mathcal C$ depends on $D$ through $Z_\phi=E_\phi(D)$.

Let $Q$ denote the joint law of a new source and record. The risk of
$h$ is $\mathcal R_Q(h)=\mathbb E_Q[1-\operatorname{Tr}(\rho_xP_h(D))]$.
Write $\mathcal R^\star_{\mathcal C,Q}(Z)$ for the optimal risk in
Eq.~(\ref{eq:conditional_optimum}) under $Q$. Define
\begin{align}
 I_Q&=\inf_{\phi}\mathcal R^\star_{\mathcal C,Q}(Z_\phi),&
 A_{\rm enc}&=I_Q-\mathcal R^\star_{\mathcal C,Q}(D),&
 A_{\rm share}&=\inf_{h\in\mathcal H}\mathcal R_Q(h)-I_Q .
 \label{eq:shared_approximation}
\end{align}
Here $I_Q$ is the lowest risk achievable with an admissible encoder
and a freely chosen circuit at each code. Relative to access to $D$,
compression costs $A_{\rm enc}$. Restricting the decoder to the shared
network costs a further $A_{\rm share}$. Both are nonnegative. With the
encoder fixed, the latter measures the cost of the angle map alone.

Write $\mathcal R_n$ for mean true infidelity on $n$ independent training
examples $(x_i,D_i)$ and $\mathcal R_P=\mathbb E\mathcal R_n$ for a fixed
rule. Points on a fixed grid may have different laws. Each $M$-shot
input counts once. For several inputs from one random source we average
their losses and count the source as one independent block.

To compare checkpoints $h_t$, including the retained $\widehat h$,
evaluate a common score $\widehat L_n$ on the full training set with
the same loss coefficients. With infima over $\mathcal H$, define
\begin{align}
 \zeta_{\rm search}&=\min_t\widehat L_n(h_t)-\inf_h\widehat L_n(h),&
 \zeta_{\rm sel}&=\widehat L_n(\widehat h)-\min_t\widehat L_n(h_t),\nonumber\\
 \Gamma_n(\lambda)&=\sup_{h\in\mathcal H}
 \left\{\mathcal R_n(h)-\inf_g\mathcal R_n(g)
 -\lambda\big[\widehat L_n(h)-\inf_g\widehat L_n(g)\big]\right\},
 &&\lambda\ge0 .
 \label{eq:network_gaps}
\end{align}
The best checkpoint lies $\zeta_{\rm search}$ above the infimum of
the training score. Selecting by validation can raise that score by
$\zeta_{\rm sel}$ while improving performance on fresh inputs.
For a given slope $\lambda$, $\Gamma_n$ is the smallest additive
correction that bounds excess infidelity by the excess training
score times $\lambda$. A minimizing sequence for $\widehat L_n$
shows $\Gamma_n\ge0$. It vanishes for $\widehat L_n=\mathcal R_n$
at $\lambda=1$. Training uses measured targets. Evaluating
$\Gamma_n$ also requires the true states, so the training curve
alone cannot determine this correction.

\begin{proposition}[Risk of a fitted preparation network]
\label{prop:network_learning}
Fix an internal $\tau$-net of size $N_\tau$ for the outputs of $\mathcal H$,
uniformly over possible training records, in the distance
$d(P,P')=\|P-P'\|_2/\sqrt{2}$. For $0<\delta<1$, put
\[
 \beta=2\tau+\sqrt{\ln(2N_\tau/\delta)/n},\qquad
 \Delta_{P,Q}=\sup_{h\in\mathcal H}\left|\sqrt{\mathcal R_Q(h)}-\sqrt{\mathcal R_P(h)}\right|.
\]
With probability at least $1-\delta$, every retained network satisfies
\begin{equation}
 \sqrt{\mathcal R_Q(\widehat h)}
 \le \sqrt{\mathcal R^\star_{\mathcal C,Q}(D)+A_{\rm enc}+A_{\rm share}}
 +2(\beta+\Delta_{P,Q})
 +\sqrt{\Gamma_n(\lambda)+\lambda(\zeta_{\rm search}+\zeta_{\rm sel})}.
 \label{eq:network_bound}
\end{equation}
\end{proposition}

\begin{proof}
Apply the two binomial tails in Proposition~\ref{prop:selection} to
$d(\rho_x,P_h(D))^2\in[0,1]$ and take a union bound over the net.
A net approximation changes each root risk by at most $\tau$
by the $L^2$ triangle inequality. Thus
$|\sqrt{\mathcal R_n(h)}-\sqrt{\mathcal R_Q(h)}|\le\beta+\Delta_{P,Q}$
uniformly, including for the learned encoder. Equation~(\ref{eq:network_gaps})
bounds the empirical excess by the expression under the last square
root in Eq.~(\ref{eq:network_bound}). Apply $\sqrt{a+b}\le\sqrt a+\sqrt b$
and use the uniform bound twice, once for the fitted network and once
for a sequence approaching the population infimum.
\end{proof}

The sampling term $\beta$ depends on the number of independent examples
and the size of the network class. The change of distribution
$\Delta_{P,Q}$ vanishes for matching training and test designs.
Holding out an interval of couplings can change the risk even with
unlimited shots per example. For a later overlap measurement, squaring
the bound and adding $1/(4R)$ bounds the MSE of ideal inversion on
$R$ copies of the comparison state (Sec.~\ref{sec:delayed}).
Section~\ref{sec:network_diagnostics} isolates the sharing and
optimization costs in the XXZ edge states.

\paragraph{An exact code with a restricted angle map.}
Consider a fixed scalar code $z=-1,0,1$ with equal probabilities.
The target is $|0\rangle$ at the endpoints and $|1\rangle$ at the
center. One $R_y$ rotation of $|0\rangle$ can prepare either target,
so $V_Z=\varepsilon_{\mathcal C}=0$. Impose the scalar version of
Eq.~(\ref{eq:layer_norm_params}) on an affine head,
\[
 \theta(z)=\pi(az+b)/\max\{|az+b|,\varepsilon\}.
\]
Monotonicity forces at least one endpoint to have
$|\theta|\ge|\theta(0)|$. Its error $\sin^2(\theta/2)$ and the center
error $\cos^2[\theta(0)/2]$ sum to at least one. The constant zero angle
attains this bound, giving $A_{\rm share}=1/3$. Changing the code to
$1-z^2$ groups the two identical targets together. The same affine
architecture can then prepare every target exactly.

\paragraph{Covering the spin circuits.}
Suppose the allowed classical parameters lie in a predetermined
$p$-dimensional ball of radius $B$ and the raw angle map is uniformly
$K_{\rm raw}$-Lipschitz in these parameters over the input domain.
The normalization in Eq.~(\ref{eq:layer_norm_params}) is projection
onto the ball of radius $\varepsilon$, followed by multiplication by
$\pi/\varepsilon$. For $L$ layers we may use
\begin{align}
 G_{\rm Ising}^2&=L[3N/4+2(N-1)],&
 G_{\rm XXZ}^2&=L[N+5(N-1)+N^2/4],\nonumber\\
 K&=G\pi K_{\rm raw}/\varepsilon,&
 \ln N_\tau&\le p\ln(1+2BK/\tau).
 \label{eq:spin_covering}
\end{align}
A telescoping sum over the gates bounds $d$ through the Euclidean
displacement of the state vectors. For each angle, sum the generator
norms of the gates that use it. The Euclidean norm $G$ of these sums
bounds the sensitivity to a change in angles.
Cluster-Ising has $3N$ rotations of norm $1/2$ and $2(N-1)$ Pauli
generators of norm one per layer. XXZ has $4N$ independent one-spin
rotations, bond generators $XX+YY$ and $ZZ$ of norms two and one,
and a common staggered angle with norm bound $N/2$. Packing balls of
radius $\tau/(2K)$ gives Eq.~(\ref{eq:spin_covering}). The factor
$\pi/\varepsilon$ takes its worst value at small raw angles. With
$\varepsilon=10^{-8}$ the resulting error bound can exceed one.
The polar readout in Sec.~\ref{sec:edge_tests} is singular at the
origin and needs a separate bound.

\paragraph{Reusing the input shots as targets.}
In the two spin chains we can use the gap to relate the measured score
directly to infidelity. This avoids estimating $\Gamma_n$ from
dependent inputs and targets.
Scale each Pauli coordinate in Eq.~(\ref{eq:sm_observable_loss}) by
$\sqrt{w_g/|\mathcal O_g|}$ and rescale the coefficients of $H_x$
inversely. Assume the measured terms span $H_x$ up to a constant and
$\widehat L_n$ dominates the mean squared moment loss in these coordinates.
Use the projectors and gaps of Sec.~\ref{sec:latent_certificate}, and write
\begin{equation}
 A_n^2=\frac1n\sum_i\frac{\|c_{x_i}\|^2}{\gamma_{x_i}^2},\qquad
 \eta_n^2=\frac1n\sum_i\|\widehat m_i-m_{x_i}\|^2,\qquad
 b_n(h)=\frac1n\sum_i\operatorname{Tr}[(P_{x_i}-\rho_{x_i})P_h(D_i)] .
 \label{eq:spin_error_terms}
\end{equation}
The gap controls the weight outside the ground space. Cauchy--Schwarz
over examples and the triangle inequality through $\widehat m_i$ give
$\mathcal R_n(h)\le b_n(h)+A_n(\sqrt{\widehat L_n(h)}+\eta_n)$.
Thus on the event of Proposition~\ref{prop:network_learning},
\begin{equation}
 \sqrt{\mathcal R_Q(\widehat h)}\le\beta+\Delta_{P,Q}+
 \sqrt{b_n(\widehat h)+A_n\left(
 \sqrt{\inf_h\widehat L_n(h)+\zeta_{\rm search}+\zeta_{\rm sel}}+\eta_n\right)} .
 \label{eq:spin_reuse}
\end{equation}
For a unique ground state $b_n=0$. At degeneracy $b_n$ counts the
mean weight in other ground states, invisible to an energy measurement.
A sector gap applies only to outputs in that sector.

For a weight-$w$ string of mean $m$, the match count $k$ in
Eq.~(\ref{eq:sm_measurement_estimate}) is binomial with parameters
$M,q=3^{-w}$. An empty set of matches incurs squared error $m^2$.
Otherwise the conditional sample mean has variance $(1-m^2)/k$.
Averaging over $k$ gives
\begin{equation}
 \mathbb E[(\widehat m-m)^2\mid x]
 =m^2(1-q)^M+(1-m^2)\mathbb E\!\left[\frac{\mathbf{1}_{k>0}}{\max(k,1)}\right]
 \le (1-q)^M+\frac{2}{(M+1)q}.
 \label{eq:spin_match_noise}
\end{equation}
Here $1/k\le2/(k+1)$ for $k>0$ and the binomial average of $1/(k+1)$
is $[1-(1-q)^{M+1}]/[(M+1)q]$. The weighted sum bounds
$\mathbb E\eta_n^2$ even for correlated strings. Equation~(\ref{eq:spin_reuse})
uses the realized $\eta_n$. A probability bound follows by applying
Markov's inequality to $\eta_n^2$ with a separate failure budget.

\paragraph{Resolving the XXZ branch.}
At $J=0$ changing the XXZ end state costs no bond energy.
Measuring the ends supplies the missing information. For the
zero-magnetization outputs of Sec.~\ref{sec:edge_tests}, the edge
state $|\psi_\theta\rangle$ has logical Bloch vector
$r=(r_x,r_z)=(\sin\theta,\cos\theta)$. With $P_{s,j}$ the singlet
projector on bond $(j,j+1)$, Eq.~(\ref{eq:edge_witness}) gives
\[
 \sum_{j\ {\rm even}}(I-P_{s,j})+
 \tfrac12(I-r_x X_1X_N-r_z Z_1)\ \ge\ I-\rho_\theta .
\]
The operator on the left annihilates $\rho_\theta$ and costs at
least one on every orthogonal state in this sector. Its unique ground
state is therefore the requested branch. The objective labeled
+ Output includes all the required circuit moments, so
Eq.~(\ref{eq:spin_reuse}) applies with $b_n=0$. The pooled endpoint
target matches with probability $2/9$ per shot. The angle $\theta$
enters the proof alone. Constraining the measured endpoint correlation
on the prepared state resolves a sign that a separate predictor of
$r_x$ can learn without transferring it to the circuit.

\section{Ground states of open spin chains}
\label{sec:spin_checks}

The encoders group cluster-Ising states by phase and XXZ states by
half-chain entanglement without labels for either quantity
(Sec.~\ref{sec:xxz_diagnostics}). Within a degenerate ground space,
orthogonal states can share all the local moments used in training.
We trace the coherence that distinguishes these states from the
measurement record to the circuit output.

\SMindex{cluster_training_sweeps}{n16_sensitivity}
\subsection{Cluster-Ising circuit and training loss}
\label{sec:cluster_protocol}

For the open cluster-Ising chain,
\begin{equation}
H_{\mathrm{CI}}(h_1,h_2)
=-\sum_{i=1}^{N-2}Z_iX_{i+1}Z_{i+2}
-h_1\sum_{i=1}^{N}X_i
-h_2\sum_{i=1}^{N-1}X_iX_{i+1},
\end{equation}
we sample a $64\times128$ grid on $[0,1.6]\times[-1.6,1.6]$.
At $h_1=h_2=0$ the cluster state has eigenvalue $+1$ for every
$ZXZ$ stabilizer. As field and exchange vary, the network sets the
angles of gates that dress this common reference,
\begin{equation}
|\psi(\bm{\theta})\rangle
=
U_{\mathrm{corr}}(\bm{\theta})\,
U_{\mathrm{cluster}}\,
|+\rangle^{\otimes N}.
\label{eq:cluster_reference}
\end{equation}
Here $U_{\rm cluster}=\prod_{i=1}^{N-1}{\rm CZ}_{i,i+1}$. The $5N-2$ angles in each layer specify
\begin{equation}
U_{\mathrm{corr}}^{(\ell)}
=
\Bigl(\prod_{i=1}^{N} R_z(\theta^{rz}_{\ell,i}) R_y(\theta^{ry}_{\ell,i})\Bigr)
\Bigl(\prod_{i=1}^{N-1} e^{-i\theta^{zz}_{\ell,i} Z_i Z_{i+1}}\Bigr)
\Bigl(\prod_{i=1}^{N-1} e^{-i\theta^{xx}_{\ell,i} X_i X_{i+1}}\Bigr)
\Bigl(\prod_{i=1}^{N} R_x(\theta^{rx}_{\ell,i})\Bigr).
\label{eq:corr_layer}
\end{equation}
Here $R_a(\theta)=e^{-i\theta\sigma^a/2}$. The two convolutions in the
four-head encoder ($d_t=16$, $d_h=128$, $d_z=64$) span five sites,
enough to cover a $ZXZ$ stabilizer before pooling
(Sec.~\ref{sec:spin_encoder}). The loss on the circuit output is
$(\epsilon_X+\epsilon_{XX}+\epsilon_{ZXZ})/3+0.1\mathcal L_{\rm NLL}$.
Each $\epsilon$ denotes the MSE for one moment family. The likelihood
uses full strings
[Eqs.~(\ref{eq:sm_observable_loss}) and~(\ref{eq:sm_likelihood_loss})].

\begin{figure}[!htb]
\centering
\includegraphics[width=\linewidth]{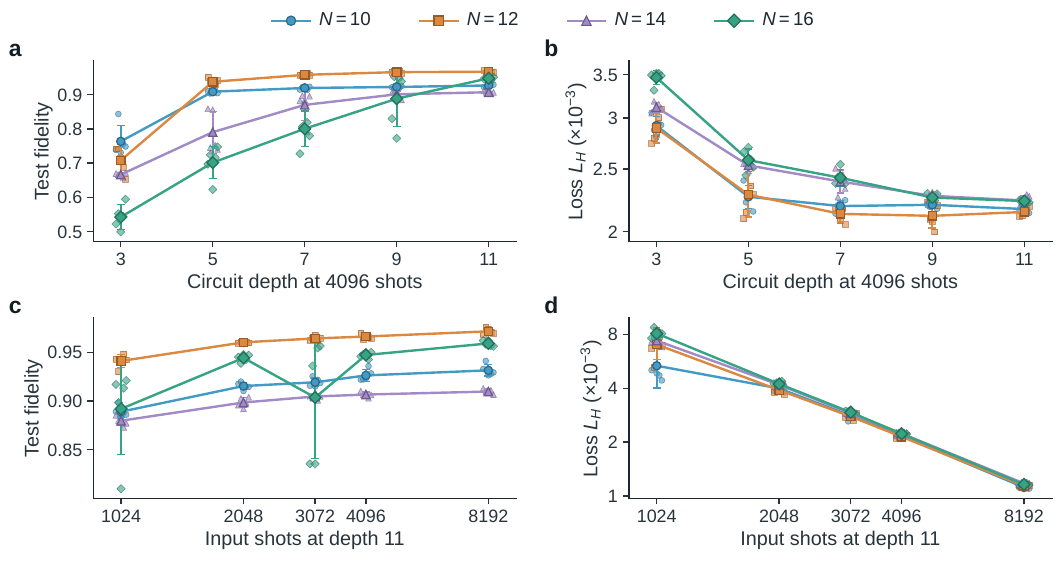}
\caption{\textbf{Depth and measurement budget in cluster-Ising.}
Test fidelity and MSE of the Hamiltonian terms as a function of
(a,b) depth at $M=4096$ and (c,d) Pauli shots per input at depth 11.
Pale points show the five original runs, lines their means and bars
the sample standard deviations. The logged scores weight each test
batch equally, including the final batch of three.}
\label{fig:cluster_training_sweeps}
\end{figure}

Seed $11$ fixes the Pauli records and the split into $6554$ training,
$819$ validation and $819$ test inputs. Seeds $11$, $1009$, $10007$,
$100003$ and $1000003$ set the initial weights and minibatch order.
For each start in Fig.~\ref{fig:cluster_training_sweeps} we retain the
checkpoint with lowest validation loss over 160 epochs (batch size eight).

At $N=16$ and depth 11 test fidelities vary most across starts at $M=1024,3072$.
Table~\ref{tab:n16_sensitivity} compares the original five starts
with ten additional starts per setting and the full pool.
Figure~\ref{fig:cluster_ising_results}(b,c) weights all 819 test inputs
equally and, at these two settings alone, uses the fit with lower
validation loss in each of five prespecified pairs, $(41001,42001)$
through $(49001,50001)$ in steps of 1000. The comparison with
$4096$ shots therefore changes both the budget and the selection rule.

To compare periodic angles in Fig.~\ref{fig:cluster_ising_results}(a),
we center their sines and cosines over test inputs and normalize each of
the five matrices to unit Frobenius norm. We concatenate their columns
for principal component analysis (PCA).
The first two components explain $61.8\%$ and $23.6\%$ of the variance.

\begin{table}[!htb]
\centering
\caption{\textbf{Initialization at $N=16$.} Test fidelity and Pauli
MAE from the prepared wavefunction (mean $\pm$ sample standard deviation
over fits, weighting states equally). The pool includes diagnostic seeds $101,1000033,10000019$
and, at $3072$ shots, $17$.}
\label{tab:n16_sensitivity}
\setlength{\tabcolsep}{6pt}
\begin{tabular}{llcc}
\toprule
Quantity & Fits & $M=1024$ & $M=3072$ \\
\midrule
$F$ & Original five & $0.8924\pm0.0470$ & $0.9038\pm0.0631$ \\
 & All ten new starts & $0.8764\pm0.0726$ & $0.9506\pm0.0026$ \\
 & Five selected by paired validation & $0.9193\pm0.0102$ & $0.9515\pm0.0020$ \\
 & All starts (18 and 19) & $0.8868\pm0.0594$ & $0.9381\pm0.0365$ \\
\midrule
Pauli MAE & Original five & $0.01611\pm0.00153$ & $0.01284\pm0.00358$ \\
 & Five selected by paired validation & $0.01495\pm0.00124$ & $0.01021\pm0.00036$ \\
\bottomrule
\end{tabular}
\end{table}

\SMindex{degeneracy_evidence,ground_space_weights}{ci_restarts,ci_candidates,ci_all_inputs}
\subsection{Resolving states within a degenerate ground space}
\label{sec:fidelity_diagnostics}\label{sec:ground_space}\label{sec:ci_likelihood}

In the $X$ basis each $ZXZ$ term flips two spins on the same sublattice.
Every term in the cluster-Ising Hamiltonian therefore commutes with
$A=\prod_{i\ {\rm odd}} X_i$ and $B=\prod_{i\ {\rm even}} X_i$.
For even $N$, reflection exchanges $A$ and $B$, pairing the $(+,-)$
and $(-,+)$ sectors at equal energy. The local observables in the loss
have no matrix elements between them. In product bases that mix the
sectors, interference reveals their relative phase.

\begin{figure}[!htb]
\centering
\includegraphics[width=\linewidth]{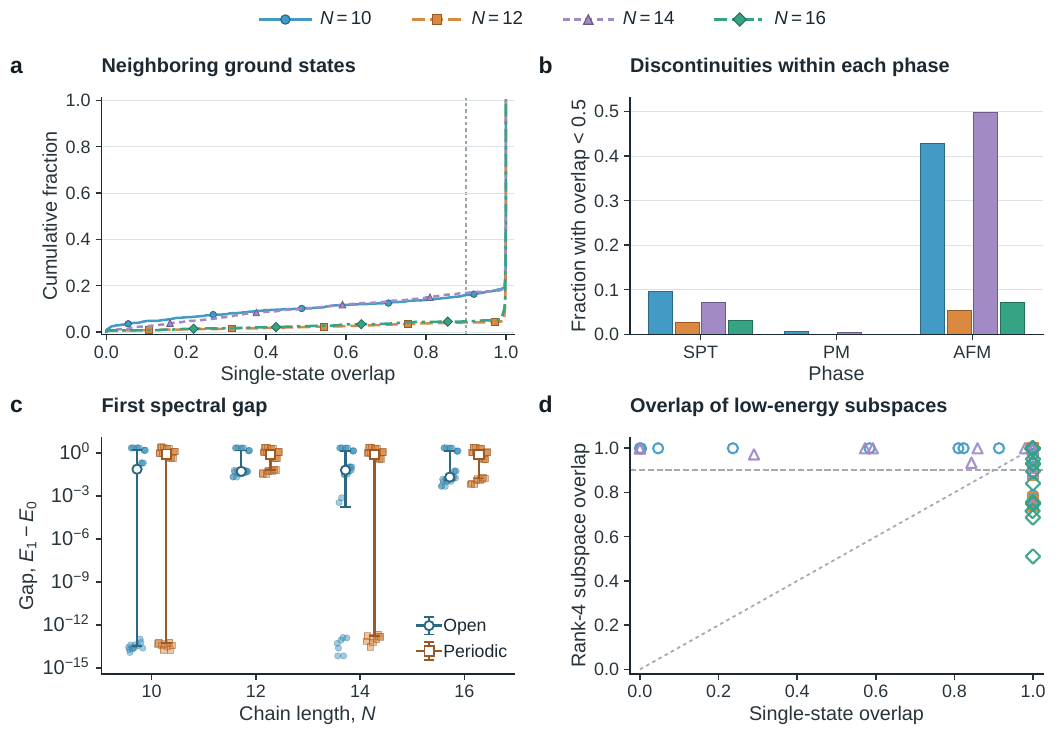}
\caption{\textbf{Continuity of cluster-Ising states and low-energy subspaces.}
(a) Cumulative distribution of squared ground-state overlaps for
neighboring couplings on matched grids. (b) Fraction below $0.5$ within
each phase. (c) First gap for open and periodic chains at matched
couplings. Open markers and bars show medians and interquartile ranges.
(d) For neighboring points in the same phase on open chains, the
overlap of the two rank-four projectors is the trace of their product
divided by four. This tests continuity independently of the basis
within each subspace.}
\label{fig:degeneracy_evidence}
\end{figure}

Neighboring couplings can yield nearly orthogonal ground vectors
within the antiferromagnetic (AFM) phase at $N=10,14$
[Fig.~\ref{fig:degeneracy_evidence}(a,b)]. The low-energy subspace
varies much less. For pairs with squared overlap below $0.5$ in
panel (d), including AFM and symmetry-protected topological (SPT)
pairs, the subspaces spanned by the four lowest eigenstates have median
overlaps of $0.9997$ at $N=10$ and $0.9986$ at $N=14$.
Periodic boundaries lift the near degeneracy of the edge modes at
the sampled SPT points while preserving the AFM doublets.

To determine the ground-space rank, we diagonalize each parity sector
and project onto levels with
$E_j-E_0\leq\epsilon=10^{-7}$ in cluster units. For the five original
depth-11 fits at $M=4096$, we simulate the gates in double precision
and compute $p_{\rm low}=\operatorname{Tr}(P_\epsilon\widehat\rho)$.
At each size we use the same nine test points nearest the spectral
references, three each in the AFM, SPT and paramagnetic (PM) phases.
At these AFM points $P_\epsilon$ has rank one for $N=12,16$ and rank
two for $N=10,14$ (maximum splitting $4.3\times10^{-14}$). Ranks and
weights persist for cutoffs $10^{-8}$--$10^{-6}$. In the SPT control
at $N=14$, the mean $F=0.729$ lies close to $p_{\rm low}=0.748$.
Most of the missing weight there lies outside the ground space.

In XXZ with $J=0$ on odd bonds and $J'=1$ on even bonds, interior
singlets leave both ends free. The exact ground projector has rank four,
\[
 P_0=I_1\otimes
 \left(\bigotimes_{i=2,4,\ldots,N-2}|s\rangle_{i,i+1}\langle s|\right)
 \otimes I_N .
\]
Here $|s\rangle=|\Psi^-\rangle=(|01\rangle-|10\rangle)/\sqrt2$.
Across 32 test inputs at $M=4096$ the median weight is $0.991$.
At $N=12$, $\Delta=0.127$, the probability that every interior pair
is a singlet reaches $0.9895$, yet fidelity with the specified state,
including its ends, is $0.00029$.

\begin{figure}[!htb]
\centering
\includegraphics[width=\linewidth]{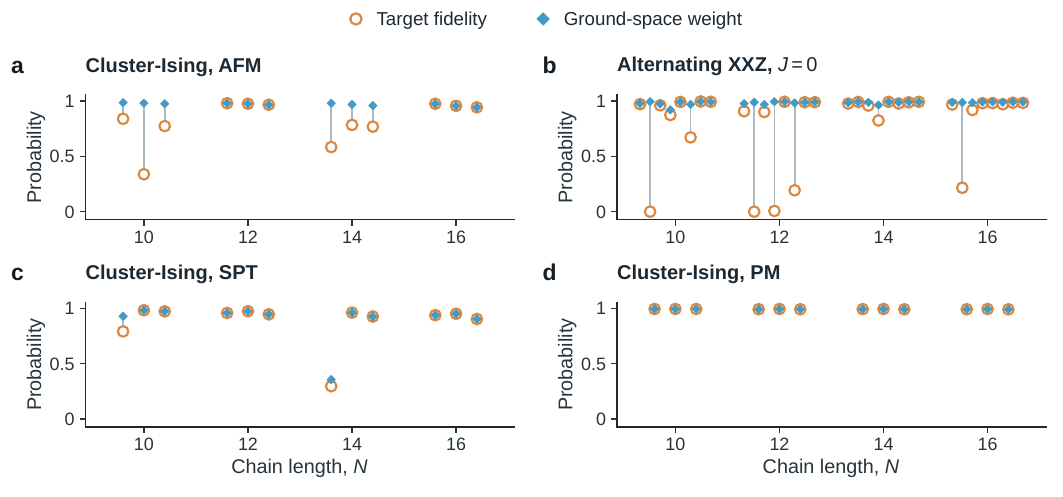}
\caption{\textbf{Ground-space weight and target fidelity.}
Segments join the two values for each test point at $M=4096$.
(a,c,d) Five-fit means for cluster-Ising in the AFM, SPT and PM phases.
(b) All $J=0$ XXZ inputs with the validation-selected fit at each size
from runs with the auxiliary bond loss.
Horizontal offsets separate couplings.}
\label{fig:ground_space_weights}
\end{figure}

\paragraph{Weight in the orthogonal partner.}
We analyze all 121 cluster-Ising AFM inputs per size with the five
original fits at $M=4096$. Figure~2(a) of the Letter uses one validation-selected
fit at $M=8192$. When $AB=-1$, the larger
parity component of the target, normalized to $|u\rangle$, and its
reflection $|v\rangle$ span the doublet. The ground projector
$P_0=|u\rangle\langle u|+|v\rangle\langle v|$ then has rank two.
At the remaining AFM points it has rank one. With
$p_0=\operatorname{Tr}(P_0\widehat\rho)$ the infidelity splits as
$1-F=(1-p_0)+(p_0-F)$. Only the first term costs energy. The weight
$p_0-F$ in the orthogonal partner accounts for $93.1\%$ and
$87.7\%$ of the mean AFM infidelity at $N=10$ and $14$
(Table~\ref{tab:ci_candidates}).

At these sizes we paired seeds $51001$ through $55001$ (step 1000)
with the original starts in order before training on identical records.
Choosing the lower total validation loss per pair at the retained epochs,
weighting all 819 validation inputs equally, changed mean test fidelity
by less than $0.0002$ (Table~\ref{tab:ci_restarts}).

\begin{table}[!htb]
\centering
\caption{\textbf{Restarts at depth 11 and 4096 shots.}
Mean $\pm$ sample standard deviation across five fits. The first two
fidelities use the training simulator. The last two columns use double
precision at the matched points in Fig.~\ref{fig:ground_space_weights}(a).}
\label{tab:ci_restarts}
\setlength{\tabcolsep}{6pt}
\begin{tabular}{clcccc}
\toprule
$N$ & Fits & $F$ (819) & $F$ (121 AFM) & $F$ (3 AFM) & $p_{\rm low}$ (3 AFM) \\
\midrule
10 & Original & $0.9264\pm0.0059$ & $0.7151\pm0.0122$ & $0.6514\pm0.1322$ & $0.9814\pm0.0011$ \\
10 & New & $0.9261\pm0.0050$ & $0.7216\pm0.0092$ & $0.7153\pm0.1612$ & $0.9776\pm0.0030$ \\
10 & Paired & $0.9265\pm0.0060$ & $0.7182\pm0.0122$ & $0.7180\pm0.1614$ & $0.9810\pm0.0020$ \\
\addlinespace[2pt]
14 & Original & $0.9063\pm0.0027$ & $0.6934\pm0.0146$ & $0.7132\pm0.0720$ & $0.9703\pm0.0013$ \\
14 & New & $0.9049\pm0.0018$ & $0.6984\pm0.0122$ & $0.7232\pm0.0383$ & $0.9666\pm0.0020$ \\
14 & Paired & $0.9063\pm0.0022$ & $0.6996\pm0.0130$ & $0.7326\pm0.0431$ & $0.9686\pm0.0019$ \\
\bottomrule
\end{tabular}
\end{table}

\paragraph{Resolving the doublet from an individual record.}
A single validation score averages over many doublets. The measured
strings for a particular state contain its own interference pattern.
For each input $D$ we rank the five original circuit outputs
$|\widehat\psi_j(D)\rangle$ by their negative log likelihood on a
record $D'$ of product Pauli outcomes $|s_m;b_m\rangle$, minimizing
\begin{equation}
 L_j(D;D')=-\frac{1}{N|D'|}\sum_{(b_m,s_m)\in D'}
 \ln\!\left[\max\!\left(10^{-8},
 |\langle s_m;b_m|\widehat\psi_j(D)\rangle|^2\right)\right].
 \label{eq:ci_input_score}
\end{equation}
The natural logarithm rescales Eq.~(\ref{eq:sm_likelihood_loss})
without changing the ranking. With $D'=D$ (Input), selection costs
five forward passes and the simulated probabilities, with no extra
copies. Scoring the same outputs on 4096 independent shots (Fresh)
preserves the gains. The largest gains occur at the two sizes where
doublets are most frequent (Tables~\ref{tab:ci_candidates}
and~\ref{tab:ci_all_inputs}). The shadow, quench and inverse-circuit
tests use fixed fits throughout.

\begin{table}[!htb]
\centering
\caption{\textbf{All 121 AFM inputs per size.} Means use the five
original fits. Fixed uses the lowest validation loss. Input and Fresh
give fidelities after selection by Eq.~(\ref{eq:ci_input_score}).
Gain compares Input with the five-fit mean.}
\label{tab:ci_candidates}
\setlength{\tabcolsep}{6pt}
\begin{tabular}{crrrrrrr}
\toprule
$N$ & Doublets & Mean $p_0$ & Mean $F$ & Fixed & Input & Fresh & Gain (95\% interval)\\
\midrule
10 &100& .9803 & .7152 & .7343 & .9306 & .9289 & .2154~[.1830,.2500]\\
12 & 15& .9653 & .9284 & .9261 & .9643 & .9643 & .0359~[.0200,.0551]\\
14 &100& .9623 & .6934 & .7094 & .9201 & .9069 & .2268~[.1975,.2564]\\
16 & 20& .9419 & .9037 & .9035 & .9377 & .9378 & .0339~[.0212,.0484]\\
\bottomrule
\end{tabular}
\end{table}

\begin{table}[!htb]
\centering
\caption{\textbf{All 819 test inputs per size.}
This table and Table~\ref{tab:ci_candidates} use double-precision evolution and paired percentile
intervals from 10000 bootstrap resamples of inputs at fixed fits and
records (PCG64 seed $20261213+N$).}
\label{tab:ci_all_inputs}
\setlength{\tabcolsep}{6pt}
\begin{tabular}{crrrrr}
\toprule
$N$ & Mean $F$ & Fixed & Input & Fresh & Gain (95\% interval)\\
\midrule
10 & .9264 & .9359 & .9731 & .9727 & .0467~[.0390,.0548]\\
12 & .9670 & .9706 & .9790 & .9791 & .0121~[.0090,.0155]\\
14 & .9064 & .9100 & .9552 & .9532 & .0488~[.0411,.0570]\\
16 & .9478 & .9504 & .9630 & .9631 & .0152~[.0121,.0187]\\
\bottomrule
\end{tabular}
\end{table}

Of 3276 inputs, 12 have $F<0.5$ after selection on $D$, all on
doublets. For the nine at $h_1=0$, $N=10,14$, most of the missing
weight remains within the doublet (mean $F=0.266$, $p_0=0.846$).
For the other three, more than half the weight lies outside it on
average ($p_0=0.463$).

\SMindex{xxz_latent_geometry,xxz_circular_parameters,xxz_parameter_errors}{}
\subsection{Phase and entanglement in the spin encoders}
\label{sec:xxz_diagnostics}\label{sec:xxz_compilation}

The cluster-Ising moments probe polarization,
nearest-neighbor order and cluster correlations, which distinguish the
phases. In XXZ, moving the strong bonds by one site can change the
half-chain entropy $S_2=-\log_2\operatorname{Tr}(\rho_{1:N/2}^2)$.
For $N=16$ the cut crosses the even bond $(8,9)$. At $J/J'\gg1$
all strong odd bonds lie within the two halves. At $J=0$ one singlet
spans the cut and the ends can contribute a second bit of entanglement.

To test whether the codes retain this structure before projection
by t-SNE, we use the 819 test records per chain in Fig.~2(b,c) of the
Letter ($N=16$, $M=8192$). For each record we find the $k$ nearest
other records by Euclidean distance in the original 64-dimensional
$\bm z$, both at initialization and after training. We average phase
agreement or the absolute difference in exact $S_2$ over those
neighbors, then over records.
\[
\begin{array}{llrrrrr}
\toprule
\text{Quantity} & \text{Encoder} & k=5 & k=10 & k=15 & k=30 & k=50\\
\midrule
\text{Cluster-Ising, same phase (\%)} & \text{Initial}
 & 89.3 & 88.6 & 88.3 & 87.2 & 86.2\\
 & \text{Trained} & 97.6 & 96.3 & 95.6 & 94.8 & 93.4\\
\text{XXZ, mean }|\Delta S_2|\text{ (bits)} & \text{Initial}
 & 0.621 & 0.631 & 0.645 & 0.660 & 0.673\\
 & \text{Trained} & 0.027 & 0.035 & 0.042 & 0.057 & 0.073\\
\bottomrule
\end{array}
\]
Over all distinct pairs the corresponding values are $38.6\%$ and
$0.811$ bits. Cluster-Ising codes already group by phase at initialization.
Training increases phase agreement at every $k$. In XXZ it reduces
the mean entropy difference by a factor of 15 at $k=15$.
Figure~\ref{fig:xxz_parameter_errors} tests the prepared state's entropy.

\paragraph{From bond order to circuit angles.}
For $N=10,12,14,16$ we set $J'=1$ and use a $128\times64$ grid on
$(J/J',\Delta)\in[0,3]\times[0,4]$, split into $6554$ training, $819$
validation and $819$ test inputs. The input state is $|0\rangle^{\otimes N}$.
Each layer applies local $R_y,R_z$ rotations, $XX+YY$ and $ZZ$
gates on alternating bonds, staggered $R_x$ and a second set of local
$R_y,R_z$ rotations. The bond gates conserve total $S^z$, while the
local rotations allow it to change. The encoder and angle normalization
follow Sec.~\ref{sec:spin_encoder}.

\begin{figure}[H]
\centering
\includegraphics[width=\linewidth]{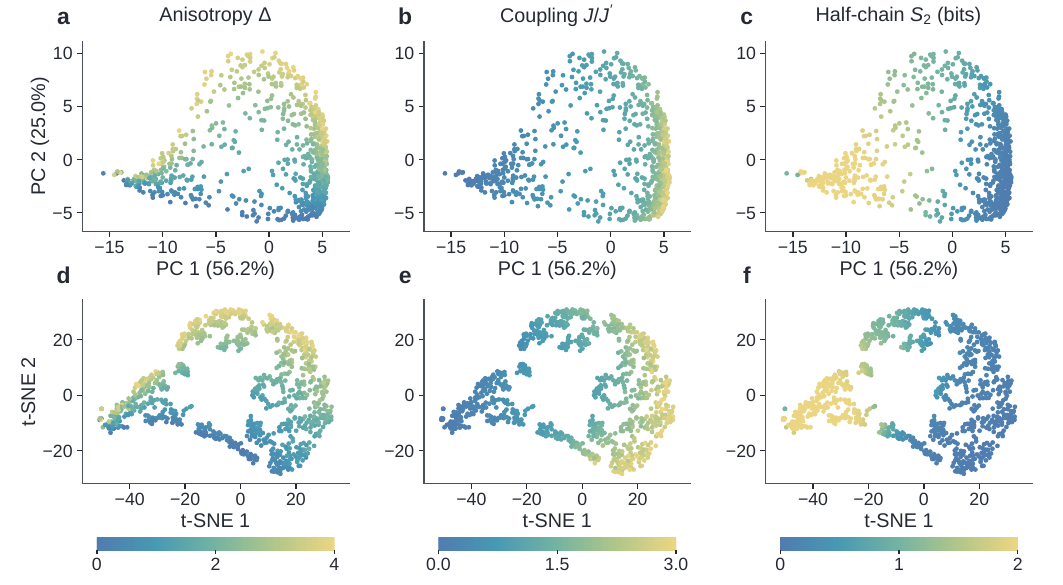}
\caption{\textbf{Bond alternation and entanglement in the XXZ encoder.}
PCA (top) and t-SNE (bottom) of the same 819 codes at $N=16$, $M=4096$
(depth 9, physical loss, seed 23). Colors give $\Delta$, $J/J'$ and
exact half-chain $S_2$. The first two principal components explain
$56.2\%$ and $25.0\%$ of the variance. Here and in Fig.~2(b,c) of the
Letter we center the codes, divide by one global rms and fit t-SNE
separately for each model (Euclidean distance, PCA initialization,
perplexity 30, automatic learning rate, 1500 iterations, seed 11).}
\label{fig:xxz_latent_geometry}
\end{figure}

\begin{figure}[H]
\centering
\includegraphics[width=\linewidth]{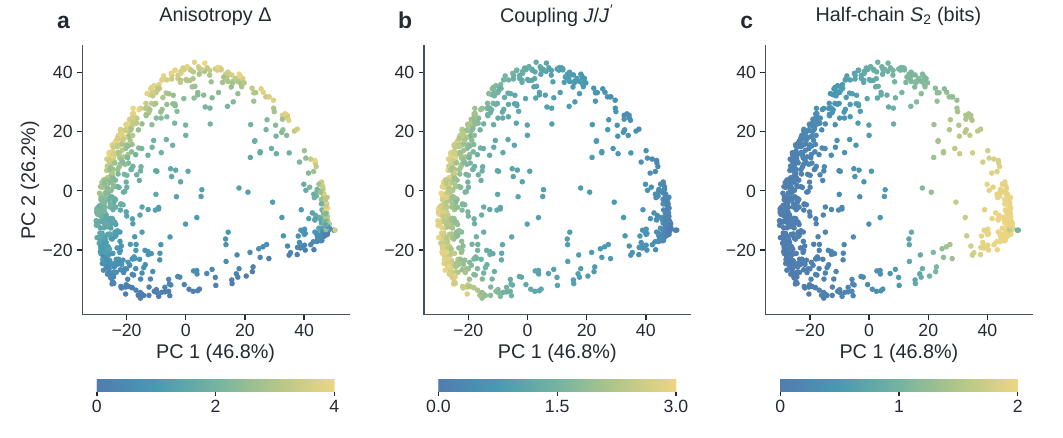}
\caption{\textbf{Circular PCA of the XXZ circuit angles.}
For the same fit and color keys as in Fig.~\ref{fig:xxz_latent_geometry},
the leading two components account for $46.80\%$ and $26.15\%$ of the
angle-feature variance. Distances here need not track state overlaps.}
\label{fig:xxz_circular_parameters}
\end{figure}

\begin{figure}[H]
\centering
\includegraphics[width=\linewidth]{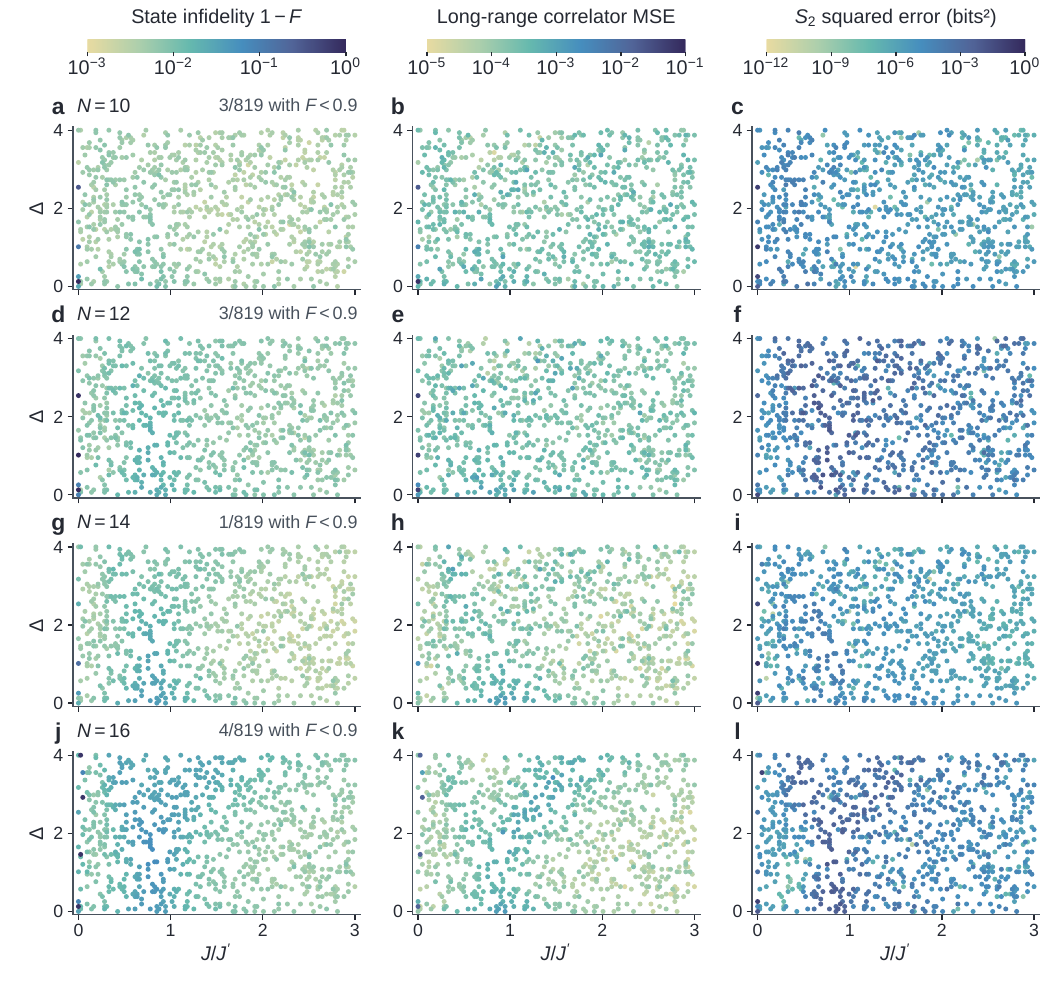}
\caption{\textbf{XXZ preparation errors near the dimer limit.}
Rows show $N=10,12,14,16$ at $M=4096$ (depth 9, physical loss,
validation-selected seeds $7,29,11,23$). Columns show infidelity,
MSE over all nonadjacent $XX,YY,ZZ$ pairs and squared half-chain
$S_2$ error in bits squared. Each panel shows 819 test inputs, largest
errors drawn last. Each column shares a logarithmic scale.}
\label{fig:xxz_parameter_errors}
\end{figure}

In a separate XXZ fit with the auxiliary bond loss at $M=4096$ we
follow the same test records from codes to gate angles
(Figs.~\ref{fig:xxz_latent_geometry} and~\ref{fig:xxz_circular_parameters}).

To respect periodicity we embed the $p=855$ angles at $N=16$ and depth 9 as
\begin{equation}
\boldsymbol{\phi}(\boldsymbol{\theta})=
(\sin\theta_1,\ldots,\sin\theta_p,
 \cos\theta_1,\ldots,\cos\theta_p).
\end{equation}
PCA uses a common scale for the code coordinates and standardizes
each angle feature separately. The variance fractions depend on this
choice. Across the four sizes, the 11 test inputs with $F<0.9$ all lie
at $J/J'\leq6/127$, close to the limit where the end spins decouple
[Fig.~\ref{fig:ground_space_weights}(b)].

For the comparison with classical shadows in Fig.~\ref{fig:xxz_results}
we train with Eq.~(1) of the Letter alone. In (b,c) each input contributes
its infidelity and the MSE over $3(N-1)(N-2)/2$ correlators. At fixed
fits and records we resample 819 whole inputs with replacement $10\,000$
times per size (PCG64, seed sequence $(20261006,N)$), sharing indices
across methods and budgets. Intervals span the $2.5$th to $97.5$th
percentiles of the means. Panels (d--f) vary the readout
(Table~\ref{tab:xxz_shadow_budget}).

The XXZ quenches use depth 9. For a separate depth-3 compilation
($N=10$, $M=8192$, seed 23), preparing the first pairs from a product
state takes one entangling gate per pair. The full preparation uses
71 controlled-$Z$ gates in 16 two-qubit layers on a connected path in
the IBM Marrakesh calibration model.

\SMindex{xxz_loss_seed_ablation,xxz_collapse_counts,training_total_histories,training_observable_histories}{}
\subsection{How bond correlations affect XXZ training}
\label{sec:training_histories}

To make dimerization accessible from the code, we train an affine
map of $\bm z$ to predict the standardized odd and even bond averages
of $XX+YY$ and $ZZ$. Each record supplies all four targets.
In the Letter we minimize
the mean of $\mathcal L_0=\mathcal L_{\mathcal O}+0.1\mathcal L_{\rm NLL}$
over records, so both terms train the encoder through the circuit.
To isolate the effect of a direct constraint on $\bm z$, we also train with
$\mathcal L_{\rm aug}=\mathcal L_0+\lambda_{\rm phys}\mathcal L_{\rm phys}$.
With $J_g=\partial g_\eta/\partial\bm z$, the gradient for one record is
\[
 \nabla_{\bm z}\mathcal L_{\rm aug}
 =J_g^\top\nabla_{\bm\theta}\mathcal L_0+
 \frac{\lambda_{\rm phys}}{2}W_{\rm p}^\top
       [h_\chi(\bm z)-\widetilde{\bm f}].
\]
The second term bypasses the circuit Jacobian, so variations in
dimerization can drive updates to the encoder even when the circuit
responds weakly to its angles. Both objectives leave the full record
available to the encoder, including correlations absent from the
four averages.

\begin{figure}[H]
\centering
\includegraphics[width=\linewidth]{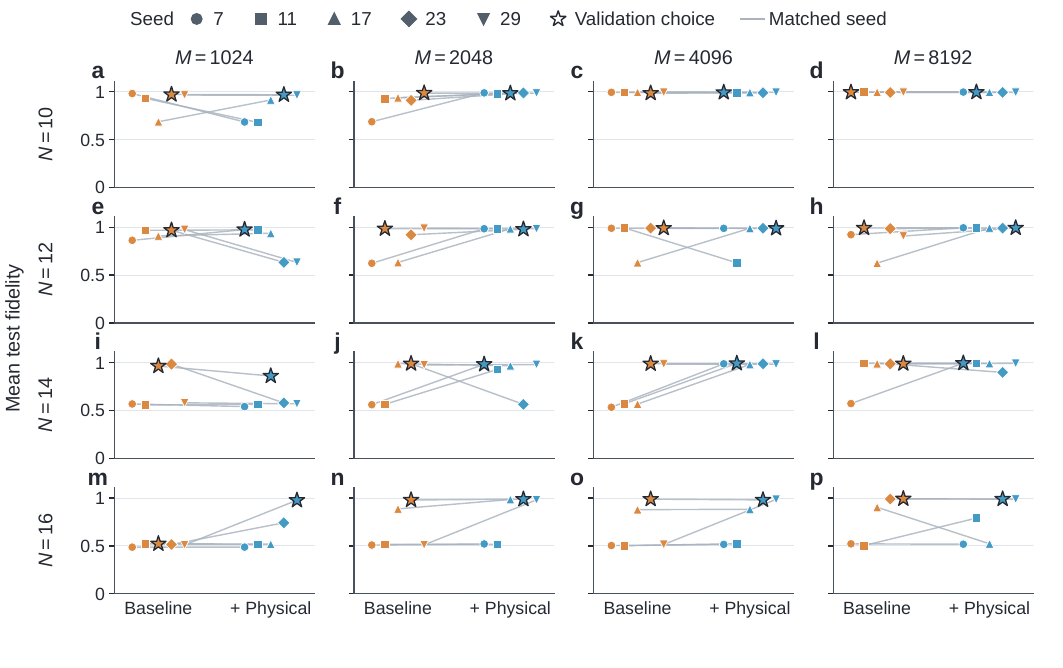}
\caption{\textbf{XXZ fidelity across all 160 fits.}
Each point averages 819 test states. Within each objective seeds run
from left to right ($7,11,17,23,29$). Lines pair the same seed across
objectives. Stars mark the lowest total validation loss for each objective
at fixed size and shot budget.}
\label{fig:xxz_loss_seed_ablation}
\end{figure}

\begin{figure}[H]
\centering
\includegraphics[width=\linewidth]{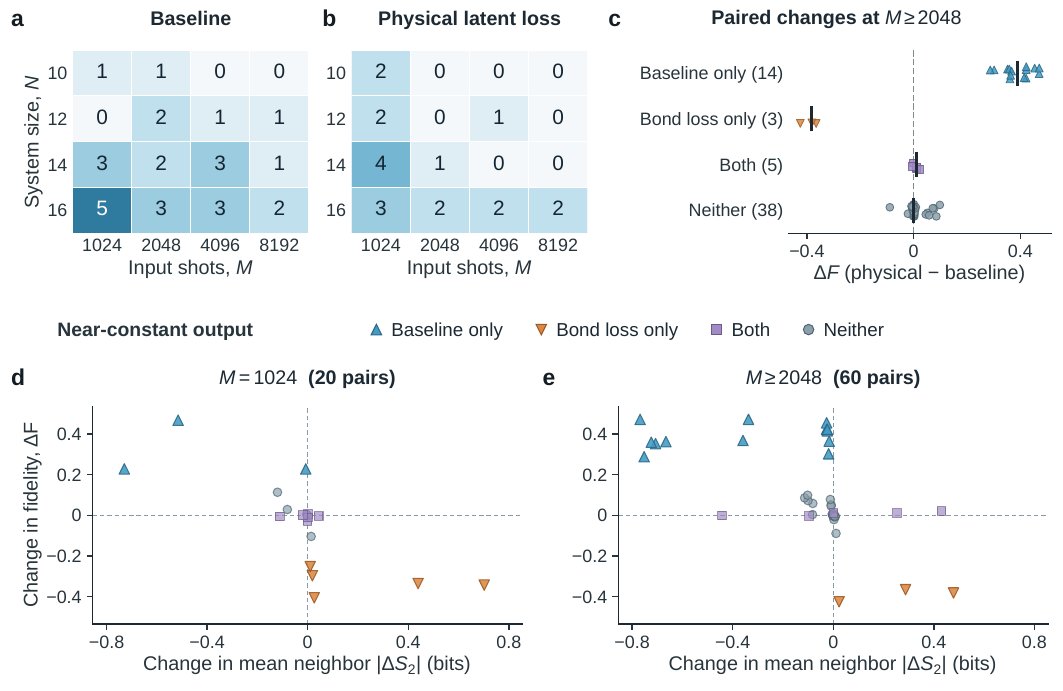}
\caption{\textbf{Encoder neighborhoods and circuit response across matched XXZ fits.}
\textbf{(a,b)} Counts out of five with
$r=\sum_j\operatorname{Var}_{\rm test}[\langle O_j\rangle_{\rm QNN}]/
\sum_j\operatorname{Var}_{\rm test}[\langle O_j\rangle_{\rm target}]<10^{-8}$
on nonadjacent two-site correlators, string order and higher-weight Pauli strings. Thresholds from $10^{-10}$ to $10^{-4}$
give identical counts. \textbf{(c)} Fidelity changes and medians
(vertical bars) for $M\geq2048$. Groups specify which fits in each
pair have nearly constant outputs. \textbf{(d,e)} Change in fidelity
versus change in the mean absolute entropy difference among 15 neighbors
in the 64-dimensional code. Both axes subtract the baseline from the
fit with the physical loss. Each point is one matched pair, with
overlapping points near the origin.}
\label{fig:xxz_collapse_counts}
\end{figure}

\paragraph{Sensitivity to the input state.}
At depth 9 we pair the two objectives by seed for each size and shot
budget (Fig.~\ref{fig:xxz_loss_seed_ablation}). To detect a circuit
that prepares nearly the same correlations for every input, we measure
how much the predictions for observables outside the loss vary across
test records (Fig.~\ref{fig:xxz_collapse_counts}). At $M\geq2048$ the
auxiliary loss reduces the number of fits with nearly constant outputs
from 19 to 8 out of 60. At $M=1024$ the count rises from 9 to 11 out of 20.

The benefit at $M\geq2048$ lies in how often training finds a circuit
that responds to its input. In all 14 pairs where the baseline alone
gives nearly constant outputs, adding the loss reduces the mean
$|\Delta S_2|$ among 15 neighbors and raises fidelity (median gain
$0.391$). Both trends reverse in the three pairs where the augmented
model alone gives nearly constant outputs. When both fits respond to
the input (38 pairs), the median fidelity change has magnitude below
$10^{-4}$. After selection by validation loss, the mean fidelities over
the 12 settings at $M\geq2048$ are $0.98816$ without the head and
$0.98821$ with it.

\paragraph{A physical readout of the code.}
On bond $(i,i+1)$ the Bell-state fidelity is $f_i=\langle P_s\rangle_i$,
where $P_s=|\Psi^-\rangle\langle\Psi^-|=(I-XX-YY-ZZ)/4$. Undoing the
standardization yields estimates of the mean fidelities on odd and even
bonds. Their difference $\widehat D_s$ estimates $D_s=\bar f_{\rm odd}-\bar f_{\rm even}$
and is affine in $\bm z$.
For all five fits with the physical loss at $N=16$, $M=8192$, we
compare this prediction directly with the exact $D_s$ on 819 test inputs.
\[
\begin{array}{lrrrrr}
\toprule
\text{Training seed} & 7 & 11 & 17 & 23 & 29\\
\midrule
\text{Mean absolute error in }D_s & 0.4153 & 0.0094 & 0.4149 & 0.0088 & 0.0110\\
\text{Mean neighbor }|\Delta S_2|\text{ (bits)} & 0.699 & 0.048 & 0.560 & 0.044 & 0.048\\
\text{Mean preparation fidelity} & 0.518 & 0.790 & 0.522 & 0.990 & 0.988\\
\bottomrule
\end{array}
\]
Seeds 11 and 23 give comparably accurate estimates of $D_s$ and similar
entropy differences between neighbors, yet their preparation fidelities
differ by $0.20$. At $J=0$, two orthogonal states can have identical
$D_s$ and $S_2$. Section~\ref{sec:circle} uses this limit to test
whether the circuit reproduces the coherence between the ends.

\noindent\begin{minipage}{\linewidth}
\emph{Selection and training records.}\quad
For Fig.~2(a--c) of the Letter ($M=8192$) the lowest total validation
loss over epochs and five starts selects one fit per size. In order $N=10,12,14,16$,
the selected seeds are $(11,1009,100003,10007)$ for cluster-Ising
(depth 11) and $(7,11,29,29)$ for XXZ (depth 9, no bond head).
The $95\%$ intervals use $10\,000$ resamples of the 819 test records
with replacement at fixed fit. Across the five 16-spin XXZ fits the
mean fidelity is $0.782$, with two above $0.98$.
\end{minipage}\par

\begin{figure}[H]
\centering
\includegraphics[width=\linewidth]{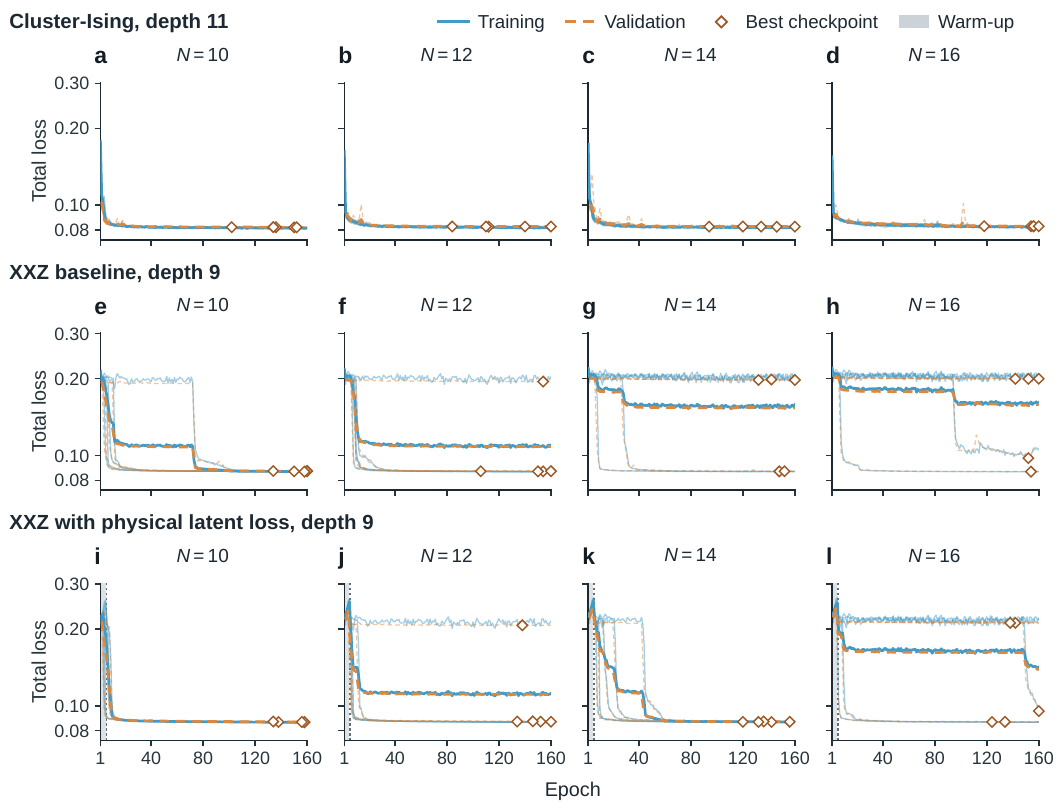}
\caption{\textbf{Training and validation losses for all 60 runs at $M=4096$.}
Rows show cluster-Ising (depth 11) and the two XXZ objectives (depth 9).
Thin curves show five starts per panel, thick curves their means.
Blue solid lines average 82 pre-update minibatch losses logged at ten-step intervals per epoch.
Orange dashed lines evaluate all 819 validation states every second
epoch. Open diamonds mark each run's minimum total validation loss.
Shading marks the first five epochs of the bond penalty.}
\label{fig:training_total_histories}
\end{figure}

\begin{figure}[H]
\centering
\includegraphics[width=\linewidth]{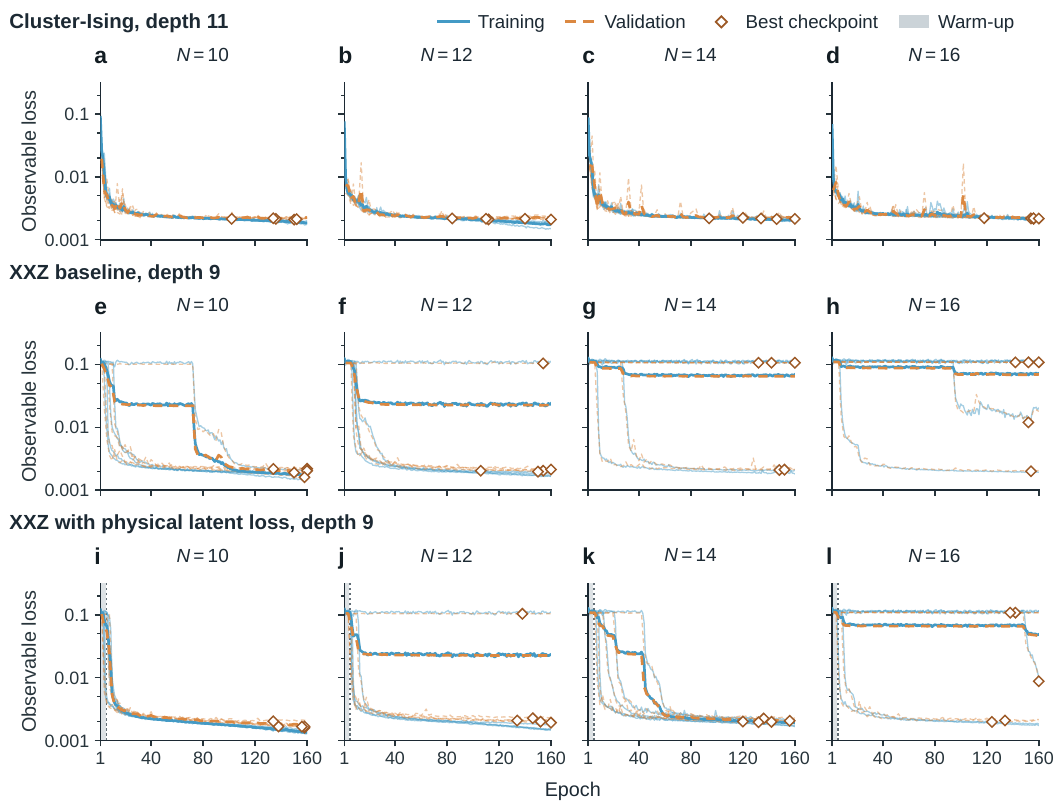}
\caption{\textbf{Moment errors during training.}
The same runs and markers as in Fig.~\ref{fig:training_total_histories}.
Here $\mathcal L_{\mathcal O}$ measures errors in the three Hamiltonian
families for cluster-Ising and in single-site and nearest-neighbor
moments for both XXZ objectives. Diamonds still mark selection by
total validation loss. Both figures use logarithmic vertical axes.}
\label{fig:training_observable_histories}
\end{figure}

\paragraph{A common measure of convergence.}
The bond penalty coefficient falls from $0.05$ to $0.0125$ at epoch 6
[Eq.~(\ref{eq:sm_physical_schedule})], reducing the total loss even
for an unchanged circuit. The moment loss in
Fig.~\ref{fig:training_observable_histories} uses the same observables
and weights for both XXZ objectives. At $M=4096$ it separates the two
groups identified by held-out observables in
Fig.~\ref{fig:xxz_collapse_counts}. At the selected epochs, all ten
XXZ fits with nearly constant test outputs have validation moment loss
above $0.104$ and all 30 others lie below $0.012$.

The last epoch gives the lowest total validation loss in 3 of 20
cluster-Ising runs, 5 of 20 XXZ baselines and 2 of 20 XXZ runs with
the bond head. These fits may still be improving at epoch 160.

\subsection{What a Pauli record reveals about the XXZ ends}
\label{sec:circle}\label{sec:oracle}

At $J=0$ and $\Delta=J'=1$ the interior is a product $|B\rangle$
of singlets. The couplings give no information about the ends.
The ends encode a logical spin in the zero-magnetization ground space,
with $W|a\rangle=|a\rangle|B\rangle|1-a\rangle$ for $a=0,1$.
For $|\psi_\theta\rangle=W[\cos(\theta/2)|0\rangle+\sin(\theta/2)|1\rangle]$,
the logical Bloch vector in the $XZ$ plane is $r=(\sin\theta,\cos\theta)$.
Changing $\theta$ to $-\theta$ preserves populations and reverses
$C=\langle X_1X_N\rangle=\sin\theta$, giving
$1-|\langle\psi_\theta|\psi_{-\theta}\rangle|^2=C^2$.

\paragraph{Distinguishing two orthogonal states.}
At $\theta=\pm\pi/2$ both Bell states have $S_2=2$ bits for $N=16$,
one from the central singlet and one from the ends. They share the
four exact bond averages $Z=(0,-2,0,-1)$, giving $V_Z=1/2$ for equal
priors. Joint fluctuations in the measured averages can carry information
that their exact means omit. With independent uniform local Pauli bases,
two of the nine endpoint settings reveal the sign in a single shot
through the product of the $XX$ or $YY$ outcomes.
If all $M$ shots miss both settings the posterior remains uniform.
Thus for any query with values $g_\pm$,
\begin{equation}
 B(D)=1-\tfrac12(7/9)^M,\qquad
 \inf_{\widehat g(D)}\mathbb E(\widehat g-g)^2
   =\tfrac14(g_+-g_-)^2(7/9)^M .
 \label{eq:bell_risk}
\end{equation}
The posterior mean minimizes the mean squared query error. Orthogonality gives
$V_D=1-B(D)$, saturating the upper bound in Eq.~(\ref{eq:refined_limits})
when both states are reachable.

\paragraph{Preparing a continuous family.}
Recovering $\theta$ also requires the population difference.
We estimate it from $Z$ on either end, reversing the right outcome
when the left basis is not $Z$. For each shot $(b_i,\xi_i=(-1)^{s_i})_{i=1}^N$
the inverse probabilities of the two informative events give
\begin{equation}
 v_x=\tfrac92 \xi_1\xi_N\,\mathbf1_{\{b_1=b_N\in\{X,Y\}\}},\qquad
 v_z=\tfrac95\bigl(\xi_1\mathbf1_{\{b_1=Z\}}-
 \xi_N\mathbf1_{\{b_1\ne Z,\,b_N=Z\}}\bigr).
 \label{eq:edge_ipw}
\end{equation}
Then $\mathbb E v=r$ and $\mathbb E\|v\|^2=9/2+9/5$.
We project the sample mean $\bar v$ onto the unit circle to obtain
$\widehat r$, fixing a direction at zero. Preparing this logical state gives
$1-F=\|\widehat r-r\|^2/4\le\|\bar v-r\|^2$ by nearest projection.
Hence the minimax expected infidelity over all measurements on $M\ge1$
copies followed by preparation from the outcome satisfies
\begin{equation}
 \frac{1}{4(M+1)}\left(\frac{M}{M+1}\right)^M
 \ \le\ \mathcal R_M^\star
 \ \le\ \min\{1,5.3/M\}.
 \label{eq:edge_minimax}
\end{equation}
The lower bound allows even collective measurements. For two
equiprobable states of squared overlap $f$ and outcome laws
$p_d,q_d$, the optimal conditional infidelity is the smaller eigenvalue
of the posterior mean on their span. Averaging its determinant bounds this risk from below,
\begin{equation}
 \mathcal R_M^\star\ge
 \frac{1-f}{2}\sum_d\frac{p_dq_d}{p_d+q_d}
 \ \ge\ \frac{1-f}{4}\left(\sum_d\sqrt{p_dq_d}\right)^2
 \ \ge\ \frac{(1-f)f^M}{4}.
\end{equation}
Cauchy--Schwarz gives the middle inequality and bounds each measurement
effect's matrix element between the two $M$-copy states by $\sqrt{p_dq_d}$.
Their overlap therefore has modulus $f^{M/2}\le\sum_d\sqrt{p_dq_d}$.
Taking $f=M/(M+1)$ gives the lower bound. Thus local Pauli measurements
attain the optimal $1/M$ scaling when the logical subspace and interior
singlets are known.

\paragraph{Testing the circuit output.}
For a zero-magnetization output $\sigma$, test the interior
with $P_B=\prod_{j\ {\rm even}}P_{s,j}$ and the ends with
$E_r=(I+r_x X_1X_N+r_z Z_1)/2$. These commuting projectors jointly
select $\rho_\theta=|\psi_\theta\rangle\langle\psi_\theta|$ in this sector. With
$w=(\langle X_1X_N\rangle_\sigma,\langle Z_1\rangle_\sigma)$, their
failure probabilities $b=1-\langle P_B\rangle_\sigma$ and
$e=(1-r\cdot w)/2$ obey
\begin{equation}
 \max(b,e)\le 1-F\le b+e\le
 \sum_{j\ {\rm even}}(1-\langle P_{s,j}\rangle_\sigma)+e,
 \qquad 4e=1-\|w\|^2+\|r-w\|^2.
 \label{eq:edge_witness}
\end{equation}
The union bound separates bulk defects from edge error. Penalizing
the circuit's error in $C$ targets the $x$ contribution to $\|r-w\|^2$.
For unrestricted outputs the upper bound also includes the probability
of failing the opposite-spin test $(I-Z_1Z_N)/2$.

\paragraph{Scoring without knowing $\theta$.}
For any simulated output $\sigma$, set $\tau=W^\dagger\sigma W$,
$p=\operatorname{Tr}\tau$ and $u=(\operatorname{Tr}X\tau,\operatorname{Tr}Z\tau)$.
Keeping $\tau$ unnormalized counts leakage, so $u$ can differ from $w$
in Eq.~(\ref{eq:edge_witness}). Average Eq.~(\ref{eq:edge_ipw}) over
$M'$ fresh copies of the source to obtain $\bar v'$. Then
\begin{equation}
 \ell=1-F=1-\tfrac12(p+r\cdot u),\qquad
 \widehat\ell=1-\tfrac12(p+\bar v'\cdot u),\qquad
 \mathbb E[\widehat\ell\mid\theta,D]=\ell .
 \label{eq:independent_risk}
\end{equation}
The fresh shots make the score unbiased even though $u$ depends on
$D$. Sampling fluctuations can give a negative score.
Section~\ref{sec:paired_audit} uses Eq.~(\ref{eq:independent_risk})
to compare fixed circuits on the same records.

\begin{proposition}[Selection from a finite set of preparation rules]
\label{prop:selection}
Fix $L$ rules before drawing $n$ independent examples. For each source
draw independent records of $M$ input shots and $M'$ target shots. Let $\mathcal R(h)$ average rule $h$'s
expected infidelity over the $n$ source and input distributions.
For the minimizer $\widehat h$ of the mean score $\widehat\ell$,
with probability at least $1-\delta$ and $a=\ln(4L/\delta)$,
\begin{equation}
 \sqrt{\mathcal R(\widehat h)}
 \le \min_h\sqrt{\mathcal R(h)}
       +2\sqrt{a/n}+9\sqrt{a/(2nM')}.
 \label{eq:finite_selection}
\end{equation}
\end{proposition}

\begin{proof}
Subtract $(1-\bar v'_i\cdot r_i)/2$ from every score on example $i$,
preserving the minimizer. The adjusted mean $S_n(h)$ differs from the
empirical infidelity $\ell_n(h)$ by the average of
$(v'_{ij}-r_i)\cdot(r_i-u_i)/2$ over $nM'$ shots. Conditional on sources
and inputs, these centered terms have range lengths at most
$(9/2)\|r_i-u_i\|$. Since $\|u_i\|\le p_i\le1$,
$\|r_i-u_i\|^2\le4\ell_i$. Hoeffding's inequality~\cite{Hoeffding1963}
gives $|S_n(h)-\ell_n(h)|\le9\sqrt{\ell_n(h)a/(2nM')}$
simultaneously except with probability $\delta/2$. Comparing scores
and factoring the difference of squares gives
$\sqrt{\ell_n(\widehat h)}\le\sqrt{\ell_n(h)}+9\sqrt{a/(2nM')}$.

For independent $\ell_i\in[0,1]$, multiplying
$\mathbb E e^{t\ell_i}\le1+(e^t-1)\mathbb E\ell_i$ and applying
arithmetic--geometric means gives the binomial Chernoff bound
$\exp[-n\,{\rm kl}(s\Vert\mathcal R(h))]$ for either tail at $s$
on its respective side of the mean. By Jensen's inequality, binary
relative entropy satisfies $\mathrm{kl}(s\Vert t)\ge
-2\ln(\sqrt{st}+\sqrt{(1-s)(1-t)})\ge(\sqrt{s}-\sqrt t)^2$.
Thus $|\sqrt{\ell_n(h)}-\sqrt{\mathcal R(h)}|\le\sqrt{a/n}$
for all rules except with probability $\delta/2$. Combining events
proves Eq.~(\ref{eq:finite_selection}).
\end{proof}

For rules fixed before training, $n$ can count training examples.
For fitted checkpoints we condition on training and count fresh
validation examples only. If all outputs are pure and the list includes
the analytic rule, the same event bounds the error of $R$ later ideal
inverse measurements (Sec.~\ref{sec:delayed}) on fresh draws from
the same design,
\begin{equation}
 \mathbb E\,\mathrm{MSE}_{\rm later}(\widehat h)
 \le \left(\sqrt{5.3/M}+2\sqrt{a/n}+9\sqrt{a/(2nM')}\right)^2+1/(4R),
 \label{eq:resource_bound}
\end{equation}
where $1/(4R)$ bounds the readout variance. For small $n$ the bound
can exceed one.

\paragraph{Selecting a preparation from fresh measurements.}
The training curves use angular blocks and a separate criterion for
selecting epochs. For Table~\ref{tab:validation_risk} we rank the 20
frozen checkpoints of Sec.~\ref{sec:edge_check} by
Eq.~(\ref{eq:independent_risk}), with and without the analytic rule
appended. List order breaks ties. Each of 256 independent validation
sets contains 64 uniform angles on $[0,2\pi)$ with separate 512-shot
inputs and targets. Using the first $n$ angles and $M'$ target shots
per angle costs $n(512+M')$ copies. We test all selections on the same
4096 fresh uniform angles with 512-shot inputs.

\SMindex{edge_discovery,edge_confirm}{edge_risk,validation_risk}
\subsection{How edge coherence reaches the circuit}
\label{sec:edge_tests}\label{sec:edge_check}\label{sec:paired_audit}\label{sec:edge_transfer}

At $J=0$ a circuit can prepare every interior singlet and reverse
the sign of $C=\langle X_1X_N\rangle$. Replacing $\theta$ by $-\theta$
in this way leaves all four bond averages unchanged and costs $C^2$
in fidelity (Sec.~\ref{sec:circle}). We compare predicting $C$ from
the code with requiring the prepared state to reproduce it.

For this test we replace the XXZ circuit of Sec.~\ref{sec:xxz_diagnostics}
with a three-block circuit on ten spins.
All four objectives use six measured features. Four bond averages
characterize dimerization. The mean
endpoint product over $XX,YY$ settings and the mean signed $Z$
outcome at either end (left if available, otherwise minus right)
estimate the logical spin. Empty averages vanish. A 16-unit tanh
layer takes the centered inputs, with separate affine readouts
for the standardized moments and the gates.

\begin{figure}[!htb]
\centering
\includegraphics[width=\linewidth]{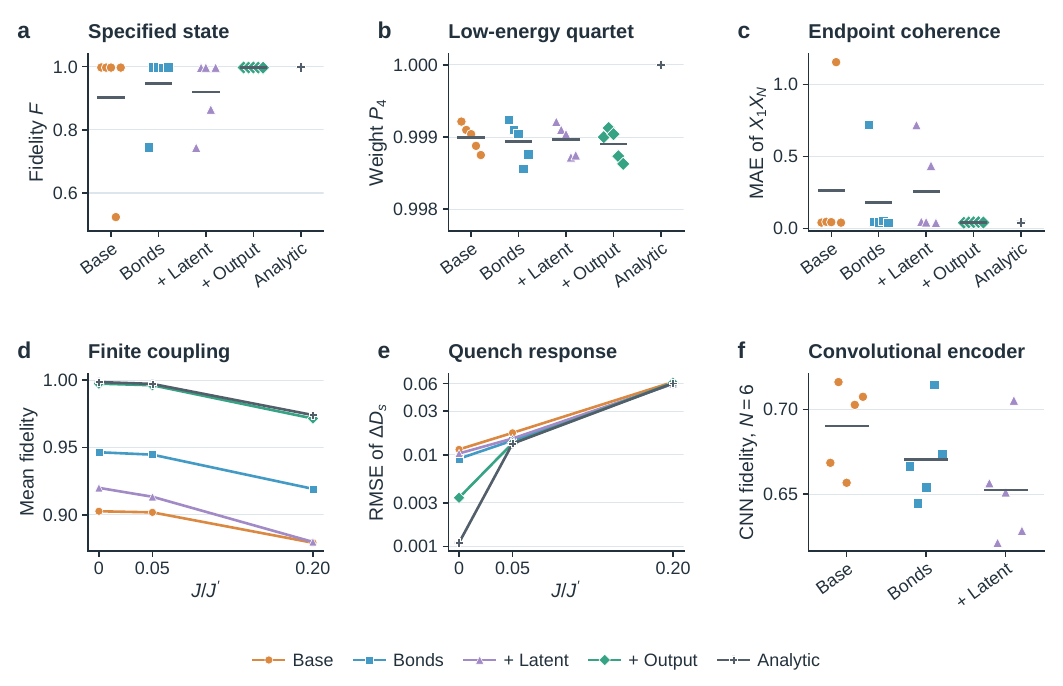}
\caption{\textbf{Preparing a specified edge state.}
\textbf{(a--c)} Fidelity, weight in the four ground states and
mean absolute error in $C$ at $J=0$. Points show five starts and
lines their means. Analytic uses Eq.~(\ref{eq:edge_ipw}).
\textbf{(d,e)} Fidelity and rms error in the change of $D_s$ after
a quench, without refitting. The error pools four times.
\textbf{(f)} Separate six-spin test at 128 shots with
a narrow convolutional encoder and depth five
(Sec.~\ref{sec:xxz_diagnostics}).}
\label{fig:edge_discovery}
\end{figure}

The first block couples the ends $(1,N)$ directly. It applies $e^{aG}$
to $|01\rangle$ on that pair and each interior dimer, with
$G=|10\rangle\langle01|-|01\rangle\langle10|$. The endpoint angle
$\tfrac12\operatorname{atan2}(q_x,q_z)$ sets the logical spin direction
from two affine outputs. Other angles use one quarter of their readouts
with offset $-\pi/4$ on interior dimers. Subsequent blocks apply
$e^{aZ_cG_{i,i+1}}$ on odd then even bonds, alternating the spectator
$c$ from left to right where possible. Block counts exclude routing and
gate decomposition.

The Base objective combines moment and likelihood losses
(Sec.~\ref{sec:unified_objective}). Bonds adds a head for the four
bond moments and + Latent adds a second head for $C$
[Eq.~(\ref{eq:sm_physical_schedule})]. The + Output objective
retains both and constrains the circuit through
$0.1(\langle X_1X_N\rangle_{\widehat\rho}-\widehat x')^2$,
using the unstandardized endpoint product average from the target.

We divide the circle into 28 blocks centered at $2\pi j/28$ and sample
eight stratified angles per block. Blocks with $j\bmod 7\in\{0,5\}$
give 64 test angles, remainder 3 gives 32 validation angles and the
rest give 128 training angles. Each 512-shot input has an independent
512-shot target for all losses, with four pairs per test angle.
For every objective, the lowest Base validation loss selects one of
40 Adam epochs (batch size eight, cosine decay from 0.006 to 0.0006,
gradients clipped componentwise at one).

\begin{figure}[!htb]
\centering
\includegraphics[width=\linewidth]{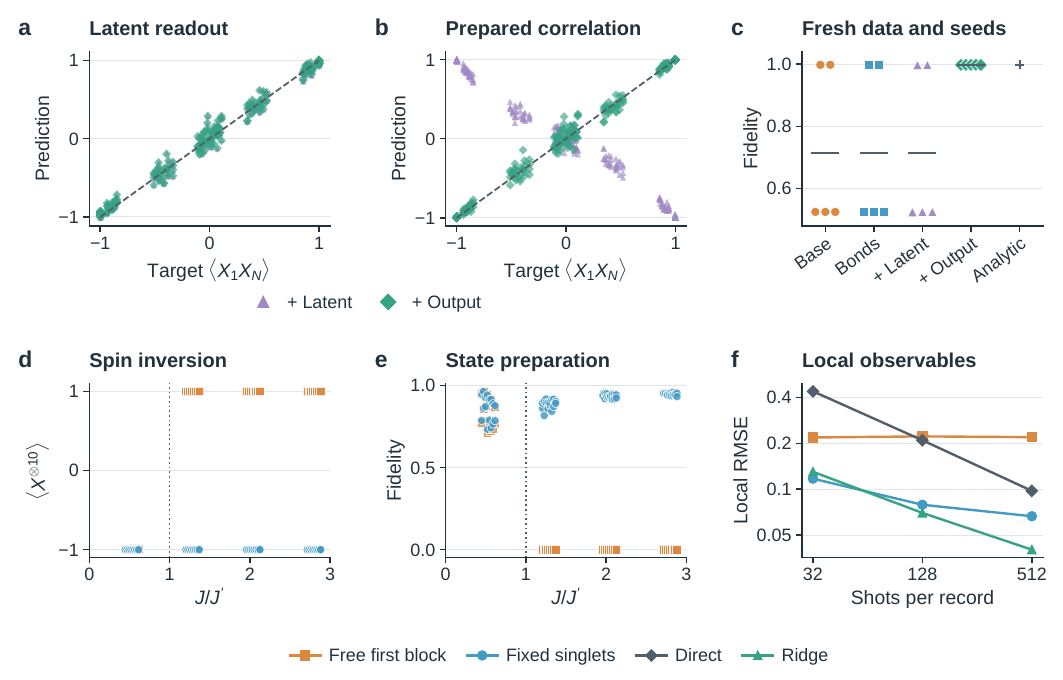}
\caption{\textbf{Coherence and spin inversion.}
\textbf{(a,b)} Predictions of $C$ from the code and the prepared state
on the same 256 inputs (repeat, seed 31). \textbf{(c)} Mean test
fidelity per fit. \textbf{(d,e)} Spin inversion and fidelity averaged
over five starts at each point on a separate XXZ grid
(Sec.~\ref{sec:grid_symmetry}). Dotted lines mark $J=1$.
\textbf{(f)} RMSE over 27 bond moments with 128 training states.}
\label{fig:edge_confirm}
\end{figure}

Four of 15 initial fits without the output penalty gave $F<0.90$
despite quartet weights above $0.9987$ [Fig.~\ref{fig:edge_discovery}].
Replacing the measured inputs with exact moments left all four below
$0.90$. Setting just the first angle from the measured endpoint
direction raised all four above $0.997$.

An independent repeat used the same objectives on disjoint angles
with fresh records (data seeds 120391 and 238941, paired starts
$7,11,17,23,29$ and $31,37,41,43,47$, respectively). In three + Latent
fits of the repeat the head predicted the correct sign while the
circuit reversed it [Fig.~\ref{fig:edge_confirm}(a,b)]. Penalizing
the output suppressed these reversals and raised the mean $F$ over
starts from $0.714$ to $0.997$. The bulk error barely changed
(Table~\ref{tab:edge_risk}). Validation selection gave high fidelity
for both objectives ($0.9976$ and $0.9972$).

\begin{table}[!htb]
\caption{Independent repeat at $J=0$. Bulk and edge errors $b,e$ and
the infidelity bound $c+e$ use Eq.~(\ref{eq:edge_witness}), with $c$
the sum of interior singlet failure probabilities. The last column
uses Eq.~(\ref{eq:independent_risk}).}
\label{tab:edge_risk}
\centering
\begin{tabular}{lrrrrr}
\toprule
Model & $b$ & $e$ & $1-F$ & $c+e$ & Mean $\widehat\ell$\\
\midrule
Base & .001247 & .285411 & .286240 & .287304 & .287798\\
Bonds & .001251 & .285416 & .286250 & .287312 & .287808\\
+ Latent & .001284 & .285306 & .286159 & .287255 & .287713\\
+ Output & .001189 & .001594 & .002610 & .003395 & .001062\\
Analytic & 0 & .001429 & .001429 & .001429 & $-.000118$\\
\bottomrule
\end{tabular}
\end{table}

For $T=256$ inputs and $M'=512$ fresh target shots, let $a_i$ be
the mean projected vector $u_i$ across starts or a paired difference
of means. The score range per shot is
$d_i=\max(4.5|a_{ix}|,1.8|a_{iz}|)$. Conditional on sources, inputs
and fits, the simultaneous 95\% Hoeffding half-width for $H=9$
scores (five means and four differences from + Output) is
\begin{equation}
 \epsilon_H=
 \sqrt{\frac{\ln(2H/0.05)\sum_{i=1}^T d_i^2}{2T^2 M'}}.
 \label{eq:conditional_ci}
\end{equation}
Relative to + Latent, + Output reduces estimated infidelity by $0.28665$
(95\% interval $[0.26914,0.30416]$, exact reduction $0.28355$).
The analytic rule uses the known circle and interior singlets,
improving on + Output by $0.00118$ ($[0.00046,0.00190]$).
With 16 validation inputs and 20 fits, raising $M'$ from one to
16 reduced the number of selections with $1-F>0.45$ from 24 to zero
(Table~\ref{tab:validation_risk}).

\begin{table}[!htb]
\centering
\caption{Mean test infidelity on a common fresh set after 256 selections
by Eq.~(\ref{eq:independent_risk}) using $n$ validation inputs and
$M'$ target shots each. Candidates comprise 20 fits ($L=20$) or
these fits plus the analytic rule ($L=21$).}
\label{tab:validation_risk}
\begin{tabular}{crrrcrrr}
\toprule
&\multicolumn{3}{c}{$L=20$}& &\multicolumn{3}{c}{$L=21$}\\
\cmidrule{2-4}\cmidrule{6-8}
$n$ & $M'=1$ & $16$ & $512$ && $M'=1$ & $16$ & $512$\\
\midrule
1  & .217262 & .084910 & .015140 && .197233 & .084570 & .012746\\
4  & .190435 & .009758 & .002589 && .181304 & .009424 & .001928\\
16 & .045555 & .002601 & .002557 && .045273 & .002184 & .001751\\
64 & .002628 & .002577 & .002493 && .002296 & .002068 & .001630\\
\bottomrule
\end{tabular}
\end{table}

\paragraph{Weak coupling of the ends to the bulk.}
To track the logical states at $J=0.05,0.20$ and $\Delta=J'=1$, let
$V_J$ contain the two lowest orthonormal eigenvectors at zero magnetization.
The decomposition
$V_J^\dagger W=USV^\dagger$ gives the aligned basis
$W_J=V_JUV^\dagger$. Only $\theta=3\pi/2$ gives the ground state.
Without refitting, + Output in the repeat achieved mean
$F=0.9960,0.9697$ on transported states and $0.9964,0.9744$ on
the respective ground states.

\paragraph{When local dynamics senses the edge coherence.}
Figure~\ref{fig:edge_discovery}(e) uses exact changes in
$D_s(t)=\langle O_D\rangle_t$, the odd--even difference in Bell-state
fidelity, after the uniform Heisenberg quench (Sec.~\ref{sec:common_quench})
at $\tau=0.25,0.50,0.75,1$. For the two Bell branches at $J=0$,
every region missing either end has the same reduced state.
A bond term must therefore spread to both ends before it can distinguish
the branches. Each nested commutator adds at most one site.
For ten spins we evaluate the first allowed coefficient as
$\langle\mathrm{ad}_{H}^{8}(O_D)\rangle_\pm/8!$ with
$\mathrm{ad}_{H}(A)=[H_f/J_0,A]$. The two responses differ by
\begin{equation}
 \Delta D_+-\Delta D_-=-(1024/175)\tau^8+O(\tau^{10}).
\end{equation}
Odd powers vanish because the states, Hamiltonian and observable are real.
The risk in Eq.~(\ref{eq:bell_risk}) thus starts at $\tau^{16}$.
An accurate early-time bond response can coexist with a reversed
edge coherence, which $X_1X_N$ detects immediately.

\SMindex{edge_curves}{sector_test}
\subsection{Learning the edge state and selecting the spin sector}
\label{sec:curves}\label{sec:grid_symmetry}\label{sec:network_diagnostics}

\begin{figure}[!htb]
\centering
\includegraphics[width=\linewidth]{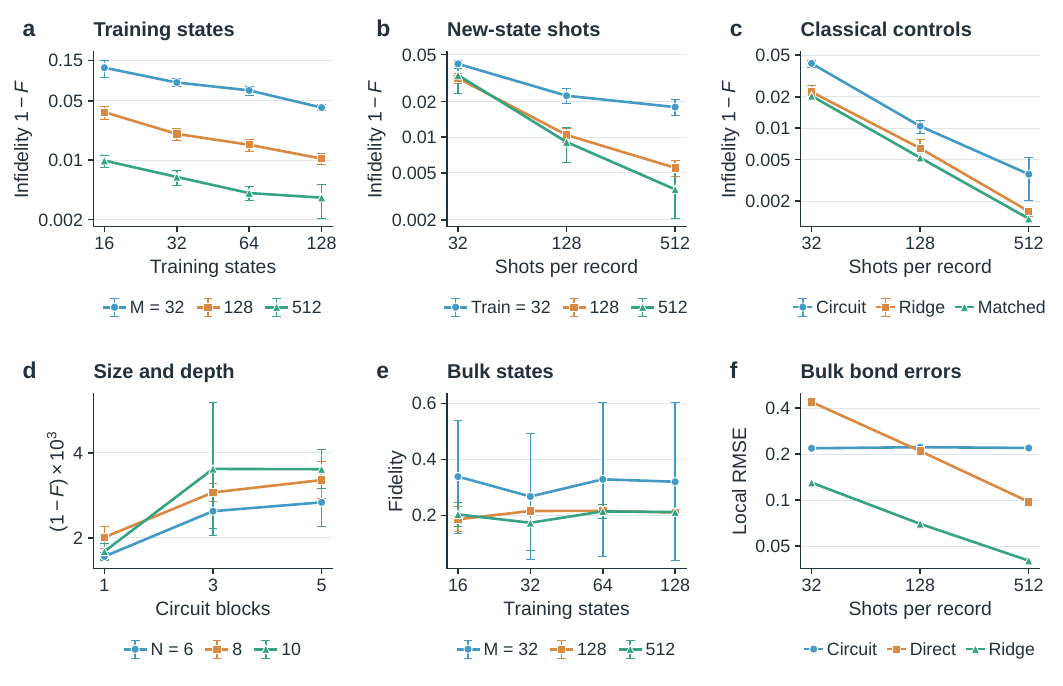}
\caption{\textbf{Generalization to held-out blocks.}
\textbf{(a--c)} Ten spins and three blocks at $J=0$.
Training and input shots vary together in (a). At 128 training angles,
color indicates training shots in (b) and the matched estimator uses conditional
averages in (c). \textbf{(d)} Size and depth at 128 angles and 512 shots.
\textbf{(e,f)} Separate grid with trainable first block and bond head,
using 128 training states in (f). Bars give one standard deviation
over five runs. Direct estimates and the kernel in (f) use fixed records.}
\label{fig:edge_curves}
\end{figure}

The known logical circle gives a benchmark for learning from a finite
set of training states. At 32 shots per record, increasing the training
set from 16 to 128 angles raised mean + Output fidelity on held-out
blocks from $0.877$ to $0.958$ [Fig.~\ref{fig:edge_curves}(a)].
At 512 shots and 128 angles the circuit reached $0.99638$. Projecting
onto the known circle gave $0.99840$ for Gaussian kernel ridge
regression and $0.99864$ for direct conditional averages. Regression
predicts the two endpoint averages from all six features, with
validation by endpoint MSE.

Five runs vary training angles, records and initialization at fixed
validation and test inputs. All 540 fits use nested budgets, 320
updates and 20 validation checks. Training and validation require
$2n_{\rm tr}M_{\rm tr}$ and $64M_{\rm tr}$ copies, respectively.
The six-spin comparison in Fig.~\ref{fig:edge_discovery}(f) changes
the encoder, gates, reference and training settings together. The raw-record
network gives $F=0.65$--$0.69$ across the first three losses versus
about $0.991$ with six features and five blocks.

\paragraph{Spin inversion.}
For $J>0$ the first block sets an upper bound on fidelity.
On a separate XXZ grid we train the three-block,
six-input model with Bonds and no endpoint penalty.
Disjoint $J$ columns supply 128 training, 32 validation and 64 test points.
All test states have eigenvalue $-1$ under $P=X^{\otimes10}$.
Spin inversion reverses both $Z_c$ and $G$, so controlled exchanges
preserve the sector weights set by the first five angles. Thus
\begin{equation}
 \langle P\rangle_{\widehat\rho}=\prod_{j=1}^5\sin(2a_j),\qquad
 F\leq \tfrac12(1-\langle P\rangle_{\widehat\rho}).
 \label{eq:sector_limit}
\end{equation}
On 48 test points with $J>1$ at 512 shots, mean $\langle P\rangle$
was $+0.99881$. Equation~(\ref{eq:sector_limit}) then limits mean
$F$ to $0.00060$ (observed $0.00004$).
Fixing $a_j=-\pi/4$ prepares five singlets in the correct sector and
removes five angles. All subsequent gates preserve that sector.
Fidelity improved for every paired start on a disjoint repeat
(Table~\ref{tab:sector_test}). For the 27 bond moments, kernel ridge
regression on the six standardized features, selected by validation
bond error, gave the lowest local MSE.

\begin{table}[!htb]
\centering
\caption{Ten spins, 128 training states and 512 shots per record on two
disjoint grids. Means cover 64 test states, with fidelity standard
deviations across five paired starts. Local MSE covers $XX,YY,ZZ$
on all nine bonds. The last two methods estimate only these moments.}
\label{tab:sector_test}
\begin{tabular}{lcccc}
\toprule
 & \multicolumn{2}{c}{Fidelity} & \multicolumn{2}{c}{Local MSE}\\
Method & First grid & Repeat & First grid & Repeat\\
\midrule
Free angles & $0.2121\pm0.0012$ & $0.5456\pm0.3288$ & 0.04818 & 0.02186\\
Fixed singlets & $0.9060\pm0.0042$ & $0.9071\pm0.0073$ & 0.00442 & 0.00414\\
Direct estimates & --- & --- & 0.00951 & 0.00892\\
Kernel ridge regression & --- & --- & 0.00161 & 0.00166\\
\bottomrule
\end{tabular}
\end{table}

\paragraph{Cost of sharing one preparation rule.}
At $J=0$ we can compare a single network with the best circuit
chosen separately for each record (Proposition~\ref{prop:network_learning}).
For ten spins and three blocks we fix the rules before drawing 8192
fresh 512-shot records. Here $Q$ is uniform on the entire circle,
including the training intervals. Figures~\ref{fig:edge_discovery}
and~\ref{fig:edge_confirm} use held-out blocks.

Let $k_{j,s}$ count outcomes $s=\pm1$ of the two endpoint statistics
$j=x,z$ in Sec.~\ref{sec:edge_tests}. For $r=(\sin\theta,\cos\theta)$,
\begin{equation}
 p(\theta\mid D)\propto\prod_{j,s}(1+s r_j)^{k_{j,s}},\qquad
 r_D=\mathbb E[r\mid D],\qquad
 \mathcal R^\star_{\mathcal C,Q}(D)=\mathbb E_Q[(1-\|r_D\|)/2].
 \label{eq:uniform_edge_posterior}
\end{equation}
The endpoint outcome counts determine the posterior because the interior
is independent of $\theta$. Conditional fidelity is $(p+r_D\cdot u)/2$,
including leakage (Sec.~\ref{sec:oracle}). It is maximal for intact
interior singlets and a logical spin aligned with $r_D$. Quadrature
over 1024 equally spaced midpoints integrates the likelihood and first
moments exactly (trigonometric degree at most 513).

Two tanh units suffice to approximate this direction across records.
The shared rule $h_0$ uses $q_j=\tanh(0.01\,\bar s_j)$ for conditional
averages $\bar s_j$, with biases that undo centering. It sets the
endpoint angle to zero at the origin and all other readouts to zero,
retaining dimer offsets. Mean conditional infidelity is $0.000727$
at the optimum and $0.001170$ for $h_0$, giving
\begin{equation}
 0\le A_{\rm enc}+A_{\rm share}
 \le \mathcal R_Q(h_0)-\mathcal R^\star_{\mathcal C,Q}(D)
 \le 0.00128 \quad\text{(one-sided 95\% confidence)} .
 \label{eq:edge_sharing_cost}
\end{equation}
For paired mean excess $s=0.00044230$ the upper root of
$8192\,{\rm kl}(s\Vert u)=\ln20$ bounds the combined cost
(Proposition~\ref{prop:selection}).

\paragraph{Training data and initialization.}
To separate the effect of sampling training states from that of
initialization and batch order, we cross five training draws $i$
with five seeds $j$ for + Output [Fig.~\ref{fig:edge_curves}]. Each
draw supplies nested sets of 16 and 128 angles with common validation
and 320 updates.
For output projectors $P_{ij}$ define
$A_i=\bar P_{i\cdot}-\bar P$, $B_j=\bar P_{\cdot j}-\bar P$ and
$C_{ij}=P_{ij}-\bar P-A_i-B_j$. These terms are orthogonal under
uniform averaging~\cite{Adlam2020Double}. Equation~(\ref{eq:distance_identity})
then gives
\begin{equation}
 2\bar{\mathcal R}=V_D+\mathbb E\|\bar P-\mu_D\|_2^2+
 \mathbb E\|A_i\|_2^2+\mathbb E\|B_j\|_2^2+\mathbb E\|C_{ij}\|_2^2 .
 \label{eq:edge_crossing}
\end{equation}
Contributions to $\bar{\mathcal R}$ in units of $10^{-3}$ are
\[
 \begin{array}{c|r|rrrrr}
 n_{\rm tr}&\text{Total}&V_D/2&\text{Common}&\text{Data}&\text{Seed}&\text{Interaction}\\ \hline
 16 &9.786&0.727&2.168&5.594&0.772&0.526\\
 128&2.793&0.727&0.703&0.757&0.416&0.191
 \end{array}
\]
Increasing the number of angles lowered risk in all 25 pairs.
Variation across training draws accounts for 69\% of the decrease.
The common term measures the deviation of $\bar P$ from the posterior
mean $\mu_D$. The contribution $V_D/2$ from mixing within this posterior
depends on the measurement design and stays fixed.

\paragraph{A sign test for optimization error.}
Reversing the sign of the affine readout $q_x$, including its bias,
flips the coherence in the first block. We test this reflection at
every epoch of the ten repeat fits with + Latent or + Output.
We rescore the training set at fixed auxiliary weights
$0.0125$ each, retaining the $0.1$ penalty for + Output.
The reflected rules $h_t^-$ are feasible, giving
$\zeta_{\rm search}\ge[\min_t\widehat L_n(h_t)-
\min_t\widehat L_n(h_t^-)]_+$.
For + Latent the mean lower bound on search error was $0.002905$,
compared with mean $\zeta_{\rm sel}=0.000052$. Choosing between each
retained rule and its reflection by training loss corrected three signs.
The full-string likelihood favored the corrections while the local losses
changed by less than $10^{-9}$. Mean infidelity on fresh records fell
from $0.27669$ to $0.00440$. With + Output the same test selected no
reflections and the risk remained $0.00261$.

For each record $D$ the drop in infidelity $g(D)$ averaged over the
five + Latent fits obeys $|g|\le3/5$.
Applying the same one-sided bound to $(1-5g/3)/2$ gives
$\mathbb E_Q g\ge0.2576$ at 95\% confidence for fixed fits. Since
reflection stays within the same network class, the original fits
exceed the optimal shared risk by at least this much on average.

\section{Fermi-Hubbard ground states}
\label{sec:ladder}

\SMindex{}{ladder_grid}
\subsection{Orbital measurements and preparation at half filling}
\label{sec:orbital_readout}\label{sec:ladder_training}

On the four-rung ladder, a change in hopping can move a pair of
electrons between orbitals of opposite rung parity. Measuring the
occupation difference between even and odd orbitals lets the circuit
follow this rearrangement.

An open ladder with $N_s=2L$ sites has $4L$ spin orbitals. At half
filling we fix $N_\uparrow=N_\downarrow=L$. Write $\mathcal B_x,\mathcal B_y$
for the leg and rung bonds and
$K_{b\sigma}=c^\dagger_{i\sigma}c_{j\sigma}+c^\dagger_{j\sigma}c_{i\sigma}$
for hopping of spin $\sigma$ on $b=(i,j)$. We use
\begin{equation}
 T_\mu=\sum_{b\in\mathcal B_\mu,\sigma}K_{b\sigma},\qquad
 V=\sum_i n_{i\uparrow}n_{i\downarrow},\qquad
 H=UV-t_xT_x-t_yT_y,\qquad
 \bm m=(D,K_x,K_y)^{\mathsf T}=\frac{1}{N_s}
 \begin{pmatrix}\langle V\rangle\\\langle T_x\rangle\\\langle T_y\rangle\end{pmatrix}.
 \label{eq:ladder_moments}
\end{equation}
The three moments give double occupancy and hopping along legs and
rungs, all per site. In units of $t_x>0$ we write $u=U/t_x$, $r=t_y/t_x$.
We diagonalize $H$ in the sector of dimension $\binom{2L}{L}^2$,
which is 4900 for $L=4$ and 63504 for $L=5$.

At $u=0$ the one-particle levels are
$\epsilon_{m,\pm}/t_x=-2\cos[m\pi/(L+1)]\pm r$, $m=1,\ldots,L$.
For $L=4$ the levels $a=(2,+)$ and $b=(3,-)$ cross at the Fermi
energy at $r_*=2\cos(2\pi/5)$. The doubly occupied orbital changes
from $a$ to $b$ as $r$ increases. Repulsion mixes the orthogonal
closed-shell determinants $\Phi_r$ at $r=0.50$ and $0.68$.
We choose their relative phase so that
$\langle\Phi_{0.50}|V|\Phi_{0.68}\rangle=-0.15$, favoring the equal-weight
sum over the difference. A pair rotation sets the reference for $d$
blocks of interaction and hopping gates,
\begin{equation}
 |\Phi(\alpha)\rangle=\cos\alpha\,|\Phi_{0.50}\rangle+
                   \sin\alpha\,|\Phi_{0.68}\rangle,\qquad
 |\psi_{\bm\theta}\rangle=B_d\cdots B_1|\Phi(\alpha)\rangle,\qquad
 B_j=e^{-i\theta_{jy}T_y}e^{-i\theta_{jx}T_x}e^{-i\theta_{jD}V}.
 \label{eq:ladder_layers}
\end{equation}
With $P_q^\dagger=c_{q\uparrow}^\dagger c_{q\downarrow}^\dagger$,
the rotation is $\exp[\alpha(P_b^\dagger P_a-P_a^\dagger P_b)]$.
The orbital phases fix $P_b^\dagger P_a|\Phi_{0.50}\rangle=|\Phi_{0.68}\rangle$
as in Eq.~\eqref{eq:ladder_layers}. The single-reference control
starts from $\Phi_{0.68}$. Both circuits conserve each spin population,
so we simulate every gate in the same sector.

For the exact ground state $|\psi_{u,r}\rangle$, the best reference
in this span is its normalized projection, with fidelity
$p_2(u,r)=\sum_{s\in\{0.50,0.68\}}|\langle\Phi_s|\psi_{u,r}\rangle|^2$.
At $u=1$ the weight shifts between determinants near the free crossing
[Fig.~\ref{fig:ladder_repeats}(h)], while $p_2$ remains high.
At $r=0.48,0.65,0.81$ it is $0.947$, $0.949$ and $0.957$, respectively,
with sector gaps $0.218$, $0.051$ and $0.280$ in units of $t_x$.

\paragraph{Measuring hopping in an orbital basis.}
Each record uses 1024 of 4096 copies to measure site occupations for
$D$. On each remaining copy we draw one perfect matching $\mathcal M$
of sites for both spins. With probability $1/2$ we sample uniformly
from all $(2L-1)!!$ matchings and otherwise uniformly from the $C_L$
nearest-neighbor matchings. The counts are $(105,5)$ and $(945,8)$ for $L=4,5$.
If $m_b$ nearest-neighbor matchings contain $b$, then
\begin{equation}
 \pi_b=\Pr(b\in\mathcal M)=\frac{1}{2(2L-1)}+\frac{m_b}{2C_L}.
\end{equation}
For each spin the occupation difference between the symmetric and
antisymmetric orbitals $a_{b\sigma,\pm}=(c_{i\sigma}\pm c_{j\sigma})/\sqrt2$
equals $K_{b\sigma}$. Weighting each observed bond by $1/\pi_b$ gives
the orbital shadow estimate
\begin{equation}
 \widehat K_\mu=\frac{1}{3072N_s}\sum_{s=1}^{3072}
 \sum_{b\in\mathcal M_s\cap\mathcal B_\mu,\sigma}
 \frac{n^{(s)}_{b\sigma,+}-n^{(s)}_{b\sigma,-}}{\pi_b}
 \label{eq:ladder_orbital}
\end{equation}
of the hopping moments in Eq.~\eqref{eq:ladder_moments}. The identity
$\mathbb E[\mathbf 1_{b\in\mathcal M}/\pi_b]=1$ makes the estimate unbiased.

The gain in precision is greatest on the rungs. In each spin block
the Jordan--Wigner order follows one leg and then the other in the
same direction, giving two strings of weight $L+1$ per rung hopping.
With independent uniform Pauli bases, each weight-$w$ string contributes
$3^w$ times the product of the measured signs on a match and zero
otherwise. We average over all 4096 copies. Across 240 fresh records
per scheme on the $2\times4$ ladder, the root-mean-square errors in
$(D,K_x,K_y)$ are $(0.00480,0.01439,0.06555)$ for Pauli measurements and
$(0.00306,0.01892,0.01012)$ for orbital measurements. At fixed copy
count the improved rung estimate costs extra gates and some precision
along the legs.

\paragraph{Predicting all angles from one record.}
At inference, one affine map sets every angle, including $\alpha$ when
present, from the three measured moments standardized by their training
means and standard deviations. At each training and validation point we
pair each of two inputs with an independent target $\widehat{\bm m}'$
from 4096 additional copies. We fit $A$ by matching the simulated
moments $\bm m_{\bm\theta}$ to that target,
\begin{equation}
 \bm\theta=A(1,\widetilde D,\widetilde K_x,\widetilde K_y)^{\mathsf T},
 \qquad \mathcal L_{\mathcal O}
 =\frac{1}{3}\|W(\bm m_{\bm\theta}-\widehat{\bm m}')\|_2^2,
 \qquad W=\operatorname{diag}(4,1,1).
 \label{eq:ladder_fit}
\end{equation}
At $d=3$, $A$ has 36 coefficients for one reference and 40 for two.
The fit uses measured moments alone, with $\lambda_{\rm NLL}=0$
in Eq.~(1) of the Letter. The couplings and exact states enter evaluation.

Let $\bm m_0$ be the exact source moments and $\Sigma'$ the covariance
of $\widehat{\bm m}'$. At fixed source, map and input, averaging
over the independent target removes the cross term, giving
\begin{equation}
 \mathbb E_{\widehat{\bm m}'}\mathcal L_{\mathcal O}
 =\tfrac13\|W(\bm m_{\bm\theta}-\bm m_0)\|_2^2+
 \tfrac13\operatorname{Tr}(W\Sigma'W^{\mathsf T}).
\end{equation}
Target noise hence adds a constant to the expected loss. Individual
draws still affect the fit on finite data.

The moments also determine the energy $\langle H\rangle=N_s\bm h^{\mathsf T}\bm m$,
where $\bm h=(U,-t_x,-t_y)^{\mathsf T}$. For a unique ground state,
each orthogonal component costs at least the gap $\Delta_{\rm sec}>0$
within the conserved sector. Cauchy--Schwarz then gives
\begin{equation}
 1-F\leq\frac{\langle H\rangle_{\bm\theta}-E_0}{\Delta_{\rm sec}}
 \leq\frac{N_s\|W^{-1}\bm h\|_2}{\Delta_{\rm sec}}
 \left[\sqrt{3\mathcal L_{\mathcal O}}+
       \|W(\widehat{\bm m}'-\bm m_0)\|_2\right].
 \label{eq:ladder_gap}
\end{equation}
Exact agreement of the three moments fixes the state when the ground
state is unique in this sector. A small gap near the orbital crossing
amplifies the effect of residual errors in the bound. We evaluate
fidelity directly by overlap.

\begin{table}[!htb]
\centering
\caption{Disjoint Cartesian grids for both sizes. We fixed the holdout
grid after choosing depths three and five for comparison.}
\label{tab:ladder_grid}
\begin{tabular}{lllc}
\toprule
Split & $u$ & $r$ & Points\\
\midrule
Training & $0.5,2,3.5,5,6.5,8$ & $0.45,0.60,0.75,0.90$ & 24\\
Validation & $1.6,4.6,7.6$ & $0.53,0.79$ & 6\\
Test & $1.25,2.75,4.25,5.75,7.25$ & $0.50,0.68,0.84$ & 15\\
Confirmation & $1,2.5,4,5.5,7$ & $0.48,0.65,0.81$ & 15\\
Holdout & $0.9,2.4,3.9,5.4,6.9$ & $0.49,0.64,0.82$ & 15\\
\bottomrule
\end{tabular}
\end{table}

For $j=1,2,3$ we initialize the biases of
$(\theta_{jD},\theta_{jx},\theta_{jy})$ at $(0.25j,-0.25,-0.15)$
and the input weights at zero, perturbing both by independent
Gaussian draws of standard deviation $0.06$. The pair rotation starts
at $\alpha=\pi/4$ for every input. We run up to 120 L-BFGS-B iterations
with adjoint gradients and select the lowest validation loss among
the initial point, every tenth iterate and the final iterate.

At each size, all fits for one measurement scheme share two evaluation
inputs per point and 16 fresh records per confirmation point.
For $L=4$ each combination of measurement and reference uses five
independent training and validation sets with five starts apiece
(seeds $11,23,37,53,71$). We include all 100 fits.
For $L=5$ the same seeds and two depths give 20 fits on one data set
per scheme, so the spread at fixed depth and readout reflects initialization.

\SMindex{ladder_repeats}{ladder_four,ladder_five}
\subsection{What the record controls beyond the reference state}
\label{sec:fixed_span_example}\label{sec:ladder_five}

On four rungs, two bounds test which distinctions the record preserves
and which gates must adapt to it. A decoder given only $u$ must prepare
the same density matrix $\sigma_u$ for all $n_u$ targets at that $u$.
Writing $\bar\rho_u=n_u^{-1}\sum_r|\psi_{u,r}\rangle\langle\psi_{u,r}|$
for their mean, the mean fidelity over $n=\sum_u n_u$ targets obeys
\begin{equation}
 \overline F=\sum_u\frac{n_u}{n}\operatorname{Tr}(\sigma_u\bar\rho_u)
 \le B_U=\sum_u\frac{n_u}{n}\lambda_{\max}(\bar\rho_u).
 \label{eq:ladder_bound}
\end{equation}
The leading eigenvectors of $\bar\rho_u$ attain the bound.
Grouping by $r$ gives $B_{t_y}$ and pooling the grid gives the best
fixed state. A decoder using a single scalar function of both
couplings can exceed either conditional bound.

If the gates after the pair rotation are fixed, every output lies in
the same two-dimensional subspace, whatever the encoder. In a fixed
$k$-dimensional subspace $S$ each output obeys $\sigma_i\le P_S$.
For targets $\rho_i$ with mean $\bar\rho=\sum_i\rho_i/n$,
\begin{equation}
 \overline F\le \operatorname{Tr}(P_S\bar\rho)
 \le\sum_{j=1}^k\lambda_j^\downarrow(\bar\rho).
 \label{eq:span_ceiling}
\end{equation}
In the eigenbasis of $\bar\rho$, the diagonal entries of $P_S$ lie
in $[0,1]$ and sum to $k$. Normalized projections onto the leading
eigenspace attain the bound for known targets. At $k=2$ the normalized
Gram matrices of the 15 targets give bounds $0.94488,0.93895,0.93550$
on the test, confirmation and holdout grids. With orbital measurements
and two references, the means are $0.94363,0.94742,0.94901$.
Of 25 fits sharing evaluation records, 13, 24 and 24 exceed the
respective bounds. Thus the confirmation and holdout means require
the record to control gates beyond the pair rotation.

\begin{table}[!htb]
\centering
\caption{Three-layer mean fidelity on four rungs. Uncertainties give
the SD of five training-set means. Fresh inputs resample the 15
confirmation states. The last four rows give the optimal mean
fidelity for each restriction, computed from the exact targets.}
\label{tab:ladder_four}
\begin{tabular}{llcccc}
\toprule
Measurement & Reference & Test & Confirmation & Fresh inputs & Holdout\\
\midrule
Local Pauli & Single & 0.3447 & $0.3121\pm0.0093$ & 0.3171 & 0.3230\\
Orbital & Single & 0.3573 & $0.3275\pm0.0027$ & 0.3278 & 0.3220\\
Local Pauli & Double & 0.9065 & $0.9106\pm0.0154$ & 0.9128 & 0.9131\\
Orbital & Double & 0.9436 & $0.9474\pm0.0041$ & 0.9478 & 0.9490\\
\midrule
\multicolumn{2}{l}{One fixed state} & 0.8558 & 0.8481 & 0.8481 & 0.8435\\
\multicolumn{2}{l}{Given only $U$} & 0.9301 & 0.9248 & 0.9248 & 0.9213\\
\multicolumn{2}{l}{Given only $t_y$} & 0.9065 & 0.9002 & 0.9002 & 0.8976\\
\multicolumn{2}{l}{Fixed two-dimensional span} & 0.9449 & 0.9390 & 0.9390 & 0.9355\\
\bottomrule
\end{tabular}
\end{table}

\paragraph{Restricting both the information and the circuit.}
Take $S$ to be the leading two-dimensional eigenspace of the mean of
the 15 holdout states. For the conditional mean state $\mu_Z$ given
information $Z$, a decoder with access to all pure states in $S$ has
\begin{equation}
 \varepsilon_{\mathcal C}=1-\operatorname{Tr}(P_S\bar\rho),\qquad
 \mathcal R^\star_{\mathcal C}=1-\mathbb E\lambda_{\max}(P_S\mu_Z P_S),
 \qquad V_Z=1-\mathbb E\operatorname{Tr}(\mu_Z^2).
\end{equation}
With the source known, $\varepsilon_{\mathcal C}=0.06450$.
We evaluate Eq.~(\ref{eq:span_risk}) with exact group labels,
independently of training.
\[
\begin{array}{lrrrr}
 \text{Information }Z & \text{None} & U & r & (U,r)\\ \hline
 V_Z &0.27703&0.13630&0.18395&0\\
 1-B(Z) &0.15647&0.07875&0.10236&0\\
 \mathcal R^\star_{\mathcal C}&0.15647&0.10180&0.12754&0.06450
\end{array}
\]
The best fixed state already lies in $S$, so the restriction costs
nothing without input information. Given $U$ alone, confining all
groups to $S$ adds $0.02306$ to the optimal error.

\begin{figure}[!htb]
\centering
\includegraphics[width=\linewidth]{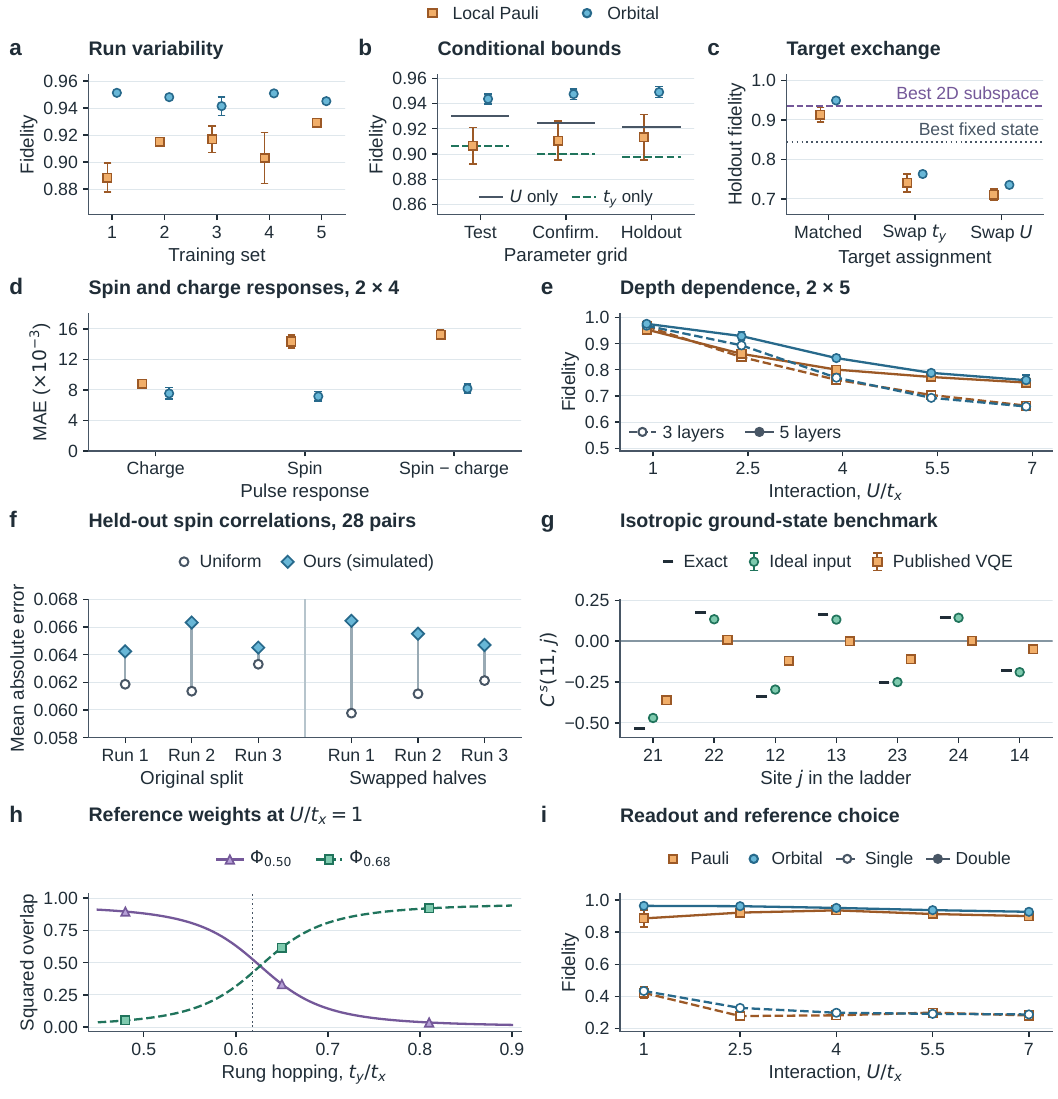}
\caption{\textbf{Ladder preparation and experimental spin correlations.}
\textbf{(a--d)} Four rungs. Confirmation fidelity by training set,
bounds given one coupling, holdout fidelity after exchanging targets
and pulse errors (Sec.~\ref{sec:ladder_pulse}).
\textbf{(e)} Holdout fidelity on five rungs.
\textbf{(f)} MAE in $C^s(i,j)$ over 28 site pairs. Lines connect the
uniform error to the mean error of 25 models for each Rainbow run.
The second group exchanges input and test halves of the on-site data.
\textbf{(g)} Correlations from simulated inputs, exact diagonalization and
published error-mitigated VQE measurements with reported statistical
errors~\cite{Stanisic2022Hubbard,Phasecraft2022HubbardData}. We simulate the
learned circuits in (f,g) without noise.
\textbf{(h)} Ground-state weights on each determinant. The dotted line
marks the free crossing. Symbols mark the hoppings in Fig.~2(d) of the Letter.
\textbf{(i)} Three-layer fidelity averaged over those hoppings for both
measurements and references. Bars give sample SDs over five starts in
(a,e) and five training-set means in (b--d,i) and the predictions in (g).}
\label{fig:ladder_repeats}
\end{figure}

At $u=1$ a single reference favors the side of the crossing with the
same orbital occupation [Fig.~2(d) of the Letter]. Starting from
$\Phi_{0.68}$ gives mean fidelity $0.880$ at $r=0.81$ and $0.008$ at
$r=0.48$. A separate fit with pair rotation to the same orbital records
exceeds $0.95$ at all three hoppings.

At stronger repulsion, weight moves to other configurations.
Evaluating each circuit just after the pair rotation [Fig.~2(e) of
the Letter] gives a mean fidelity within $0.0026$ of $p_2$ at every
confirmation point. At $u=7$ this averages $0.3112$ over $r$, near the
maximum $0.3114$. Three layers raise it to $0.9261$ by populating states
outside this span. Across the confirmation grid, a single determinant
and a coherent superposition give $0.2670$ and $0.5945$ before the
layers and $0.3275$ and $0.9474$ afterward [Fig.~\ref{fig:ladder_repeats}(i)].

All 25 orbital fits with two references exceed both conditional
holdout bounds ($F=0.9313$--$0.9539$). Scoring each preparation against
all other targets with the same $U$ or $t_y$ changes the mean from
$0.9490$ for matched targets to $0.7629$ or $0.7353$, respectively.

\paragraph{Cost of fitting a new record.}
For the 15 holdouts in Fig.~2(f) of the Letter the trained map sets
all ten angles without further optimization. We count joint objective
and gradient evaluations per input, including initialization and line
searches but excluding training, data acquisition and circuit execution.

The moment fit uses the same circuit and two orbital records per point,
one at a time. From the unperturbed biases and $\alpha=\pi/4$, it fits
the input moments in Eq.~\eqref{eq:ladder_fit}. VQE minimizes the known
energy on this circuit. Diagonalizing the Hamiltonian in the two
determinants sets its initial $\alpha$, with $(ju/12,-1/4,-r/4)$ in
block $j=1,2,3$. Both retain the lowest objective seen by L-BFGS-B.
At budgets of 21 and 51 evaluations the moment fit gives
$F=0.9363,0.9522$ and VQE gives $0.9641,0.9624$. A lower energy need
not imply higher fidelity.

A separate inversion interpolates exact moments on a disjoint
$16\times9$ grid and estimates both couplings by weighted least squares.
Exact diagonalization at the inferred couplings gives a classical
state vector with mean fidelity $0.9989$. Fitting the circuit angles
to this vector by maximizing squared overlap gives $0.9680$ in 51 evaluations.

\paragraph{Spatial correlations from the Rainbow measurements.}
The open ends distinguish bonds even at uniform hopping. We use three
spatial averages from the 16-qubit Rainbow experiment~\cite{Stanisic2022Hubbard}
to predict this pattern in held-out spin data. The isotropic point
$u=4$, $r=1$ lies outside the training range $0.45\le r\le0.90$.
All three archived single-layer runs at half filling (0915-220726,
0915-232632 and 0916-004446)~\cite{Phasecraft2022HubbardData} have
four settings with $10^5$ shots per setting and angle sign.
We omit the two calibration circuits.

For each sign we retain shots with four particles of each spin.
The first half of the retained on-site records gives $D$. The other
half gives the connected spin correlation
$C^s(i,j)=\langle m_i m_j\rangle-\langle m_i\rangle\langle m_j\rangle$,
where $m_i=n_{i\uparrow}-n_{i\downarrow}$. In the archive the horizontal
hopping energy after postselection equals $-8K_y$ and the two vertical
contributions sum to $-8K_x$ in units of $t_x$. We average the moments
and the test correlations separately over the two signs. The three
runs supply 68576 on-site input shots, 390733 hopping shots and 68579
held-out on-site shots in total.

Each frozen map receives one vector per run. In noiseless simulations
all 25 maps reproduce both measured contrasts in every run. Antiferromagnetic
correlations are strongest on the outer rungs and central leg bonds.
On outer leg bonds we predict $-0.222$ against $-0.107$ measured.
Figure~2(g) of the Letter groups the ten bonds by reflection symmetry,
averaging measurements over three runs and each training set's
predictions over five starts and three runs.

With zero local magnetization the mean on-site variance is $1-2D$.
Spreading the compensating correlation equally among seven partners
gives a uniform estimate $-(1-2D)/7$. We average absolute errors in
$C^s(i,j)$ over pairs, fits and runs. On the four rungs the circuit
gives $0.0462$ versus $0.0994$ for this estimate ($0.0465$ versus
$0.0982$ after exchanging halves). On the six leg bonds the errors
are $0.0992$ and $0.0641$. Including 18 nonadjacent pairs gives
$0.0650$ and $0.0622$ over all 28 pairs ($0.0656$ and $0.0610$ after
exchange) [Fig.~\ref{fig:ladder_repeats}(f)].

Figure~\ref{fig:ladder_repeats}(g) tests the same maps on 16 independent
4096-shot orbital records simulated from the exact isotropic ground
state. Mean fidelity to that state is $0.8975\pm0.0058$ (SD of five
training-set means) for these inputs and $0.5715$ for the grouped
hardware inputs. Both fidelities use noiseless circuit outputs.
Site labels give the leg and rung. The orange points show error-mitigated
correlations with propagated errors from Fig.~6(d) of Ref.~\cite{Stanisic2022Hubbard}.
Figure~2(g) of the Letter and panel (f) use particle-number
postselection alone. Fixed magnetization requires $\sum_j C^s(11,j)=0$
including the on-site term. The archived ground-state row sums to
$0.227362$~\cite{Phasecraft2022HubbardData}. We therefore use that file
for the experimental values and errors and compute the exact correlations
independently in two orbital orderings, which agree within $10^{-11}$.

\paragraph{A finite gap on five rungs.}
At half filling the free $2\times5$ ladder has gap $2t_x\min(r,1-r)$
for $0<r<1$. The two determinants in Eq.~\eqref{eq:ladder_layers}
coincide, so we start from $\Phi_{0.68}$ and train at this size.
For each seed the five-layer initialization appends two identity
blocks to the three-layer circuit. Two spatial reflections reduce
the gradient calculation to dimension 15912. We evaluate fidelities
in the full 63504-dimensional sector.

\begin{table}[!htb]
\centering
\caption{Mean fidelity on the $2\times5$ ladder. Holdout errors give the
sample SD over five initializations. The fixed state maximizes mean
fidelity on each grid. The last column gives the mean absolute error
in the change of double occupancy after a quench of the leg hopping
on the confirmation grid (Sec.~\ref{sec:ladder_pulse}).}
\label{tab:ladder_five}
\begin{tabular}{lcccccc}
\toprule
Measurement & Depth & Test & Confirmation & Fresh inputs & Holdout & $\Delta D$ error\\
\midrule
Local Pauli & 3 & 0.7597 & 0.7817 & 0.7843 & $0.7886\pm0.0006$ & 0.005370\\
Local Pauli & 5 & 0.8070 & 0.8241 & 0.8274 & $0.8279\pm0.0094$ & 0.006062\\
Orbital & 3 & 0.7757 & 0.7972 & 0.7970 & $0.7969\pm0.0007$ & 0.005130\\
Orbital & 5 & 0.8429 & 0.8594 & 0.8595 & $0.8596\pm0.0032$ & 0.005130\\
Fixed state & --- & 0.8628 & 0.8553 & 0.8553 & 0.8513 & 0.03519\\
\bottomrule
\end{tabular}
\end{table}

At fixed $U$ the mean pairwise fidelity of distinct holdout targets
is $0.9684$. Changing the rung hopping has less effect here than on
four rungs. For the five-layer orbital model, exchanging targets at
fixed $U$ changes the mean fidelity from $0.8596$ to $0.8486$,
whereas exchange at fixed $r$ gives $0.6149$. The model exceeds the
optimal fixed-state fidelity on the confirmation and holdout grids.
The fixed state gives higher fidelity on the test grid.

At strong repulsion, $(u,r)=(7,0.81)$, the orbital model gives $F=0.6053$ with three layers
and $0.7039$ with five. Optimizing the angles directly against the
exact state gives $0.6600$ and $0.8169$ for the better of two fixed
starts at each depth. These fits probe circuit capacity independently
of training and model selection.

\SMindex{}{hubbard_readout,hubbard_preparation}
\subsection{Readout and circuit capacity on a doped square}
\label{sec:hubbard_readout}

A doped $4\times4$ square separates the precision of a measurement
from the range of states accessible to a circuit. We take open
boundaries, isotropic hopping $t$ and seven electrons of each spin.
With $T_{ij,\sigma}=c^\dagger_{i\sigma}c_{j\sigma}+c^\dagger_{j\sigma}c_{i\sigma}$,
the double occupancy $D=\sum_i\langle n_{i\uparrow}n_{i\downarrow}\rangle/16$
and hopping sums $K_\alpha=\sum_{\langle ij\rangle\parallel\alpha,\sigma}
\langle T_{ij,\sigma}\rangle/16$ give the energy per site
$UD-t(K_x+K_y)$. To probe correlations across the vertical cut
we also measure $C=\sum_{\langle ij\rangle\in\mathrm{cut}}\langle
T_{ij,\uparrow}T_{ij,\downarrow}\rangle/4$ on the four horizontal
bonds joining the two halves.

In snake order with interleaved spins, a vertical hopping term can
have Pauli weight 15. Uniform local Pauli bases match that string
with probability $3^{-15}$. The ladder protocol in
Sec.~\ref{sec:orbital_readout} pairs spatial orbitals and conserves
both spin populations. A matchgate measurement on the square randomly
pairs the $2n$ Majorana operators and reads their pair parities.
A degree-$2k$ term contributes if all Majoranas in its support pair
among themselves. This event has probability
$p_{2k}=\binom{n}{k}/\binom{2n}{2k}$ and weight $1/p_{2k}$ in the
estimator. With $n=32$ spin orbitals, 4096 shots give an average of
65 contributions per Majorana bilinear in a hopping term and 3.2 per
four-Majorana term.

\begin{table}[!htb]
\centering
\caption{Root-mean-square errors of unbiased estimates from 4096
copies of one $U/t=4.5$ matrix product state (bond dimension
$\chi=256$). We use the exact first and second moments of each ideal
measurement, retaining covariances within each shot. Grouped Pauli
settings cover only part of the expansion of $C$.}
\label{tab:hubbard_readout}
\begin{tabular}{lrrrr}
\toprule
Readout & $D$ & $K_x$ & $K_y$ & $C$\\
\midrule
Uniform local Pauli & 0.00336 & 0.0174 & 6.4471 & 0.0350\\
Grouped Pauli (21 settings) & 0.00408 & 0.0142 & 0.0149 & ---\\
Uniform matchgate & 0.03648 & 0.0269 & 0.0269 & 0.1401\\
Occupation and matchgate & 0.00179 & 0.0311 & 0.0310 & 0.1618\\
Bond rotations (5 settings) & 0.00200 & 0.0080 & 0.0071 & 0.0109\\
\midrule
Reference expectation & 0.07283 & 0.6295 & 0.4969 & 0.4173\\
\bottomrule
\end{tabular}
\end{table}

Bond rotations give the smallest error in $C$ because one setting
measures both factors of the product on every cut bond. A
number-conserving $50{:}50$ rotation maps each $T_{ij,\sigma}$ to
an occupation difference. Multiplying the differences for both spins
gives the bond contribution in the same shot. The five settings
cover occupations and the odd and even bonds along each axis.
We use this protocol only to compare measurement errors.
The combined readout allocates 1024 shots to occupations for $D$
and 3072 to matchgate measurements for the other observables.

For each of the four readouts used in training, the encoder sets
$\theta=\tfrac12\tanh(b+\boldsymbol{w}\cdot\boldsymbol{x})$ from
standardized estimates $\boldsymbol{x}$ of $D,K_x,K_y$. Eight horizontal
dimer gates apply this same angle to a common spin-singlet reference.
Every gate lies on one side of the vertical cut, so the layer preserves
the entanglement spectrum across it. We draw independent inputs and
targets from $\chi=64$ sources for training ($U/t=2,6$) and validation
($U/t=3$). At $U/t=4.5,5$ we draw two inputs per coupling from
$\chi=256$ sources. For each matching the simulator samples joint
Born outcomes for $D,K_x,K_y,C$. We withhold $C$ from the loss.

\begin{table}[!htb]
\centering
\caption{Squared overlap with the $\chi=256$ reference, averaged over
two input records per coupling. Parentheses give one standard error
from independent numerical overlap estimates (32768 validation draws
per circuit). The constant-angle control uses the combined-readout
training targets and prepares the same state for both records.}
\label{tab:hubbard_preparation}
\begin{tabular}{lcc}
\toprule
Input readout & $U/t=4.5$ & $U/t=5$\\
\midrule
Uniform local Pauli & $0.1090(26)$ & $0.0882(21)$\\
Grouped Pauli & $0.2787(34)$ & $0.2078(30)$\\
Uniform matchgate & $0.2520(32)$ & $0.2242(32)$\\
Occupation and matchgate & $0.2774(33)$ & $0.2060(30)$\\
Constant angle & $0.2857(52)$ & $0.2207(46)$\\
\bottomrule
\end{tabular}
\end{table}

For uniform Pauli inputs, omitting the noisy vertical hopping $K_y$
and fitting $D,K_x$ alone gives mean fidelities of $0.259$ and $0.206$
at the two couplings. The range of moments accessible to the circuit
imposes a separate constraint. Over a full period, $D$ reaches a minimum
of $0.1180$ and $C$ a maximum of $0.2584$. At $U/t=4.5$ the reference
lies outside both ranges, with $D=0.0728$ and $C=0.4173$.

\section{Shadow tomography and circuit readout}
\label{sec:full_benchmarks}

\SMindex{cluster_ising_results,xxz_results,xxz_readout_protocols}{shadow_controls,xxz_shadow_budget}
\subsection{Measuring one Pauli string or a list of observables}
\label{sec:shadow_controls}

A classical shadow lets us choose a Pauli string after recording the
data. A preparation circuit also lets us choose the measurement
basis at that point. Aligning the axes with the chosen string makes
every new shot informative, at the cost of preparing a fresh state
for each shot. Figure~3(a) of the Letter fixes the input record
and varies this extra readout budget. Panels (b,c) count both
input and output copies at fixed total cost per query.

For independent uniform local Pauli bases, a shot on site $i$
with axis $b_{mi}$ and sign $\xi_{mi}=(-1)^{s_{mi}}$ gives the
snapshot $\widehat\rho_{mi}=(I+3\xi_{mi}\sigma_{b_{mi}})/2$.
The classical shadow (CS) averages tensor products of these
snapshots over shots~\cite{Huang2020Shadows,Elben2023Toolbox}.
Only a fraction $3^{-w}$ of the shots match a given string $O$
of weight $w$ on average. In the notation of
Eq.~(\ref{eq:sm_measurement_estimate}),
\begin{equation}
 \widehat o_{\rm CS}=\frac{3^w}{M}
 \sum_{m=1}^M I_O(m)\prod_{i\in{\rm supp}(O)}\xi_{mi},
 \quad
 \Pr(n_O=0)=(1-3^{-w})^M,\quad
 \operatorname{Var}(\widehat o_{\rm CS}\mid\rho)=
 \frac{3^w-\langle O\rangle_\rho^2}{M}.
 \label{eq:sm_shadow_direct}
\end{equation}
Dividing by the observed match count as in training gives expectation
$[1-\Pr(n_O=0)]\langle O\rangle_\rho$ because we assign zero to a
string with no matches. For $M=4096$ and $w=8$, the predicted fraction
of such strings is $53.56\%$, close to the observed $53.75\%$.
Both this normalization and clipping the CS estimate to $[-1,1]$
reduce the mean absolute error (MAE) at weight eight. Both can
introduce a bias that depends on the signal.

\begin{table}[!htb]
\centering
\caption{\textbf{Resolving cluster-Ising correlations.}
Mean absolute errors from the same $M=4096$ input shots.
Match divides by the observed number of matching bases.
Zero predicts zero for every input, so its error equals the mean
absolute signal. Exact evaluates the prepared wavefunction numerically.
The last two columns use $R$ additional copies per string measured
in matching bases. We average over 819 test states, five fits and
five finite readout trials per fit within each size, then equally
over the four sizes. The first row includes all nonadjacent $XX,YY,ZZ$
pairs. The remaining rows include every translation of $ZX^{w-2}Z$.}
\label{tab:shadow_controls}
\renewcommand{\arraystretch}{1.29}
\begin{tabular}{crrrrrrr}
\toprule
 & \multicolumn{3}{c}{Classical shadow} & & \multicolumn{3}{c}{Learned preparation}\\
\cmidrule(lr){2-4}\cmidrule(lr){6-8}
$w$ & Raw & Clipped & Match & Zero & Exact & $R=128$ & $R=4096$\\
\midrule
2 & .03704 & .03661 & .03290 & .23777 & .01183 & .06439 & .01778\\
4 & .11190 & .11190 & .11327 & .00060 & .00787 & .07108 & .01535\\
5 & .19418 & .19417 & .20025 & .05557 & .00944 & .07135 & .01611\\
6 & .32926 & .32586 & .36603 & .00057 & .00630 & .07101 & .01468\\
7 & .54534 & .48502 & .56032 & .03442 & .01523 & .07261 & .02072\\
8 & .75756 & .40753 & .39573 & .00043 & .00316 & .07062 & .01332\\
\bottomrule
\end{tabular}
\end{table}

Sublattice parity determines which strings carry a signal.
For even $w$, the two $Z$ operators in $ZX^{w-2}Z$ lie on opposite
sublattices. Each sublattice parity anticommutes with the string,
so its expectation vanishes in a parity eigenstate.
At $w=4,6,8$ the mean absolute signal is below $0.00061$.
For odd $w$ the two signs cancel. With $R=4096$, targeted readout
reduces MAE relative to predicting zero by $71\%$ at weight five
and $40\%$ at weight seven (Table~\ref{tab:shadow_controls}).
At weight seven, 4096 random shots give fewer than two matches
on average. At this weight, targeted readout with $R=4096$ improves
on both the classical shadow and zero at every size. With $R=128$
the zero predictor has lower MAE than targeted readout.

For source and circuit expectations $p$ and $q$, the targeted MSE is
$\mathbb E_{\mathcal D}[(q-p)^2+(1-q^2)/R]$.
The preparation bias obeys $|q-p|\le2\sqrt{1-F}$, while the readout
variance is at most $1/R$, independent of weight. Using all $B=M+R$
copies for a classical shadow of the source gives MSE $(3^w-p^2)/B$.
At $M=R$, targeted readout therefore gains precision whenever
$B\,\mathbb E_{\mathcal D}[(q-p)^2]<3^w-p^2-2$.
At this split, randomizing the output bases again costs at least
$(3^w-1)/R>3^w/B$ in sampling variance alone for $w\ge1$.

\begin{figure}[H]
\centering
\includegraphics[width=\linewidth]{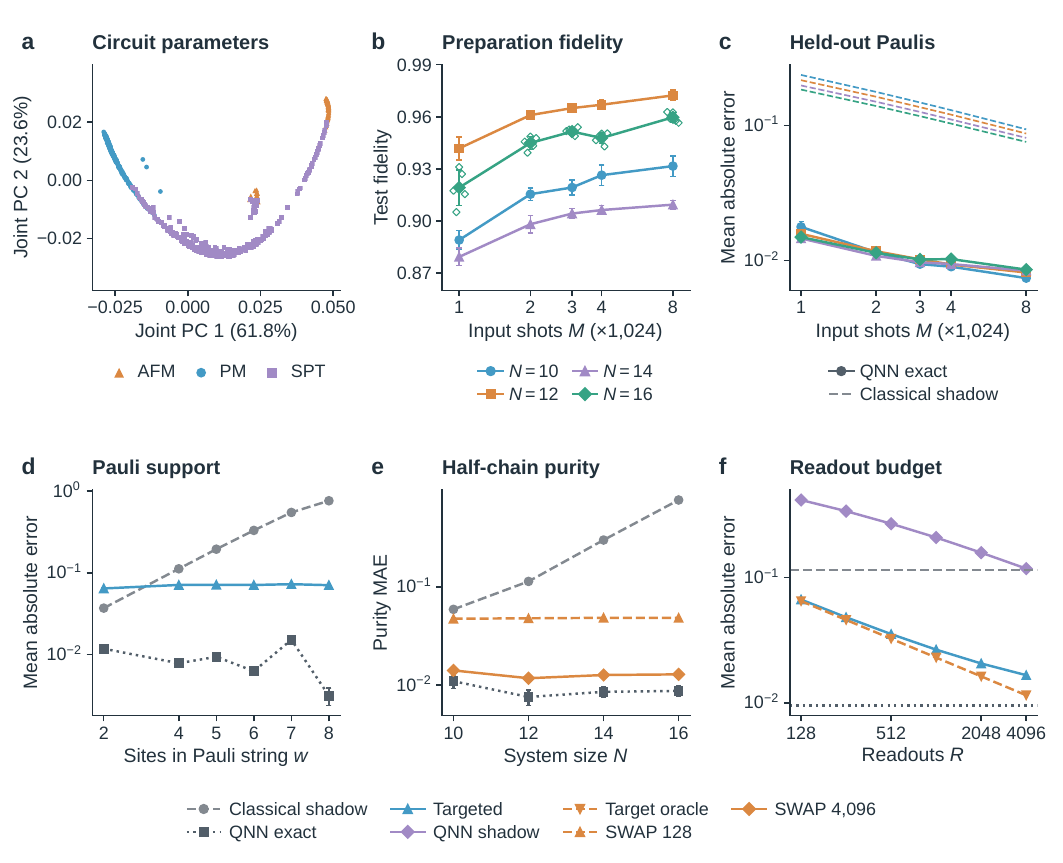}
\caption{\textbf{Cluster-Ising preparation and readout of unmeasured observables.}
Each point uses five models on the same 819 test states.
At $N=16$ and $M=1024,3072$, panels (b,c) use the fit with lower
validation loss in each of five prespecified pairs (ten fits per setting).
All other settings use the original five starts.
\textbf{(a)} Joint circular PCA of the five
$N=12$ circuits, with one point per test state, colored by phase.
\textbf{(b)} Mean test fidelity. Open diamonds show
individual $N=16$ runs. \textbf{(c)} Mean absolute errors of Pauli observables
from the classical shadow of the source and the prepared wavefunction (QNN exact).
Error bars in (b,c) give the sample standard deviation across the five models.
\textbf{(d)} Error by Pauli weight, with the mean and standard deviation
across sizes. Targeted readout uses 128 learned copies per query.
\textbf{(e)} Half-chain purity error from the shadow, wavefunction and two-copy
SWAP readout ($R$ repetitions). Circuit error bars give the sample standard
deviation over seeds. \textbf{(f)} Readout error versus $R$,
averaged over sizes. The target oracle measures fresh copies of the source.
In (b,c), each unit on the horizontal axis represents 1024 shots.
All panels use depth $11$, and (a,d--f) use $M=4096$.}
\label{fig:cluster_ising_results}
\end{figure}

In Fig.~\ref{fig:cluster_ising_results} the cluster-Ising list includes
$3(N-1)(N-2)/2$ pairs, the five translated string families and 64
further Pauli strings, giving 197, 264, 343 and 434 queries.
At $M=4096$, the numerical circuit MAE ranges from $0.0090$ to
$0.0103$ across sizes, versus $0.103$ to $0.129$ for the input
shadow. Targeted measurements give mean MAE $0.0667$ at $R=128$
and $0.0166$ at $R=4096$. For all 434 queries at $N=16$, the latter
requires $434\times4096$ additional copies. A single classical shadow
of 4096 outputs shared across the list gives MAE $0.10625$, close to
$0.10289$ for the input shadow.

In both chains we simulate the marginal count distribution of each
observable in a classical shadow of the prepared state. This gives
the correct expected MAE for the list. Its joint uncertainty also
depends on covariances between observables measured on the same shots,
which the marginal simulations omit.

\begin{figure}[H]
\centering
\includegraphics[width=\linewidth]{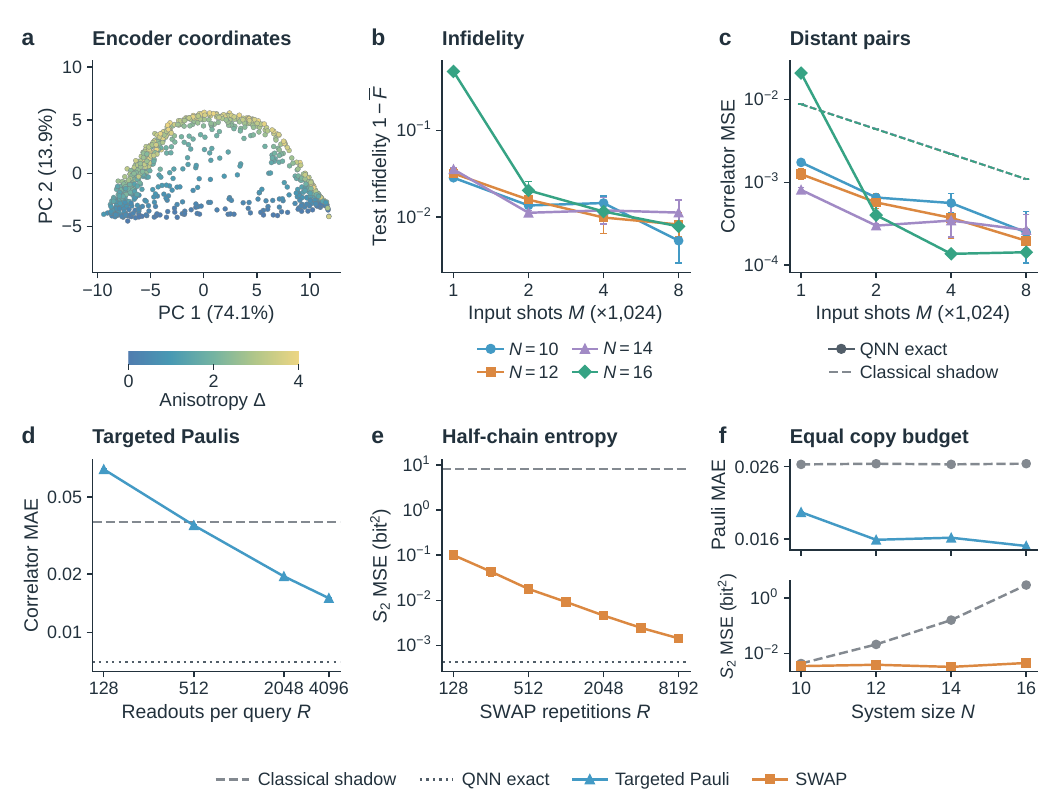}
\caption{\textbf{Ground-state correlations of the alternating XXZ chain.}
Depth-nine models trained with Eq.~(1) alone. \textbf{(a)} Encoder PCA
at $N=16$, $M=4096$. \textbf{(b,c)} Infidelity and nonadjacent pair MSE
with pointwise 95\% paired bootstrap intervals over 819 test states at
fixed checkpoint and record. Each unit on the horizontal axis represents 1024 shots. \textbf{(d,e)} Targeted Pauli and entropy
readout of model (a), using $R$ and $2R$ learned copies, respectively.
\textbf{(f)} One query at equal budget (Table~\ref{tab:xxz_shadow_budget}).
Bars in (d--f) give sample standard deviations across three Pauli or five
SWAP trials. Budgets exclude training and gates.}
\label{fig:xxz_results}
\end{figure}

The XXZ comparison in Fig.~\ref{fig:xxz_results} uses the loss of
Eq.~(1) in the Letter. At $N=16$ and $M=4096$, the first two principal
components account for $88.0\%$ of the variance of the code.
The simulated state gives MSE $1.37\times10^{-4}$ over 315 nonadjacent
pair correlators, compared with $2.18\times10^{-3}$ for the input
shadow. Its half-chain entropy has MSE $4.29\times10^{-4}\,\mathrm{bits}^2$.
These errors measure the contribution from preparation before sampling
the output.

Counting 8192 copies per query, targeted pair measurements and
two-copy SWAP tests reduce the pair MAE and half-chain entropy MSE,
respectively, at all four sizes (Table~\ref{tab:xxz_shadow_budget}).
For example, each of the 315 nonadjacent $XX$, $YY$ and $ZZ$
correlators at $N=16$ has its own 4096-shot readout.

\begin{table}[H]
\centering
\caption{\textbf{XXZ at 8192 copies per query.}
The classical shadow uses 8192 source copies. For each model selected
by validation loss we use 4096 input shots and either 4096 targeted
measurements or 2048 SWAP pairs. Count gives the number of raw CS
purities outside $[2^{-N/2},1]$ among 819 test states. We report raw
SWAP purity and clip both purity estimators before taking the logarithm.}
\label{tab:xxz_shadow_budget}
\begin{tabular}{crrcrrcrrrcrr}
\toprule
& & &&\multicolumn{2}{c}{Pair MAE}&&
\multicolumn{3}{c}{Purity MAE}&&\multicolumn{2}{c}{$S_2$ MSE ($\mathrm{bits}^2$)}\\
\cmidrule(lr){5-6}\cmidrule(lr){8-10}\cmidrule(lr){12-13}
$N$ & Seed & Count && CS & Targeted && CS & CS clipped & SWAP && CS & SWAP\\
\midrule
10 & 23 &   0 && .02629 & .01969 && .01818 & .01818 & .01590 && .00439 & .00354\\
12 & 29 &  90 && .02639 & .01587 && .04450 & .04029 & .01223 && .02143 & .00395\\
14 & 23 &   0 && .02630 & .01616 && .09631 & .09631 & .01566 && .16201 & .00331\\
16 & 23 & 245 && .02639 & .01502 && .23851 & .17902 & .01247 && 2.97963 & .00459\\
\bottomrule
\end{tabular}
\end{table}

\begin{figure}[H]
\centering
\includegraphics[width=\linewidth]{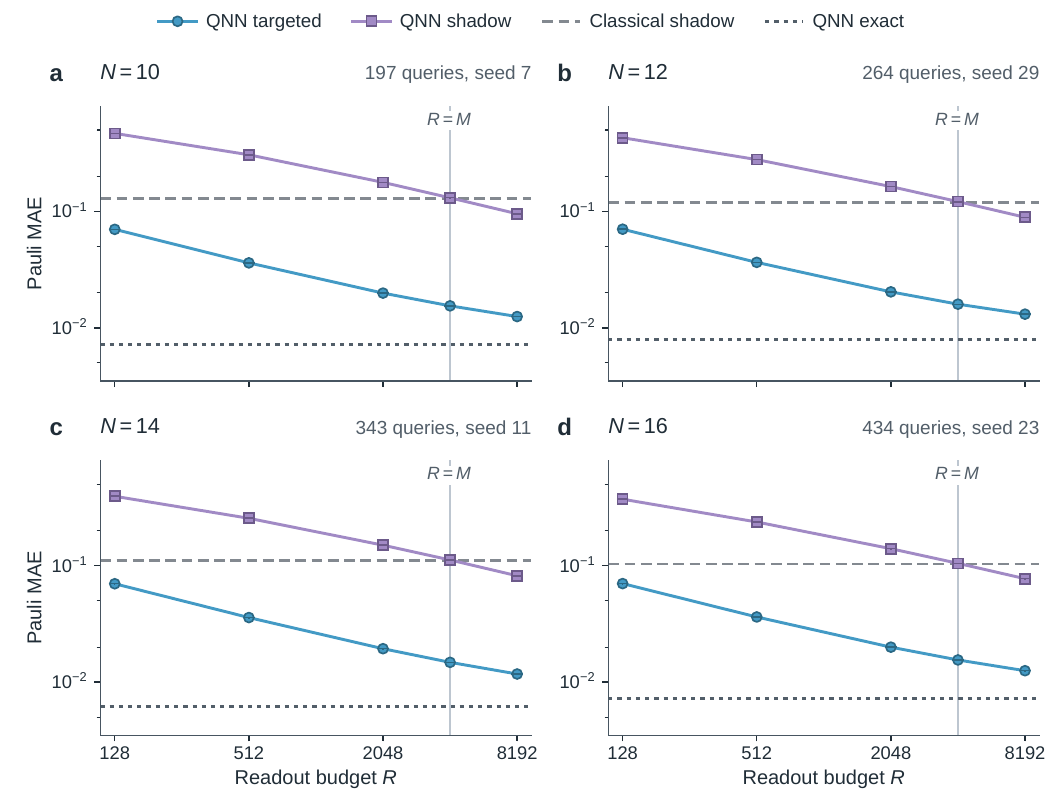}
\caption{\textbf{The cost of sharing a readout across XXZ observables.}
The validation-selected depth-nine circuits use the auxiliary bond
loss. We average MAE over 819 states and $P=197,264,343,434$ queries
at $N=10,12,14,16$ and $M=4096$. The list extends beyond the pairs
in Fig.~\ref{fig:xxz_results}. Targeted readout uses $R$ fresh copies
per string, $PR$ in all. QNN shadow shares $R$ output copies across
the list. Classical shadow uses the input record. QNN exact gives
the numerical circuit expectations. Curves and bars show the mean
and sample standard deviation over three simulation seeds, with
single-query marginals for the QNN shadow.}
\label{fig:xxz_readout_protocols}
\end{figure}

A separate XXZ comparison uses the auxiliary bond loss and the full
list of Pauli queries (Fig.~\ref{fig:xxz_readout_protocols}). At
$R=M=4096$, targeted measurements lower the mean error at every size.
A single classical shadow of the output shared across the list has
slightly higher MAE than the input shadow at every size, $0.10490$
versus $0.10350$ for the 434 queries at $N=16$.

\SMindex{xxz_prediction_comparison,xxz_purity_diagnostics}{}
\subsection{Purity and second R\'enyi entropy at fixed copy number}
\label{sec:xxz_queries}

Purity $P_A=\operatorname{Tr}(\rho_A^2)$ is quadratic in the reduced
state. A classical shadow estimates it by pairing distinct shots.
The circuit can supply two independent copies of the prepared state
for a SWAP measurement on $A$. Write
$\widehat\rho_{m,A}=\bigotimes_{i\in A}\widehat\rho_{mi}$ for a
subsystem snapshot and $n_0$ for the number of symmetric outcomes
in $R$ SWAP trials. We use
\begin{equation}
 \widehat P_A^{\rm CS}=\frac{\sum_{m\ne n}
 \operatorname{Tr}(\widehat\rho_{m,A}\widehat\rho_{n,A})}{M(M-1)},
 \qquad
 \widehat P_A^{\rm SWAP}=2n_0/R-1,\qquad
 \widehat S_2=-\log_2\!\left[\min(1,\max(2^{-|A|},\widehat P_A))\right].
 \label{eq:sm_shadow_purity}
\end{equation}
For a pair of snapshots the local trace factor is $1/2$ if the axes
differ. On a common axis it is $5$ for equal signs and $-4$ for
opposite signs. The estimator averages products of these factors over
the subsystem. Large signed products must cancel, and pairs that
share a shot are correlated. Each SWAP outcome is bounded by one
in magnitude. For the reduced state $\widehat\rho_A$ of the
preparation, $n_0$ is binomial with parameters $R$ and
$(1+\operatorname{Tr}\widehat\rho_A^2)/2$. The variance of the
purity estimate is thus at most $1/R$ for any subsystem size.
Each trial costs two fresh copies.

For the left half of the 16-spin cluster-Ising chain, $62.15\%$
of the raw shadow estimates lie outside $[2^{-8},1]$. Clipping
reduces the purity MAE from $0.76508$ to $0.35704$.
The raw SWAP MAE is $0.01288$ in Fig.~\ref{fig:cluster_ising_results}(e).
Here 4096 repetitions require 8192 output copies in addition to the
4096 source measurements. The equal-budget XXZ comparison in
Table~\ref{tab:xxz_shadow_budget} uses half as many SWAP trials.

\begin{figure}[H]
\centering
\includegraphics[width=\linewidth]{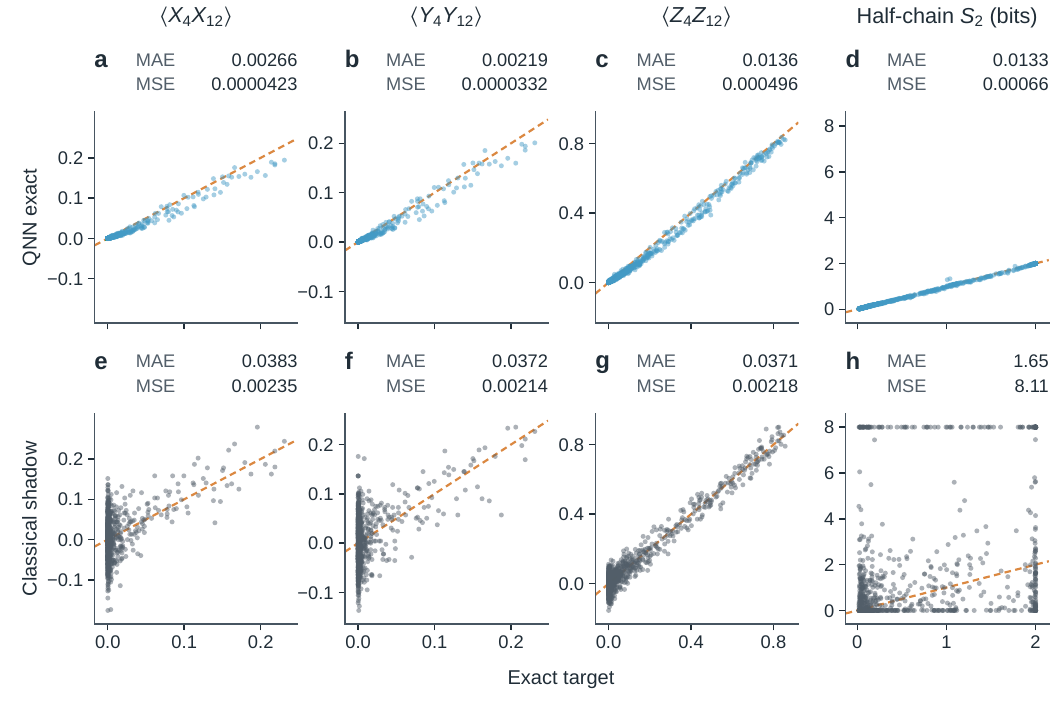}
\caption{\textbf{XXZ linear and nonlinear predictions for one fixed model.}
For the $N=16$, $M=4096$, depth-$9$ physical-loss model (seed $23$),
we plot all $819$ numerical circuit estimates (top) and classical shadow
estimates (bottom) against exact values. The geometry fixes the pair
$i=4$, $j=12$ (zero-based) for $XX$, $YY$ and $ZZ$. The final column
gives the half-chain entropy $S_2$. Vertical pairs share axis limits.
Dashed lines mark equality and annotations give MAE and MSE.
Circuit expectations exclude finite readout noise.}
\label{fig:xxz_prediction_comparison}
\end{figure}

The two halves of a pure XXZ state have the same purity. We average
their classical shadow estimates before clipping. For the 16-spin
records in Fig.~\ref{fig:xxz_prediction_comparison}, the same
$M=4096$ shots estimate both the linear pair correlators and $S_2$.
The mean of the two raw purities lies outside $[2^{-8},1]$ in
$400/819$ cases ($121$ below and $279$ above). Clipping produces
the two horizontal rows of points in panel (h). Both clipping and
the logarithm can bias $S_2$ even for an unbiased purity estimate.

With 8192 source copies the count at $N=16$ falls to 245
(Table~\ref{tab:xxz_shadow_budget}). The pair MAE changes little
with size. The entropy MSE grows from $0.02143$ at $N=12$ to
$0.16201$ at $N=14$, where all 819 raw purities lie in the physical
interval. Even without clipping, the logarithm amplifies purity
errors at small $P$ because $|dS_2/dP|=1/(P\ln2)$.

\begin{figure}[H]
\centering
\includegraphics[width=\linewidth]{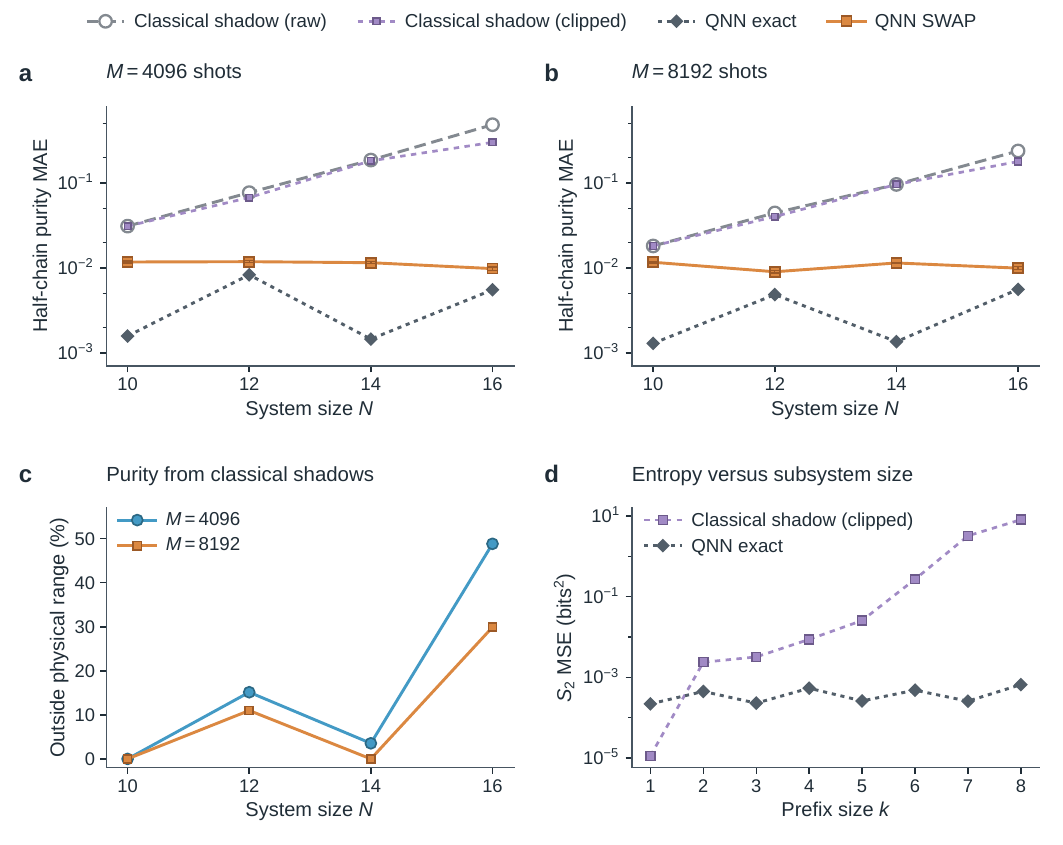}
\caption{\textbf{XXZ purity and subsystem-size diagnostics.} The circuits use the auxiliary bond loss.
\textbf{(a,b)} Half-chain purity MAE versus $N$ at $M=4096$ and $8192$,
respectively, for raw and clipped classical shadow estimates, QNN exact,
and SWAP readout with $R=4096$ repetitions. We average the classical
shadow purity estimates for the two halves before clipping. The
physical interval is $[2^{-N/2},1]$. SWAP purity uses the raw estimator
$2n_0/R-1$. Bars show the sample standard deviation across five readout
simulation seeds. \textbf{(c)} Fraction of raw classical shadow purity estimates
outside the physical interval. \textbf{(d)} Entropy MSE versus prefix
size $k$ for the $N=16$, $M=4096$, seed-$23$ model. We compare the
exact circuit entropy with the classical shadow estimate. For $k<8$ we
use the left prefix. At $k=8$ we average over both halves as above.
We clip the estimated purity to $[2^{-k},1]$ before taking $-\log_2$.
In (a,b), SWAP adds $2R$ copies of the prepared state to the $M$
source copies for each query.}
\label{fig:xxz_purity_diagnostics}
\end{figure}

\SMindex{input_noise_sensitivity}{}
\subsection{How readout errors in the source record affect preparation}
\label{sec:input_noise_sensitivity}

An error in a recorded spin can change both the apparent correlation
and the angles inferred from the record. We test these effects by
flipping input bits with the network weights and measurement axes
fixed. We simulate the circuit with ideal gates in double precision
and evaluate its observables exactly against the clean targets.
The two estimators receive the same corrupted record without
readout correction.

Each input contains $M=4096$ shots. For $N=12,16$, minimum clean
validation loss among five starts selects seeds $11,10007$ in
cluster-Ising (depth 11) and $29,23$ in XXZ (depth 9 with the auxiliary
bond loss), respectively. We keep the same 128 randomly selected test
states out of 819 across the scan (seed $20261006$).

\begin{figure}[H]
\begin{minipage}[c]{.492\linewidth}
  \centering
  \includegraphics[width=\linewidth]{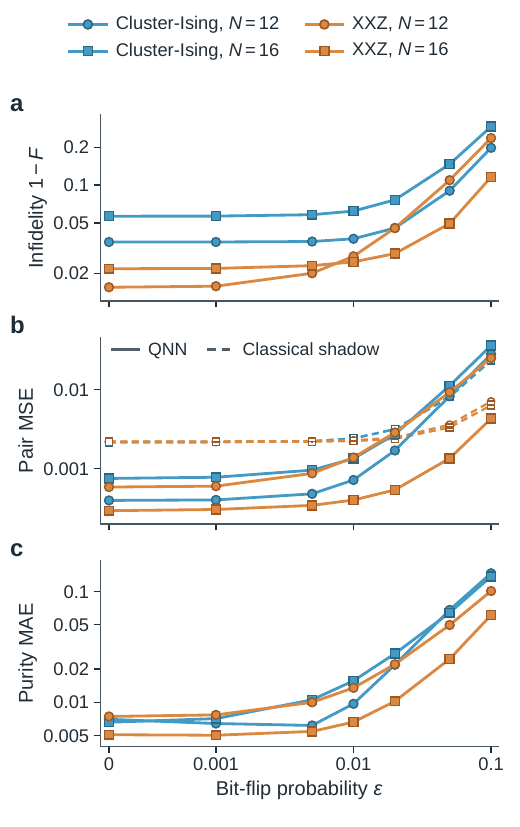}
\end{minipage}\hfill
\begin{minipage}[c]{.49\linewidth}
\raggedright\setlength{\parindent}{1em}

At site $j$ in shot $m$, an independent bit flip with probability
$\epsilon$ changes the outcome to
\begin{equation}
 s_{mj}^{(\epsilon)}=s_{mj}\mathbin{\oplus}e_{mj},
 \qquad e_{mj}\sim\mathrm{Bernoulli}(\epsilon),
\end{equation}
with $\oplus$ denoting addition modulo two. We use
\[
\epsilon\in\{0,0.001,0.005,0.01,0.02,0.05,0.1\}.
\]
Each flip reverses the measured sign. Conditional on the
original record $\mathcal D$, the mean sign acquires a factor
$1-2\epsilon$ at each site. For a Pauli string of weight $w$,
independence gives
\begin{equation}
 \mathbb{E}_{e}\!\left[
 \widehat{o}_{\mathrm{CS}}^{(\epsilon)}\mid\mathcal D\right]
 =(1-2\epsilon)^w\widehat{o}_{\mathrm{CS}}^{(0)},
\end{equation}
so the two-point signal is attenuated by $(1-2\epsilon)^2$.
Increasing the number of shots reduces sampling fluctuations
while leaving this attenuation intact.

For each nonzero $\epsilon$ we use five independent seeds
($31,37,41,43,47$). Within a seed the same uniform random
numbers determine the flips at all error rates. We average
over test states for each seed, then over seeds. We evaluate
the clean case once. The classical shadow comparison uses
the linear observables in panel (b).

\end{minipage}

\caption{\textbf{Bit flips in the source record.}
\textbf{(a)} Mean infidelity of the prepared state relative to the clean
target. \textbf{(b)} Mean squared error over test states and all $XX$,
$YY$ and $ZZ$ pairs with $j-i>1$. Solid curves give circuit predictions,
dashed curves classical shadow estimates from the same records.
\textbf{(c)} Mean absolute error of the half-chain purity.
Bars give the sample standard deviation of the five means over states
at fixed checkpoint and can be smaller than the markers.
The horizontal scale is linear near zero and logarithmic above
$\epsilon=10^{-3}$. All vertical scales are logarithmic.}
\label{fig:input_noise_sensitivity}

\end{figure}

At $\epsilon=0.01$ all four models retain
mean fidelity above $0.937$ and give smaller pair MSE than classical
shadows of the same records (Fig.~\ref{fig:input_noise_sensitivity}).
At higher rates the ordering depends on the fitted model.
In cluster-Ising the pair errors are comparable at $N=12$ for
$\epsilon=0.05$. Classical shadows give smaller errors at $N=16$
at that rate and at both sizes for $\epsilon=0.1$.

In XXZ the effect also depends on the observable.
At $N=12$ and $\epsilon=0.02$ the circuit and classical shadow give
pair MSEs of $2.85\times10^{-3}$ and $2.45\times10^{-3}$, respectively.
At $N=16$ the circuit retains the smaller error at $\epsilon=0.05$
($1.34\times10^{-3}$ versus $3.31\times10^{-3}$) and $\epsilon=0.1$
($4.28\times10^{-3}$ versus $6.29\times10^{-3}$).
Over the latter scan from zero to $0.1$, mean fidelity changes
from $0.9783$ to $0.8840$ and half-chain purity MAE from $0.00510$
to $0.0610$. The pair advantage persists even as the error in
purity grows. Both XXZ models use the auxiliary bond loss, so
the scan leaves its effect on noise tolerance unresolved.

\section{Quenches and state comparisons}

\SMindex{paired_quench}{}
\subsection{Spin correlations after a quench}
\label{sec:common_quench}\label{sec:xxz_bond_exchange}

An equilibrium record fixes the preparation angles before we choose
the quench. In Fig.~3(d--f) of the Letter a common final Hamiltonian
$H_f$ for each model isolates the effect of the initial state on the
response. For each chain at $N=10$ we measure the change
$\langle O\rangle_t-\langle O\rangle_0$ at 40 positive times
$\tau=J_0 t/\hbar=j/40$ for $j=1,\ldots,40$.

In cluster-Ising we switch off the $XX$ coupling, set the transverse
field to unity and follow the mean cluster stabilizer,
\begin{equation}
 H_f/J_0=-\sum_{j=1}^{N-2} Z_jX_{j+1}Z_{j+2}-\sum_{j=1}^N X_j,
 \qquad O_C=\frac{1}{N-2}\sum_{j=1}^{N-2} Z_jX_{j+1}Z_{j+2}.
\end{equation}
Two alternating $X,Z$ settings measure terms centered on odd and even
sites, respectively. In XXZ we switch to uniform exchange and follow
the remaining difference between odd and even bonds,
\begin{equation}
 H_f/J_0=\sum_{j=1}^{N-1}\bm\sigma_j\cdot\bm\sigma_{j+1},\qquad
 O_D=\frac{1}{5}\sum_{j\ {\rm odd}} P_j-\frac{1}{4}\sum_{j\ {\rm even}}P_j,
 \qquad P_j=\frac{1-\bm\sigma_j\cdot\bm\sigma_{j+1}}{4}.
\end{equation}
Here $\langle P_j\rangle$ is the fidelity of spins $(j,j+1)$ with the
Bell state $|\Psi^-\rangle$. Thus $D_s(t)=\langle O_D\rangle_t$ subtracts
the mean fidelity on four even bonds from that on five odd bonds.
The identity terms cancel, and measuring every spin along the same
axis ($X$, $Y$ or $Z$) gives all bonds for that component.

\begin{figure}[!htb]
\centering
\includegraphics[width=\linewidth]{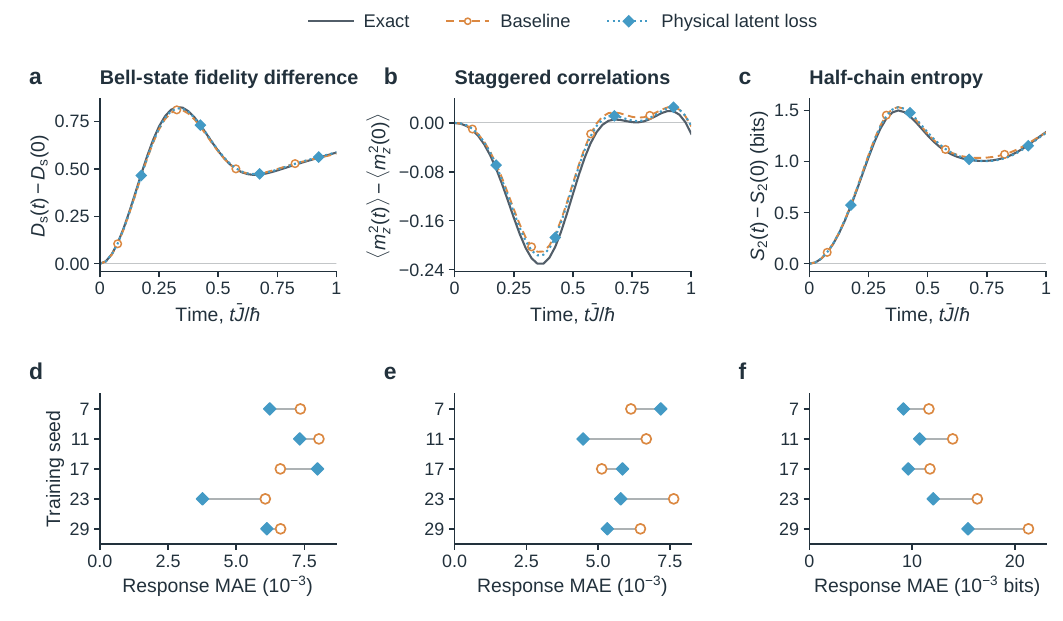}
\caption{\textbf{XXZ response to exchanging the odd and even couplings.}
\textbf{(a)--(c)} The first of eight fixed $N=10$ inputs
($J/J'=0.472$, $\Delta=1.587$), shown for training seed $7$.
Panels show changes in the odd--even difference in Bell-state fidelity $D_s$
(a), the squared staggered magnetization $\langle m_z^2\rangle$ with
$m_z=N^{-1}\sum_j(-1)^jZ_j$ (b), and the half-chain entropy $S_2$ (c).
\textbf{(d)--(f)} Each segment links the mean absolute errors for one
seed with and without the physical latent loss. We average over 40
positive times and eight inputs ($\Delta>1$). The learned preparations
have depth $9$ and use $8192$ input shots. Time evolution and readout are ideal.}
\label{fig:paired_quench}
\end{figure}

For each chain we draw 32 of the 819 sorted test indices uniformly
without replacement (NumPy default generator, seed 20261212) and keep
all five training seeds. Figure~\ref{fig:quench_full}(a,b) shows the
first draws, $(h_1,h_2)=(1.270,0.265)$ and $(J/J',\Delta)=(1.748,3.175)$.
The XXZ sample includes $J=\Delta=0$ and is disjoint from the eight
inputs of Fig.~\ref{fig:paired_quench}. For the ladder we use the
pulses, final Hamiltonian and eight positive times of
Sec.~\ref{sec:ladder_pulse} to measure $Q_s/4$ and $Q_c/4$.
Each circuit curve in Fig.~\ref{fig:quench_full}(c)
averages two records and all 25 fits at the first confirmation point,
$(u,r)=(1,0.48)$.

For a degenerate ground space the response can depend on which vector
produced the record. Across 32 cluster-Ising points and five seeds the
learned states have mean weight $0.9886$ within $10^{-7}$ of the ground
energy and mean fidelity $0.9285$ with the source vector. We retain its
complex amplitudes for all three ground doublets. In XXZ we use the archived
angles and project each source vector onto its ground eigenspace at
zero magnetization before normalizing. The squared overlaps change
by less than $2.1\times10^{-9}$.

Both chains use Eq.~(1) of the Letter alone, at depth 11 for
cluster-Ising and 9 for XXZ. The classical shadow uses all 8192 shots
of a record and the encoder takes the first 4096. Static Pauli estimates
verify the shot assignment and site order. Recomputing the cluster-Ising
angles on a CPU and applying the gates in double precision reproduces
the archived fidelities to within $7.52\times10^{-4}$ and the 197
static Pauli estimates to within $2.59\times10^{-3}$.

\paragraph{Reversing the XXZ bond pattern.}

To test whether encoding odd and even bond averages helps predict
dynamics, we exchange the two couplings of each initial Hamiltonian
and evolve the exact and learned states under this input-dependent $H_f$.
We pair fits with and without the auxiliary loss on eight $N=10$ pilot
records fixed in advance ($\Delta>1$), using depth $9$, $M=8192$ and seeds
$7,11,17,23,29$ in both groups. With $\bar J=(J+J')/2$ and the Pauli
convention of the Letter, we evaluate each change $q(t)-q(0)$ at $41$
equally spaced times $0\leq t\bar J/\hbar\leq 1$. For each seed we average
the absolute error over $40$ positive times and then over the eight
inputs. Ideal evolution and readout isolate the preparation error.

The auxiliary bond loss reduces the mean absolute error in the change
of half-chain entropy from $0.01499$ to $0.01139$ bits
[Fig.~\ref{fig:paired_quench}]. Neither loss uses entropy labels.
The error decreases for all
five seeds after averaging over inputs and for five of eight inputs
after averaging over seeds. The errors in $D_s$ and the squared
staggered magnetization decrease from $0.00694$ to $0.00629$ and from
$0.00641$ to $0.00572$, respectively.

\SMindex{ladder_uf_scan,ladder_quench}{ladder_pulses}
\subsection{Correlated hopping from spin and charge transport}
\label{sec:ladder_pulse}\label{sec:ladder_quench}

Two pulses probe how one spin species affects the motion of the
other. On the four left sites $A$ of the half-filled $2\times4$
ladder, a charge pulse shifts both phases by $\phi=\pi/4$. A spin
pulse reverses the shift for down spins. For each $P_a=e^{i\phi Q_a}$
we use a fresh preparation, evolve under $\mathcal H_f=H_f/t_x$ for
$\tau=tt_x/\hbar$ and measure the imbalance $Q_a/4$ from occupations,
\begin{equation}
 Q_c=N_{A\uparrow}+N_{A\downarrow}-4,\qquad
 Q_s=N_{A\uparrow}-N_{A\downarrow},\qquad
 R_a(\tau)=\frac14\langle P_a^\dagger e^{i\mathcal H_f\tau}
 Q_a e^{-i\mathcal H_f\tau}P_a\rangle,\quad a=c,s .
 \label{eq:ladder_response}
\end{equation}
Here $N_{A\sigma}$ counts particles of spin $\sigma$ in $A$ and
$Q_s=2S_A^z$. The expectation is in the initial state. Left-right
reflection preserves each initial state up to a phase and reverses
$Q_a$, so $R_a(0)=0$ and the response is odd in $\phi$.
At $u_f=U_f/t_x=0$ the species propagate independently.
Reversing both the down-spin phase and its readout sign leaves its
contribution unchanged. Thus $R_s=R_c$ at all times, even for a
correlated initial state.

Interactions leave the initial slopes equal. Only the two leg bonds
$\mathcal C$ across the central cut contribute to $i[\mathcal H_f,Q_a]$.
Conjugating this current by the pulse and using reflection symmetry gives
\begin{equation}
 R'_s(0)=R'_c(0)=\frac{\sin\phi}{4}
       \sum_{b\in\mathcal C,\sigma}\langle K_{b\sigma}\rangle.
\end{equation}
In the second commutator the interaction multiplies a hopping
$c^\dagger_{i\sigma}c_{j\sigma}$ by the opposite-spin density difference
$n_{i\bar\sigma}-n_{j\bar\sigma}$. This density difference is unchanged
by either pulse. The third commutator can move the opposite spin
across the cut, introducing its phase. Each endpoint has just one
neighbor across the cut, so both spins hop on the same bond.
Writing $\operatorname{ad}_{\mathcal H}(O)=[\mathcal H,O]$,
the terms odd under reversal of the opposite-spin phase give
\begin{align}
 R_s(\tau)-R_c(\tau)&=c_3\tau^3+O(\tau^4),\\
 c_3&=\frac{i^3}{4\cdot3!}
 \left\langle P_s^\dagger\operatorname{ad}_{\mathcal H_f}^3(Q_s)P_s
 -P_c^\dagger\operatorname{ad}_{\mathcal H_f}^3(Q_c)P_c\right\rangle
 =\frac{u_f\sin(2\phi)}{6}\sum_{b\in\mathcal C}
 \langle K_{b\uparrow}K_{b\downarrow}\rangle .
 \label{eq:ladder_cubic}
\end{align}
At $\phi=\pi/4$ the slope of $c_3$ against $u_f$ measures four-fermion
correlations in the initial state. Training uses only the total hopping
along each direction and the on-site double occupancy. Neither bond
products nor time traces enter the fit.

For Fig.~3(f) of the Letter we set $u_f=4$, $r_f=t_{y,f}/t_x=0.68$.
Expanding the state after each pulse through third order reproduces
Eq.~\eqref{eq:ladder_cubic} to within $3.03\times10^{-14}$ for all 15
exact confirmation states and $2\times25\times15\times2=1500$
preparations. The coefficients of $R_s-R_c$ through second order are
below $5\times10^{-13}$ in magnitude, as is $c_3$ at $u_f=0$.

\begin{table}[!htb]
\centering
\caption{Pulse responses on the $2\times4$ confirmation grid with ideal
evolution and readout. The exact mean $c_3$ is $0.52728$. Errors are
mean absolute deviations from the exact result for each initial state.
We average response errors over eight times $\tau=0.25,0.50,\ldots,2$,
taking the difference $R_s-R_c$ before computing the error in the last
column. The uncertainty in the $c_3$ error is the sample standard
deviation of five training-set means.}
\label{tab:ladder_pulses}
\begin{tabular}{lccccc}
\toprule
Measurement & Mean $c_3$ & Error in $c_3$ & Error in $R_c$ & Error in $R_s$ & Error in $R_s-R_c$\\
\midrule
Local Pauli & 0.55239 & $0.06375\pm0.00521$ & 0.00880 & 0.01434 & 0.01525\\
Orbital & 0.56443 & $0.04062\pm0.00366$ & 0.00753 & 0.00715 & 0.00817\\
\bottomrule
\end{tabular}
\end{table}

With two reference states, switching from local Pauli to orbital
measurements for training inputs, targets and new records reduces the
mean absolute error per input by $36.3\%$ for $c_3$ and $46.4\%$ for
$R_s-R_c$. Both errors decrease in all 25 comparisons paired
by training set and seed. Both methods overestimate
the grid mean of $c_3$, with a larger bias for orbital measurements.

\paragraph{Nine quenches from one equilibrium record.}
For each of the three Rainbow equilibrium records [Fig.~2(g) of the
Letter], each of the 25 trained models sets ten angles once.
We fix them for both pulses at $u_f=0,1,\ldots,8$ and $r_f=0.68$,
simulating transport in the 4900-dimensional sector with four particles
of each spin.

\begin{figure}[!htb]
\centering
\includegraphics[width=\linewidth]{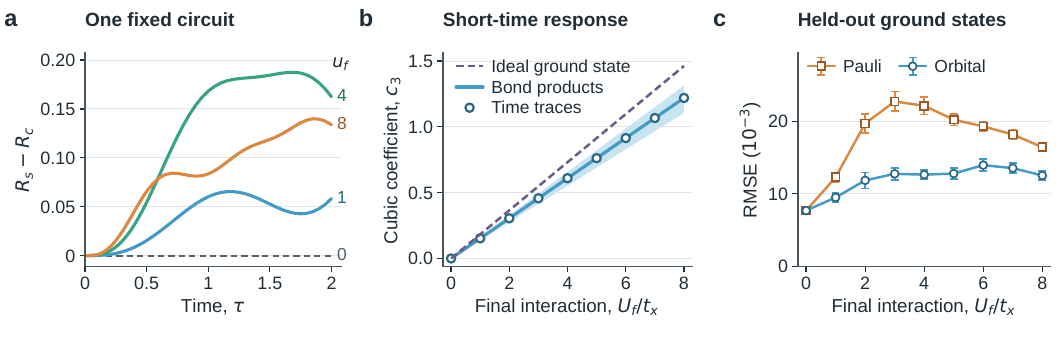}
\caption{\textbf{Spin and charge transport from a fixed preparation.}
\textbf{(a)} Simulated spin minus charge imbalance for the first
Rainbow record (0915-220726), first training set and seed 11.
Labels give $u_f$.
\textbf{(b)} Circles give the mean cubic coefficient fitted to the
noiseless traces. Shading spans the $3\times25$ preparations.
The solid line uses the initial bond products in
Eq.~\eqref{eq:ladder_cubic}. The dashed line uses the exact
ground state at $u=4$, $r=1$ as an ideal reference.
\textbf{(c)} Separate test on 15 held-out ground states with known
dynamics. The RMSE in $R_s-R_c$ includes preparation bias and sampling variance for
2048 copies per pulse. We pool eight times $\tau=0.25,0.50,\ldots,2$,
two input records per state and 25 fits. Bars show one sample
standard deviation across five training sets.}
\label{fig:ladder_uf_scan}
\end{figure}

Doubling $u_f$ from 4 to 8 doubles $c_3$ yet reduces $R_s-R_c$ at
$\tau=1$ [Fig.~\ref{fig:ladder_uf_scan}(a)]. A Chebyshev expansion gives 67
times through $\tau=2$. We fit all powers through ninth order to
$R_s-R_c$ at $\tau=0,0.005,\ldots,0.08$ and regress $c_3$ on $u_f$
with a free intercept. All 75 preparations give
$|R_s-R_c|<3\times10^{-15}$ throughout free evolution. Across all nine
quenches, the fitted $c_3$ agrees with the bond products of the same
prepared state to within $1.1\times10^{-7}$ [Eq.~\eqref{eq:ladder_cubic}].

The predicted mean slopes for the three runs are $0.15182$, $0.15264$
and $0.15279$. The archive contains neither bond products nor time
traces. For a known target at the same couplings we use the 16 simulated
orbital records in Fig.~\ref{fig:ladder_repeats}(g). The 400 preparations
give mean slope $0.18259$ with mean absolute error $0.00178$ relative
to the exact ground-state value $0.18280$.

At short times sampling noise masks the cubic signal. For the
preparation in panel (a) at $u_f=4$, the signal
grows from $0.00060$ at $\tau=0.1$ to $0.168$ at $\tau=1$. With 2048
copies per pulse its standard deviation is about $0.007$ at both
times. A direct measurement of both cut bonds in one orbital basis
resolves the slope [Eq.~\eqref{eq:ladder_orbital}].
For each spin we record $d_{b\sigma}=n_{b\sigma,+}-n_{b\sigma,-}$.
Averaging $\sum_{b\in\mathcal C}d_{b\uparrow}d_{b\downarrow}/6$
over 2048 copies of this preparation gives a predicted slope of
$0.1513$ with standard error $0.0030$.

On the confirmation grid [Fig.~\ref{fig:ladder_uf_scan}(c)], orbital
measurements lower the pooled RMSE by $23$--$44\%$ relative to local
Pauli measurements across $u_f=1,\ldots,8$. All 25 paired fits
favor orbital measurements at each nonzero interaction. At $u_f=0$
only readout variance remains.

\paragraph{Double occupancy after a hopping quench.}
On five rungs we test how circuit depth affects a local response.
We reduce the leg hopping to $0.45t_x$ at fixed $U$ and $t_y$ and
follow the change in double occupancy per site, $\Delta D(\tau)=D(\tau)-D(0)$.
We compare all 600 prepared trajectories with the exact change at
$\tau=0.1,0.2,\ldots,2$ in units of $\hbar/t_x$ using the prequench hopping.

\begin{figure}[!htb]
\centering
\includegraphics[width=\linewidth]{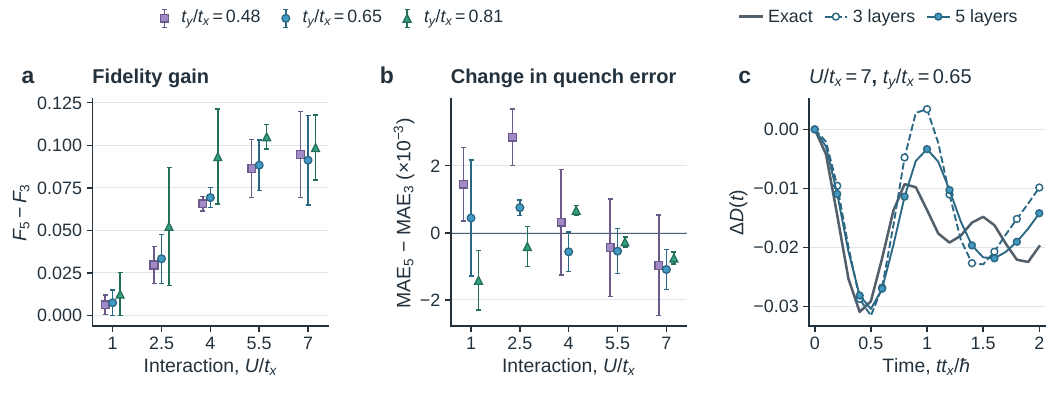}
\caption{\textbf{Depth dependence of the five-rung hopping quench.}
For orbital measurements, we subtract the three-layer result from
the five-layer result at each confirmation point.
\textbf{(a)} Change in fidelity. \textbf{(b)} Change in the mean
absolute error of $\Delta D$. Negative values favor five layers.
We average over two records at a point and show the mean
and sample standard deviation of the five paired seed differences.
\textbf{(c)} Exact and mean prepared-state trajectories at $u=7$,
$r=0.65$.}
\label{fig:ladder_quench}
\end{figure}

At fixed orbital inputs, five layers raise mean fidelity at all 15
points and reduce the error in $\Delta D$ at nine. Higher fidelity
tightens the bound on this error without fixing its value.
Averaged over $r$, the error falls from $0.00654$ to $0.00560$ at
$u=7$ and rises from $0.00338$ to $0.00444$ at $u=2.5$. These shifts
largely cancel in the grid average (Table~\ref{tab:ladder_five}).

\SMindex{quench_full,common_operator_weights}{common_quench}
\subsection{Operator spreading and the cost of a time trace}
\label{sec:response_budget}

One classical shadow supplies the whole time trace. With the circuit
we use the same angles to prepare a fresh state for each shot.
Of 8192 copies for one requested time, 4096 source measurements set the
angles and 2048 circuit preparations serve each endpoint ($0$ and
$t$) or each ladder pulse. We divide the shots evenly among spin
settings, assigning the two extra XXZ shots to $Z$ and $X$.
Continued access to the source allows 4096 copies per endpoint or pulse.

For ideal gates and evolution let $b$ be the difference between the
prepared and exact responses. Each of $n_{ag}$ shots in setting $g$
at endpoint or pulse $a$ contributes a value $Y_{ag}$ computed from
the full bit string. Independent groups give
\begin{equation}
 {\rm RMSE}^2=\overline{b^2+\sum_{a,g}
                 \frac{{\rm Var}(Y_{ag})}{n_{ag}}}.
 \label{eq:response_error}
\end{equation}
At fixed input records the Born probabilities give each variance,
including covariances among bonds measured together.
The bar weights initial points, records and fits equally. In
Table~\ref{tab:common_quench} we also average over positive times,
each with the full budget, before taking the square root.

\begin{figure}[!htb]
\centering
\includegraphics[width=\linewidth]{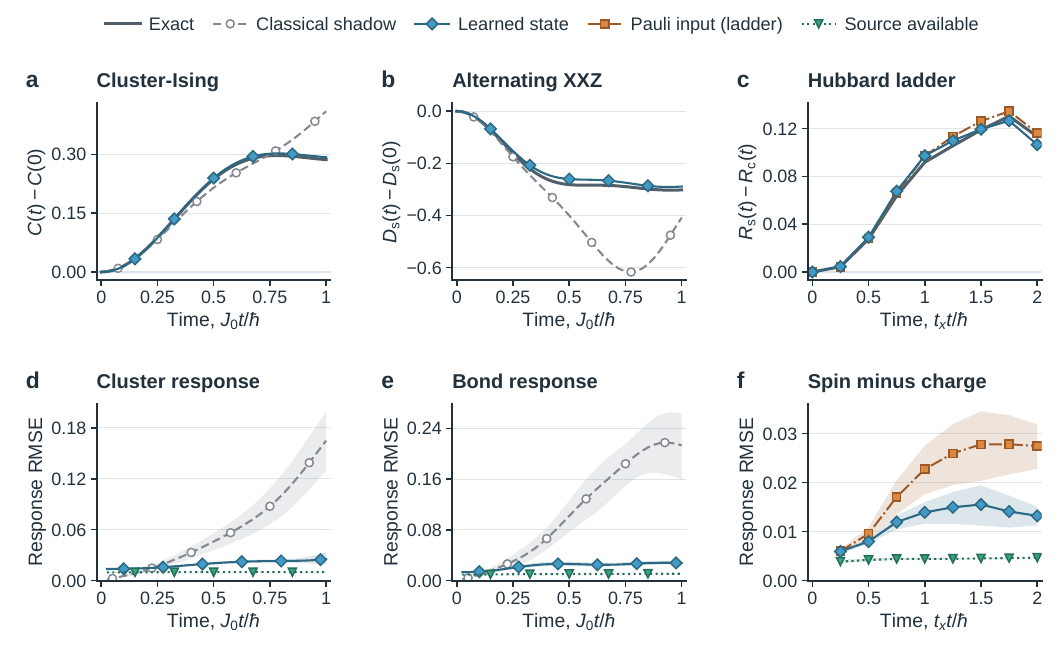}
\caption{\textbf{Quench signals and their errors at 8192 copies per time.}
\textbf{(a,d)} Change from $t=0$ in the mean $ZXZ$ correlator
$C(t)=\langle O_C\rangle_t$.
\textbf{(b,e)} Change from $t=0$ in $D_s(t)=\langle O_D\rangle_t$, the mean
fidelity with the Bell state $|\Psi^-\rangle$ on odd bonds minus that on even bonds.
\textbf{(c,f)} Difference $R_s(t)-R_c(t)$ between the spin imbalance
after the spin pulse and the charge imbalance after the charge pulse.
\textbf{(a)--(c)} Exact responses and mean circuit expectations over
fits and records for the first input of each model. Gray circles give
classical shadow estimates for the spin chains. Blue and orange curves
on the ladder use orbital and Pauli inputs, respectively.
\textbf{(d)--(f)} Root-mean-square error (RMSE) relative to the exact
response at each positive time [Fig.~3(d--f) of the Letter].
We include sampling variance before averaging squared errors over
32 inputs and five seeds per chain or 15 points, two records per point
and 25 fits per ladder readout. Shading gives pointwise $95\%$ bootstrap
intervals over initial conditions. Green curves assume continued
access to the source. Evolution is ideal.}
\label{fig:quench_full}
\end{figure}

\paragraph{How the initial correlations enter the signal.}
After evolution each measured term acts on two or three spins.
To use the initial record we instead propagate the observable
backwards, writing $O(t)=V_t^\dagger O V_t=\sum_P c_P(t)P$ with
$c_P(t)=2^{-N}\operatorname{Tr}[P O(t)]$ and $P\in\{I,X,Y,Z\}^{\otimes N}$.
If $w(P)$ counts nonidentity factors, the fraction of squared Hilbert--Schmidt
norm at weight $w$ and its mean are
\begin{equation}
 p_w(t)=\frac{\sum_{P:w(P)=w}|c_P(t)|^2}{\sum_P |c_P(t)|^2},
 \qquad \overline w(t)=\sum_w w p_w(t).
\end{equation}
The full expansions conserve this norm at all 41 times. By $\tau=1$,
strings above weight three carry $50.9\%$ of the squared norm of $O_C(t)$.
For $O_D(t)$, $96.5\%$ lies above weight two. Readout after evolution
still takes two and three settings, respectively.

With the measured Pauli operators $B_{mi}=\sigma_{b_{mi}}$ and signs
$\xi_{mi}=(-1)^{s_{mi}}$ of Sec.~\ref{sec:shadow_controls}, the classical
shadow gives
\begin{equation}
 \widehat{\Delta O}(t)=\operatorname{Tr}[\widehat\rho_{\rm CS}G(t)],
 \qquad \widehat\rho_{\rm CS}=\frac{1}{8192}\sum_m
 \bigotimes_{i=1}^N\frac{I+3\xi_{mi}B_{mi}}{2},
 \qquad G(t)=O(t)-O(0).
\end{equation}
At short times the two terms in $G(t)$ nearly cancel on each snapshot.
As $O(t)$ spreads, a weight-$w$ string contributes on a fraction $3^{-w}$
of shots on average, with a factor $3^w$ on each match. For the
maximally mixed state independent signs give single-shot variance
$\sum_{P\ne I}3^{w(P)}|c_P(t)-c_P(0)|^2$. Different strings can covary on
ground states, so Table~\ref{tab:common_quench} uses the recorded measurements.

\begin{table}[!htb]
\centering
\caption{Pooled RMSE at 8192 preparations per query for changes in the
cluster correlator and the odd--even difference in Bell-state fidelity
$D_s$, and for $R_s-R_c$ on the ladder. At fixed reference determinants
the ladder basis changes the precision of the hopping and double occupancy
estimates. Orbital measurements target selected moments and provide no
general inverse for an evolved operator. Dashes indicate untested combinations.}
\label{tab:common_quench}
\begin{tabular}{lccc}
\toprule
Protocol & Cluster-Ising & XXZ & Hubbard\\
\midrule
Classical shadow (CS) & 0.07524 & 0.13392 & ---\\
Time-symmetrized CS & 0.05666 & 0.11170 & ---\\
CS truncated at weight 2 & 0.32077 & 0.18541 & ---\\
CS truncated at weight 4 & 0.04271 & 0.12774 & ---\\
CS truncated at weight 6 & 0.03473 & 0.09323 & ---\\
CS truncated at weight 8 & 0.05382 & 0.10761 & ---\\
\midrule
Learned state, local Pauli input & 0.02007 & 0.02402 & 0.02212\\
Learned state, orbital input & --- & --- & 0.01263\\
XXZ with physical latent loss & --- & 0.02404 & ---\\
Original source available & 0.01004 & 0.01046 & 0.00442\\
\bottomrule
\end{tabular}
\end{table}

At the budget of Table~\ref{tab:common_quench} the circuit lowers MSE
averaged over seeds and times relative to the full classical shadow
on 27 of 32 cluster-Ising inputs and all 32 XXZ inputs.
With occupation sampling, orbital inputs lower RMSE relative to Pauli
inputs at all 15 ladder confirmation points. Table~\ref{tab:ladder_pulses}
gives absolute errors for ideal readout.

The bands in Fig.~\ref{fig:quench_full} span the pointwise $2.5$th and
$97.5$th percentiles of $10\,000$ bootstrap resamples of initial points.
Each resample keeps the same records, fits and full traces across methods.
The paired intervals for the reduction in pooled RMSE relative to the
classical shadow are $[0.0401,0.0701]$ for cluster-Ising and
$[0.0899,0.1284]$ for XXZ. On the fixed ladder grid the interval
relative to Pauli input is $[0.0066,0.0124]$.

Time symmetrization replaces $O(t)$ with $[O(t)+O(-t)]/2$, equivalent
here to taking the real part of the shadow. This preserves the signal
for real XXZ sources and can alter it for the three complex cluster-Ising
sources. Truncation removes strings above a weight cutoff. We evaluate
their omitted sum on each exact source to determine the bias. Two
noncommuting Pauli strings anticommute on an odd number of sites.
Consequently each nonzero commutator with a cluster or field term
preserves weight parity, leaving weights $1,3,5$ at cutoff six.
An XXZ exchange term flips the parity.

\paragraph{Sharing 8192 copies across a trajectory.}
Reusing a classical shadow keeps the expected MSE per randomly chosen
time constant. For the circuit we retain the 4096 input shots and
divide the remaining copies among all requested times.

\begin{figure}[!htb]
\centering
\includegraphics[width=\linewidth]{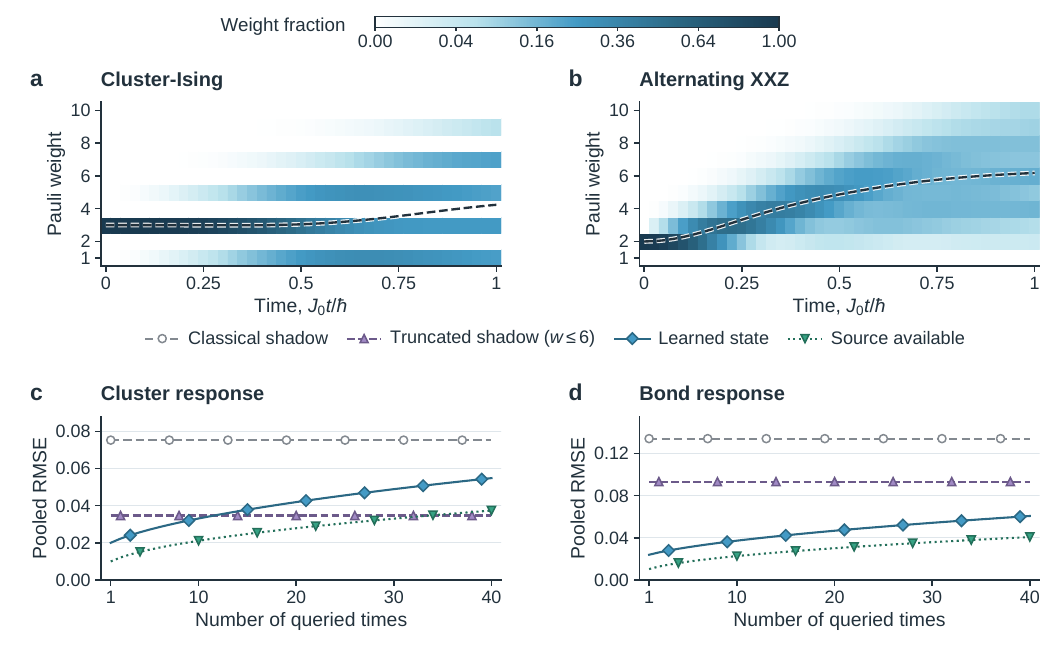}
\caption{\textbf{Operator spreading and the number of queried times.}
\textbf{(a,b)} Fraction $p_w$ of the squared Hilbert--Schmidt norm
at each Pauli weight for $O_C(t)$ and $O_D(t)$. Dashed lines show
$\overline w$. The color scale is proportional to $\sqrt{p_w}$.
\textbf{(c,d)} Pooled response RMSE for a uniform subset of positive
times at 8192 total preparations. The truncated shadow retains
weights up to six, the cutoff with the lowest test RMSE in both
chains in Table~\ref{tab:common_quench}. The circuit and source protocols
reuse a single estimate at time zero.}
\label{fig:common_operator_weights}
\end{figure}

For $K$ of the 40 positive times drawn uniformly without replacement,
we allocate
\begin{equation}
 n_t=\operatorname{round}\!\left(\frac{4096}{K+\sqrt K}\right),
 \qquad n_0=4096-Kn_t
\end{equation}
copies per positive time and at zero, respectively. Assuming equal
variances for allocation gives $n_0/n_t=\sqrt K$ before rounding.
We double both counts for the original source and divide copies as
evenly as possible among settings. Sharing the initial estimate
correlates the errors across times. Each time enters with probability
$K/40$, so the expected mean squared error equals the grid mean of
Eq.~\eqref{eq:response_error} using the actual variances.

For $K=40$ the circuit uses 576 copies at zero and 88 per positive time.
Its RMSE of $0.05482$ for cluster-Ising exceeds that of the shadow
truncated at weight six. In XXZ, the signal omitted at this cutoff
alone has greater rms magnitude than the circuit RMSE of $0.06070$
(End Matter). The circuit retains lower error than all four truncations.
These budgets count copies and exclude training, classical propagation
of observables and gates for preparation and evolution.

\paragraph{Where the errors cross.}
Figure~4 in the End Matter subtracts the RMSE of the shadow truncated
at weight six from the circuit RMSE. For each of 10000 bootstrap draws
we resample 32 initial points per chain with replacement (PCG64 seeds
20261213 and 20261214 for cluster-Ising and XXZ). We keep each trace,
its records and five fits together, using the same multiplicities for
both methods at all $K$. We average squared errors including readout
variance before taking each square root. Brackets give pointwise
2.5th and 97.5th percentiles.

For cluster-Ising the difference is $-0.01466$ at $K=1$
$[-0.02020,-0.00900]$, $+0.00039$ at $K=12$ $[-0.00516,0.00613]$
and $+0.02010$ at $K=40$ $[0.01439,0.02609]$.
The first positive difference has bootstrap median 12 and central
95\% range 7--18. For XXZ the difference at $K=40$ is $-0.03253$
$[-0.04882,-0.01484]$ and remains negative throughout the grid
in every resample. These ranges describe sensitivity to the mix of
initial states at fixed fits, records and cutoff.

\SMindex{delayed_overlap}{delayed_scores}
\subsection{Cross-certification by circuit inversion}
\label{sec:delayed}

Running the preparation circuit backwards measures an overlap.
We learn $U$ from simulator A's record of a pure state $\rho$ and
apply $U^\dagger$ to a later state $\sigma$ from simulator B.
The all-zero outcome realizes the projector
$P=U|0\cdots0\rangle\langle0\cdots0|U^\dagger$ with probability
$q=\operatorname{Tr}(P\sigma)$. Its frequency $\widehat q$ in $R$
independent trials estimates $s=\operatorname{Tr}(\rho\sigma)$ with error
\begin{equation}
 \mathbb E[(\widehat q-s)^2\mid P,\rho,\sigma]=(q-s)^2+q(1-q)/R .
 \label{eq:inverse_mse}
\end{equation}
For pure $\rho$, $P-\rho$ is traceless with rank at most two and
$\operatorname{Tr}[(P-\rho)^2]=2(1-F)$, where $F=\operatorname{Tr}(P\rho)$.
An eigenstate with largest absolute eigenvalue attains
$\sup_\sigma(q-s)^2=1-F$. Taking this maximum for each source and record
before averaging identifies mean worst-case squared bias with mean
preparation infidelity (Theorem~1 of the Letter). Adding at most
$1/(4R)$ for sampling gives the last step of Eq.~(\ref{eq:resource_bound})
for any later state.

If $\sigma$ is drawn independently and uniformly from pure states
in a common $d$-dimensional space, unitary invariance and support
on the symmetric subspace give $\mathbb E_\sigma\sigma^{\otimes2}
=(I+\mathrm{SWAP})/[d(d+1)]$. As $\operatorname{Tr}(P-\rho)=0$,
the mean squared bias is $2(1-F)/[d(d+1)]$. Adding the mean sampling
variance gives $[2(1-F)+(d-1)/R]/[d(d+1)]$. Maximizing $F$ therefore
minimizes both the uniform average and the worst-case squared bias.

At fixed $P$, ideal inversion also minimizes the sampling variance
among single-copy measurements unbiased for $q$ on every $\sigma$.
For any such measurement with effects $E_x$ and real scores $h_x$,
$\sum_x h_x E_x=P$ and
\begin{equation}
 \sum_x h_x^2 E_x-P^2=\sum_x(h_x I-P)E_x(h_x I-P)\succeq 0.
 \label{eq:inverse_optimality}
\end{equation}
Since $P^2=P$, the variance in $\sigma$ is at least $q(1-q)$.
The all-zero test attains this bound. Averaging $R$
independent trials divides it by $R$. Clipping and regression with
a prior over pairs allow bias and fall outside this bound.

\begin{figure}[!htb]
 \centering
 \includegraphics[width=\linewidth]{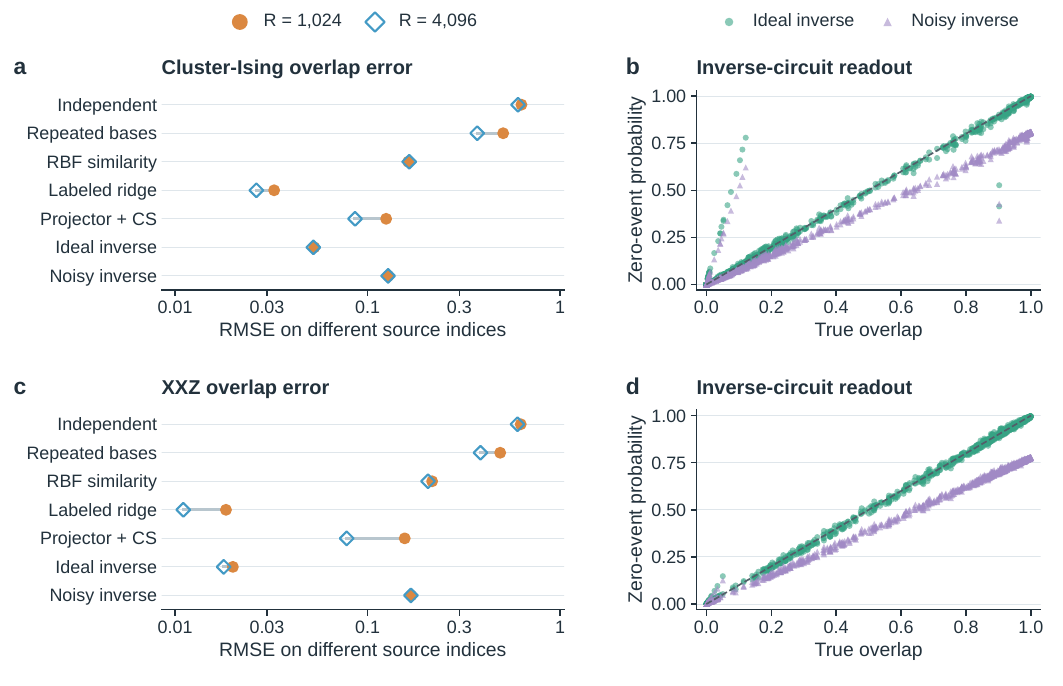}
 \caption{\textbf{Simulated cross-certification of spin-chain states.}
 (a,c) Fidelity RMSE for distinct test indices in the ten-spin chains.
 Lines connect the two budgets of $R$ copies of $\sigma$ at fixed $M=4096$
 copies of $\rho$ per query.
 (b,d) All-zero probabilities averaged over five training seeds for
 each ordered pair. The diagonal marks the exact fidelity. Gate errors
 suppress the signal most for high-fidelity pairs.}
 \label{fig:delayed_overlap}
\end{figure}

\paragraph{Measurement costs and gate errors.}

The 32 test states per chain in Sec.~\ref{sec:common_quench} give 992
ordered pairs of distinct indices. Pairs share records. We pool squared
errors over pairs and, for learned circuits, five seeds at depth 11
(cluster-Ising) or 9 (XXZ). A separate XXZ control adds the bond loss. For independent
Pauli measurements the first 4096 shots go to A and the next $R$ to B,
even for equal indices. On the 32 equal-index pairs, $q=F$. At $R=1024$
ideal inversion gives RMSE 0.2173 for cluster-Ising and 0.0498 for XXZ
on these pairs.

\begin{table}[!htb]
 \caption{\textbf{Overlap RMSE for distinct test indices.} We clip classical estimates
 to $[0,1]$ unless marked raw. The projector rows use the same $P$ as
 ideal inversion. Classical shadows use one realization of the local Pauli records.
 For inversion we include the sampling variance analytically.}
 \label{tab:delayed_scores}
 \centering
 \begin{tabular}{lrrrr}
 \toprule
 &\multicolumn{2}{c}{Cluster-Ising}&\multicolumn{2}{c}{XXZ}\\
 \cmidrule(lr){2-3}\cmidrule(lr){4-5}
 Method & $R=1024$ & $4096$ & $R=1024$ & $4096$\\
 \midrule
 Independent shadows & 0.6301 & 0.6050 & 0.6248 & 0.6006\\
 Repeated matching bases & 0.5064 & 0.3710 & 0.4887 & 0.3859\\
 Gaussian similarity & 0.1627 & 0.1644 & 0.2164 & 0.2062\\
 Kernel ridge with exact overlap labels & 0.0327 & 0.0264 & 0.0184 & 0.0110\\
 Learned projector on a shadow, raw & 0.1574 & 0.0981 & 0.1937 & 0.0879\\
 Learned projector on a shadow & 0.1248 & 0.0861 & 0.1559 & 0.0779\\
 Ideal inversion & 0.0528 & 0.0522 & 0.0199 & 0.0179\\
 Noisy inversion & 0.1281 & 0.1277 & 0.1684 & 0.1680\\
 Ideal inversion with bond loss (XXZ) & --- & --- & 0.0228 & 0.0210\\
 Noisy inversion with bond loss (XXZ) & --- & --- & 0.1666 & 0.1662\\
 \bottomrule
 \end{tabular}
\end{table}

At fixed $P$, ideal inversion lowers RMSE on both chains at both budgets
relative to $\operatorname{Tr}(P\widehat\rho_B^{\rm CS})$ on a classical
shadow of B. One shadow serves many choices of A, whereas each inverse
generally needs fresh copies. We retain all Pauli weights here and
in the independent estimate
$\operatorname{Tr}(\widehat\rho_A^{\rm CS}\widehat\rho_B^{\rm CS})$.
For matching bases~\cite{Elben2020Cross} we average $2^{10}(-1/2)^{d_H(a,b)}$
over pairs of outcome strings from A and B at Hamming distance $d_H$,
then over 256 settings. Each setting uses 16 copies of A in advance
and 4 or 16 of B.

The two kernel predictors use correlations along equal axes at all
separations. For cluster-Ising we add the mean $X$ and $ZXZ$.
For XXZ we group pairs by starting sublattice, combine $XX$ and $YY$
and add the end magnetization difference. For feature vectors $x,y$
we choose $s_0$ so that $\exp(-\|x-y\|^2/s_0)$ equals $1/2$ at the
median squared distance $D_0$ among 256 training landmarks.
The supervised predictor also uses exact overlap labels for 6554
training and 819 validation states. Ridge regression maps Gaussian
Nystr\"om features from the landmarks to Hilbert--Schmidt coordinates
of the density matrices. Inner products then estimate overlaps.
For each $R$ we minimize MSE over all validation pairs to select
$s_0/D_0\in\{0.08,0.3,1,4\}$ and penalty $\lambda\in\{0.001,0.05,1\}$.

Errors in the inverse gates change the effective measurement.
Each one- or two-spin gate independently incurs a uniform nonidentity
Pauli error with probability $10^{-4}$ or $10^{-3}$, respectively.
Gate counts are $(340,207)$ for cluster-Ising and $(450,243)$ for XXZ.
State B and readout are ideal.
We combine the exact probability of no error with 512 trajectories per
circuit conditioned on at least one error. For the estimated return
probability $\bar q$ with variance estimate $v$, we remove the
simulation variance by averaging $(\bar q-s)^2-v+[\bar q(1-\bar q)+v]/R$.
RMS standard errors of $\bar q$ are 0.0010 and 0.0022, respectively.
At these error rates the clipped classical shadow estimate of the
same target projector has lower RMSE than noisy inversion for both
chains and budgets.

\section{Circuit depth and trainability}
\label{sec:cost_trainability}

\SMindex{}{circuit_resources}
\subsection{Gate counts and the depth required for edge entanglement}
\label{sec:circuit_resources}

Every shot requires a fresh preparation, even when all quenches
use the same angles. Table~\ref{tab:circuit_resources} counts gates
from a product state up to the start of evolution or readout.

\begin{table}[H]
\centering
\caption{\textbf{One preparation on an open spin chain.}
For $d$ variational layers, $p$ counts output angles, $G_1$ and $G_2$
count one- and two-qubit gates, and $d_2$ counts parallel rounds of
two-qubit gates in the schedule below. The last two rows use the
16-spin circuits of Fig.~2 of the Letter.}
\label{tab:circuit_resources}
\begin{tabular*}{.82\linewidth}{@{\extracolsep{\fill}}lcccc@{}}
\toprule
Circuit & $p$ & $G_1$ & $G_2$ & $d_2$\\
\midrule
Cluster-Ising & $(5N-2)d$ & $N(3d+1)$ & $(N-1)(2d+1)$ & $4d+2$\\
XXZ & $(6N-1)d$ & $5Nd$ & $3d(N-1)$ & $6d$\\
\midrule
Cluster-Ising, $d=11$ & 858 & 544 & 345 & 46\\
XXZ, $d=9$ & 855 & 720 & 405 & 54\\
\bottomrule
\end{tabular*}
\end{table}

Bonds of the same parity can be updated in parallel. The cluster
reference takes $N$ Hadamards and two rounds of controlled-$Z$ gates.
Each layer adds two rounds each of $XX$ and $ZZ$ [Eq.~(\ref{eq:corr_layer})].
In XXZ we apply $XX,YY,ZZ$ on odd bonds, then on even bonds.
The $XX$ and $YY$ rotations share an angle per bond. One staggered
angle sets $N$ single-spin $X$ rotations. Both schedules take
$O(Nd)$ gates in $O(d)$ rounds.

Combining the three commuting rotations per XXZ bond gives 135
two-qubit unitaries in 18 rounds at $N=16$, $d=9$. Native gate
counts depend on the processor. At $N=10$, $d=3$, simplifying
the first five bond operations on the product input gives
71 controlled-$Z$ gates in 16 rounds (Sec.~\ref{sec:xxz_compilation}).

On the half-filled ladder, three blocks of Eq.~(\ref{eq:ladder_layers})
use nine evolution angles in addition to the pair rotation.
Leg and rung hoppings act on separate coordinates, so one orbital
basis diagonalizes both. Their joint evolution costs a basis change,
orbital phases and the inverse basis change. The full count also
includes the initial Slater determinant, pair rotation, on-site
interactions and routing.

\paragraph{Preparing an entangled pair at the ends of the chain.}
One endpoint $XX$ or $YY$ measurement resolves the sign of the XXZ
edge pair at $J=0$, $\Delta=J'=1$ (Sec.~\ref{sec:circle}).
Preparing the pair takes at least $N/2$ rounds on a line.
Consider the two equiprobable states with identical interior singlets
and endpoints $|\Psi^\pm\rangle=(|01\rangle\pm|10\rangle)/\sqrt2$.
For even $N\ge6$, let $\mathcal C_t$ contain all states reachable
from a product input by arbitrary one-qubit gates and at most $t$
rounds of disjoint nearest-neighbor two-qubit unitaries on the open
chain. The decoder has access to the full record $D$.

For fixed $D$, one round extends the support of an endpoint operator by
at most one site. When $2t<N-1$ the backward light cones are
disjoint~\cite{Kim2026LearningPhases}. All endpoint correlations factorize
on the product input, giving the reduced state $\sigma_1\otimes\sigma_N$.
The largest squared Schmidt coefficient of either Bell state is $1/2$.
By convexity this also bounds the overlap with a mixed product,
\[
 F_\pm\le\langle\Psi^\pm|\sigma_1\otimes\sigma_N|\Psi^\pm\rangle
 \le\tfrac12 .
\]
Preparing the interior singlets in parallel and leaving the ends in
$|01\rangle$ attains $1/2$ for both sources in one round.

Exactly $N/2$ rounds suffice for either branch. In the first round
create the chosen Bell pair on the central bond and form singlets
from each end inward on the remaining spins. In each later round
swap the Bell partners one site outward, moving the singlets inward.
If the first round leaves one unpaired spin on each side, the first
swaps bring those spins to the center. They form a singlet in round
three in parallel with the next swaps. Each SWAP counts as one
two-qubit unitary.

If all $M$ independent uniform Pauli shots miss both informative
settings, the orthogonal states remain equally likely. Combining
Eq.~(\ref{eq:bell_risk}) with the depth threshold gives the optimal
mean infidelities with known source and with access only to $D$,
\begin{equation}
 \bigl(\varepsilon_{\mathcal C_t},\mathcal R^\star_{\mathcal C_t}(D)\bigr)
 =
 \begin{cases}
 (1/2,\,1/2), & 1\le t<N/2,\\
 \bigl(0,\,\tfrac12(7/9)^M\bigr), & t\ge N/2 .
 \end{cases}
 \label{eq:edge_depth_limit}
\end{equation}
Below threshold, even an exact sign leaves infidelity $1/2$.
From $N/2$ rounds onward, only missed settings contribute to the optimal risk.
An XXZ layer takes two rounds after combining rotations on each bond.
Exceeding $1/2$ fidelity thus requires $d\ge\lceil N/4\rceil$.
The restricted gates may require greater depth.
The diagnostic in Sec.~\ref{sec:edge_tests} uses a direct gate on
$(1,N)$, outside this nearest-neighbor geometry.

\SMindex{spin_depth_response}{}
\subsection{Circuit depth and sensitivity to the input}
\label{sec:depth_response}

\begin{figure}[H]
\centering
\includegraphics[width=\linewidth]{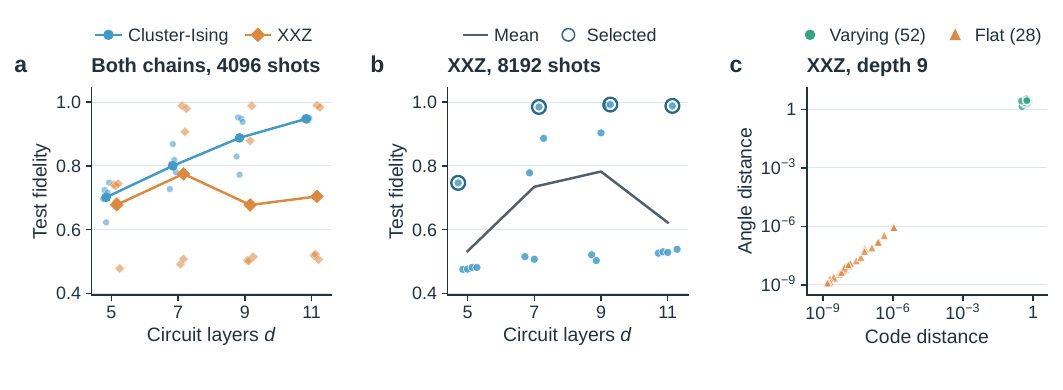}
\caption{\textbf{Circuit depth and variation across inputs.}
\textbf{(a,b)} Test fidelities at $N=16$. Points show the five training seeds,
offset horizontally for visibility. Lines give their means. Rings in (b)
mark selection by minimum validation loss. As in Fig.~\ref{fig:cluster_training_sweeps},
we use the test scores recorded during training. For each candidate
in Fig.~2(a) of the Letter at 8192 shots, this score agrees with the
mean over individual inputs to within $0.001$.
\textbf{(c)} Each point represents one of the 80 depth-nine XXZ fits
without the auxiliary loss in Fig.~\ref{fig:xxz_collapse_counts}.
Triangles mark nearly constant output correlations across test inputs.
Both axes use logarithmic scales.}
\label{fig:spin_depth_response}
\end{figure}

At $N=16$ and 4096 shots, mean cluster-Ising fidelity rises with
every two layers added from depth five to eleven. In XXZ at 8192
shots, $0,1,2,1$ of five starts exceed $0.98$ mean test fidelity
at $d=5,7,9,11$, respectively. From nine to eleven layers the mean
over starts falls from $0.782$ to $0.622$ even though both circuits
can reach high fidelity [Fig.~\ref{fig:spin_depth_response}(a,b)].
The average reflects how often training finds a good preparation
[Eq.~(\ref{eq:four_risks})].

For each depth-nine XXZ fit, we compute rms Euclidean distances
between all distinct pairs of the 819 test inputs in two spaces,
the code directions $\bm z/\|\bm z\|_2$ and the periodic coordinates
$(\sin\bm\theta,\cos\bm\theta)$ [Fig.~\ref{fig:spin_depth_response}(c)].
For the 28 fits with nearly constant output correlations ($r<10^{-8}$),
the distances lie below $1.1\times10^{-6}$ and $10^{-6}$, respectively.
For the other 52 they exceed $0.31$ and $1.39$. In the first group
the inputs already yield almost identical angles before any gate acts.

\SMindex{spin_gradients}{spin_variance_ratios}
\subsection{Gradients at initialization}
\label{sec:spin_gradients}

A barren plateau would suppress gradient variance exponentially
with system size~\cite{McClean2018Barren}. The encoder correlates
angles and the likelihood depends on full strings. To test for
suppression at initialization we measure gradients directly,
since results for local costs and local unitary 2-designs
assume a different setting~\cite{Cerezo2021Cost}.

For each chain at $N=10,12,14,16$ and $d=5,7,9,11$ we fix the first
eight training records (split seed 11) and their first 2048 shots.
We use the training initializer (seeds 101--150) and differentiate
the simulated state in double precision. For $S$ initializations
with gradient vectors $g_s$ we average the variances of the $p$ components,
\begin{equation}
 V(g)=\frac{1}{p(S-1)}\sum_{s=1}^{S}\|g_s-\bar g\|_2^2,
 \qquad \bar g=\frac{1}{S}\sum_{s=1}^{S}g_s,\qquad S=50 .
 \label{eq:init_variance}
\end{equation}

\begin{figure}[H]
\centering
\includegraphics[width=\linewidth]{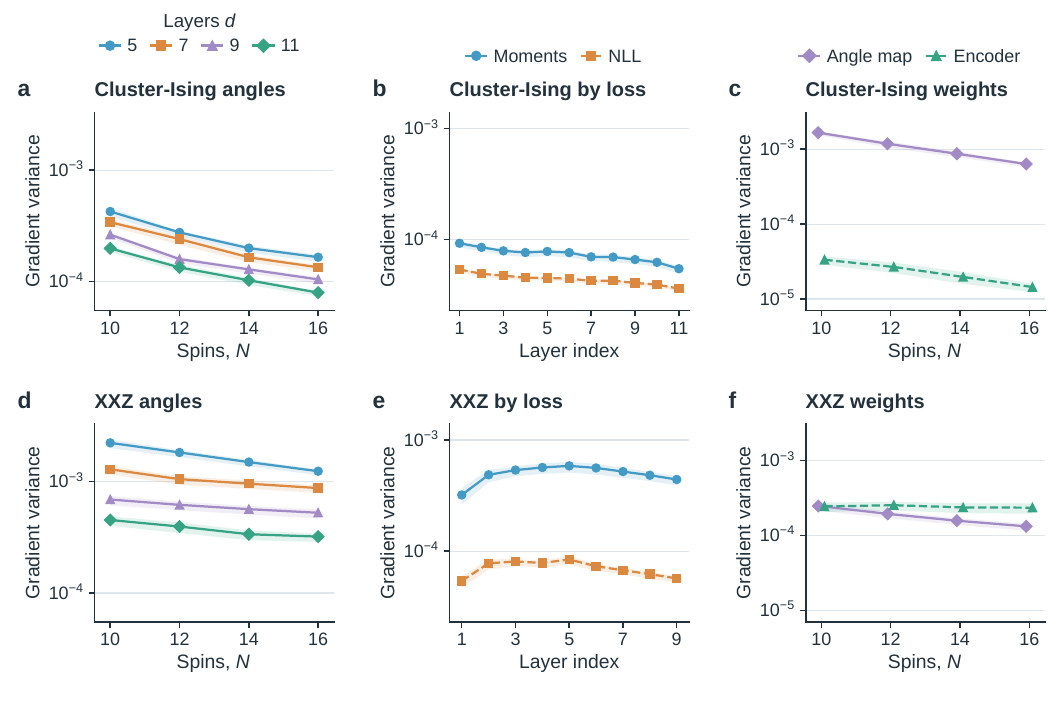}
\caption{\textbf{Gradients through the preparation circuit and encoder.}
Each ordinate gives the mean variance per coordinate [Eq.~(\ref{eq:init_variance})]
on a logarithmic scale.
\textbf{(a,d)} Gradients of the full loss with respect to normalized
gate angles at four depths.
\textbf{(b,e)} Layer profiles for the moment loss and the negative
log likelihood (NLL) separately, before weighting, at $N=16$.
Layer one acts first.
\textbf{(c,f)} Gradients of the full loss with respect to the affine
angle map $(W_\theta,\bm b_\theta)$ and the encoder weights $\phi$.
The last two columns use $d=11$ for cluster-Ising and $d=9$ for XXZ.
Bands give pointwise 95\% bootstrap intervals from 5000 resamples of
the 50 initializations, keeping all eight records together.}
\label{fig:spin_gradients}
\end{figure}

We concatenate the eight angle gradients, summing signed contributions to
shared angles, and differentiate the batch mean for network weights.
For raw layer angles $\bm u$ and $\bm v=\bm u/\|\bm u\|_2$,
Eq.~(\ref{eq:layer_norm_params}) gives
\[
 \nabla_{\bm u}\ell=\frac{\pi}{\|\bm u\|_2}
 (I-\bm v\bm v^{\mathsf T})\nabla_{\bm\theta}\ell,\qquad
 \ell=\mathcal L_{\mathcal O}+0.1\mathcal L_{\rm NLL}.
\]
All sampled norms exceed $\varepsilon$, so radial changes drop out.
At $N=10$, adjoint and automatic derivatives of $\ell$ agreed to within
$2\times10^{-15}$ for all 4483 angles across ten test cases.

\paragraph{The scale of a local derivative.}
For a gate angle confined to one site or bond, only observables in its
forward light cone contribute to $\partial_\theta\mathcal L_{\mathcal O}$.
At most $O(d+1)$ strings per family intersect this cone. Each derivative
of an expectation is bounded by twice the generator norm and the moment
error is at most two. Division by the family size in
Eq.~(\ref{eq:sm_observable_loss}) therefore gives an $O((d+1)/N)$
upper bound on this derivative. This permits a $1/N^2$ variance scale
at fixed depth without giving a lower bound. The shared staggered
rotation and the full-string likelihood lie outside this argument.

\begin{table}[H]
\centering
\caption{\textbf{Change in gradient variance with chain length.}
Entries give $V_{16}/V_{10}$ for the full loss at the depths used in
the Letter. Brackets give 95\% bootstrap intervals, pairing initialization
seeds across sizes as in Fig.~\ref{fig:spin_gradients}.}
\label{tab:spin_variance_ratios}
\begin{tabular*}{.82\linewidth}{@{\extracolsep{\fill}}lccc@{}}
\toprule
Circuit & Gate angles & Affine angle map & Encoder \\
\midrule
Cluster-Ising, $d=11$ & $0.40\,[0.37,0.43]$ & $0.38\,[0.35,0.41]$ & $0.43\,[0.38,0.49]$ \\
XXZ, $d=9$ & $0.76\,[0.67,0.87]$ & $0.53\,[0.45,0.63]$ & $0.96\,[0.79,1.18]$ \\
\bottomrule
\end{tabular*}
\end{table}

\paragraph{Gradients in the two chains.}
At $N=16$ both loss terms contribute gradients in every layer
[Fig.~\ref{fig:spin_gradients}(b,e)]. The probability floor in
Eq.~(\ref{eq:sm_likelihood_loss}) sets the likelihood derivative to
zero for $0.12\%$ of outcomes at $d=11$ in cluster-Ising and $0.72\%$
at $d=9$ in XXZ. This fraction reaches $4.95\%$ for five-layer XXZ.

For cluster-Ising at $d=11$, $N^2V(\nabla_{\bm\theta}\ell)$ stays between
$0.0193$ and $0.0205$ over the four sizes, consistent with the
normalization of the local loss. For XXZ at $d=9$, the angle variance
at 16 spins is $0.76$ times its value at ten spins. Excluding the
shared staggered angle in each layer gives a ratio of $0.71$.
The encoder ratio is $0.96$ [Table~\ref{tab:spin_variance_ratios}].
On this fixed batch the XXZ encoder thus retains nearly the same
gradient variance at initialization across the two sizes. The loss
of input dependence in Fig.~\ref{fig:spin_depth_response}(c) occurs
in trained maps. Locating its onset would require following the
gradients during optimization.

\renewcommand{\bibfont}{\fontsize{9}{10}\selectfont}
\renewcommand{\bibsection}{\section*{References}}
\bibliography{references,sm_trainability}